\pdfoutput=1

\documentclass[final,5p,times,twocolumn,authoryear]{elsarticle}

\usepackage{amssymb}

\usepackage{lineno}

\usepackage{graphicx}	
\usepackage{amsmath}	

\usepackage{xcolor}
\usepackage[colorlinks=true, allcolors=blue]{hyperref}
\usepackage{epstopdf}
\usepackage{caption}

\newcommand{\kms}{km\,s$^{-1}$}
\newcommand{\msun}{$M_\odot$}
\newcommand{\msunyr}{$M_\odot$\,yr$^{-1}$}

\newcommand{\arcmin}{\ensuremath{^{\prime}}}
\newcommand{\arcsec}{\ensuremath{^{\prime\prime}}}

\journal{High Energy Astrophysics}

\begin{document}

\begin{frontmatter}



\title{Optical Emission-Line Monitoring of the CGCG 077-102 Pair: Gas Dynamics and the AGN Spectral Imprint of NED02}


\author[first]{J.T. Harry\corref{cor1}}
\cortext[cor1]{Corresponding author}
\ead{joshuaharry2027@u.northwestern.edu}
\affiliation[first]{organization={Northwestern University},
            addressline={Department of Physics and Astronomy and CIERA, 2145 Sheridan Road}, 
            city={Evanston},
            postcode={60208-3112}, 
            state={IL},
            country={USA}}

\author[first]{M.P. Ulmer}

\author[coauth2]{C. Adami}
\affiliation[coauth2]{organization={Aix Marseille Univ, CNRS, CNES, LAM},
            city={Marseille},
            country={France}}

\begin{abstract}
CGCG 077-102 NED02 is a Seyfert 1.5 galaxy near the core of the Abell 2063 cluster, 10.5 kpc in projection from the passive galaxy NED01 and offset by 650 \kms\ in line-of-sight velocity. We analyze an archival DESI spectrum of NED02 alongside 13 nights of MISTRAL spectroscopy from the Observatoire de Haute-Provence spanning 147 days in 2024. In the DESI spectrum, each narrow line has a core blueshifted by 35 \kms\ relative to the stars and a second component blueshifted by 220 \kms. Relative to the stars, $[\mathrm{O\,\textsc{iii}}]\,\lambda5007$ has a median velocity of $-115$ \kms\ and a width $W_{80}\approx470\textrm{--}490$ \kms. Both components fall in the Seyfert region of all three BPT diagrams. Compared to the core, the blueshifted gas is more reddened ($E(B-V)=0.55\pm0.16$ vs.\ $0.18\pm0.06$), more highly ionized ($\log U\approx-2.7$ vs.\ $-3.3$) and less dense ($n_e\approx100$ vs.\ $650$ cm$^{-3}$). Its fiducial ionized mass outflow rate is $\approx2$ \msunyr\ ($0.06\textrm{--}12$ \msunyr\ across plausible radii, densities and velocities). Broad H$\alpha$ in the DESI spectrum yields a virial black-hole mass of $\log(M_{\mathrm{BH}}/M_\odot)=6.86\pm0.5$ and an Eddington ratio of $0.05^{+0.12}_{-0.04}$ (6.50 and $0.12^{+0.27}_{-0.08}$ with an older calibration). Because a night-to-night factor affects the MISTRAL line fluxes but not NED01's continuum, we normalize each line flux by $[\mathrm{O\,\textsc{iii}}]\,\lambda5007$ in the same NED02 spectrum. Broad H$\alpha$/$[\mathrm{O\,\textsc{iii}}]$ then scatters by 23\% rms, matching narrow-line ratios that cannot vary (23--24\%). We detect no broad-line variability (95\% upper limit of 32\% on the intrinsic rms), and our sampling cannot measure the $\approx7$ light-day lag predicted by the radius--luminosity relation.

\end{abstract}






\end{frontmatter}




\section{Introduction}
\label{introduction}
CGCG 077-102 NED02 (hereafter NED02) is an active galactic nucleus (AGN)-hosting galaxy near the center of the rich cluster Abell 2063, first identified as a variable X-ray source during a search for tidal disruption events in archival X-ray observations of galaxy clusters \citep{2013MNRAS.435.1904M,2023A&A...680A.100A}. Its neighbor CGCG 077-102 NED01 (hereafter NED01) is a passive galaxy 14.3\arcsec\ (10.5 kpc) away in projection, 650 \kms\ away in line-of-sight velocity, which is consistent with the velocity dispersion of the cluster (\S\ref{sec:disc_env}). Optically selected AGN are less common among cluster galaxies than in the field \citep{1985ApJ...288..481D}. Interactions with a companion tend to enhance nuclear activity \citep{2011MNRAS.418.2043E}, but NED01 and NED02 are more likely to be passing each other than to be merging. The two galaxies are more tightly bound to the cluster than 95\% of its members \citep{2023A&A...680A.100A}, so NED02 is a case of an AGN deep in the potential well of a rich cluster, where fast encounters and the intracluster medium, rather than a slow merger, serve as likely external influences on its gas.

A galaxy near a rich cluster's core  crosses the dense intracluster medium (ICM) many times over the cluster's lifetime \citep{1988xrec.book.....S}, and massive clusters already existed at $z\approx2$ \citep{2020Natur.577...39Willis}. Ram pressure from the ICM strips the loosely bound gas of such galaxies \citep{1972ApJ...176....1G}, but it can also drive gas toward the center and fuel an AGN \citep{2017Natur.548..304P,2022ApJ...927..130P}. NED02 has a Seyfert spectrum much like that of the field Seyfert NGC 4151 \citep{1990PAZh...16..884S,1992Ap&SS.197...77S,2000ApJ...531..257N}, so its nucleus has kept a supply of gas in this environment.

An AGN inside a cluster may also affect the ICM. Supernova-driven winds carry the metals made by core-collapse and Type Ia supernovae out of galaxies \citep{2013ApJ...773...52L}, and AGN feedback heats and redistributes gas in clusters \citep{2026arXiv260713132R}. In simulations, metal-enriched gas can be pushed to larger radii, by an amount that depends on the feedback model \citep{2013MNRAS.428.1225S}. ICM abundances are typically 0.3--0.5 $Z_\odot$, declining to $\approx0.3\,Z_\odot$ outside cluster cores \citep{2017MNRAS.472.2877M}. NED02 lies 3.9\arcmin\ (170 kpc) in projection from the X-ray peak of Abell 2063 (\S\ref{sec2.1}). Measuring how much gas the outflow carries and how fast it travels is the first step toward assessing whether these nuclei enrich the surrounding ICM. Future X-ray missions could map the resulting abundance patterns \citep{2020arXiv200304962X,2025NatAs...9...36C}.

We analyze two sets of optical spectra of NED02. The first, an archival spectrum from the Dark Energy Spectroscopic Instrument (DESI, \citealt{2022AJ....164..207D}), resolves the narrow emission lines into two kinematic components. We use it to measure the kinematics, reddening, density, and ionization of a blueshifted outflow, along with its mass outflow rate and the black-hole mass. The second dataset consists of 13 nights of long-slit spectroscopy with MISTRAL \citep{2024A&A...687A.198S} at the Observatoire de Haute-Provence, spread over 147 days in 2024. These observations test whether the broad Balmer lines vary on the timescale expected for the broad-line region.

Section \ref{sec:obs} describes the observations and their reduction, and Section \ref{sec:fitting} the spectral fitting. Section \ref{sec:desires} presents the narrow-line components and the outflow in the DESI spectrum, Section \ref{sec:mistral} the MISTRAL monitoring, and Section \ref{sec:mass} the black-hole mass and accretion rate. We discuss the results in Section \ref{sec:discussion} and summarize them in Section \ref{sec:conclusions}. The appendices give the line profile (\ref{pseudovoigt}), the fit parameters (\ref{fitparamdefs}) and their priors (\ref{fitparambounds}), the telluric correction and residual systematics (\ref{app:telluric}), the convergence of the MCMC chains (\ref{app:mcmc}), the MISTRAL fit of every night (\ref{app:gallery}), and the lag-recovery simulations (\ref{app:lags}).

Throughout the paper, we use a flat $\Lambda$CDM cosmology with $\textrm{H}_0=69.6$~km~s$^{-1}$~Mpc$^{-1}$ and $\Omega_{m0}=0.286$, where 1\arcsec\ corresponds to 0.731 kpc at the redshift of NED02 \citep{2006PASP..118.1711W}.

\section{Observations}\label{sec:obs}
\subsection{Target}\label{sec2.1}
NED02 lies in the Abell 2063 cluster \citep{2023A&A...680A.100A} at (RA, Dec) = (15h23m12.23s, $+08^\circ32'59.5''$), the J2000 position of the DESI pointing (\S\ref{sec:desiobs}). NED02 and NED01 sit a projected $\approx3.9$\arcmin\ (170 kpc) away from the peak of the cluster's X-ray emission, as measured in the archival XMM-Newton EPIC-pn events exposure (ObsID 0550360101). The passive neighbor NED01 lies 14.3\arcsec\ in projection from NED02, corresponding to 10.5 kpc at the 0.731 kpc~arcsec$^{-1}$ scale of our cosmology \citep{2006PASP..118.1711W}. DESI reports an optical redshift of $z=0.03625$ \citep{2026AJ....171..285D}, and \citet{2023A&A...680A.100A} adopted $z\approx0.03662$ \citep{2017ApJ...835..280L}. From stellar absorption lines in the DESI spectrum, we measure the systemic redshift as $z_*=0.03663\pm0.00002$  (\S\ref{sec:desifit}). We quote all fit velocity outputs as relative to the stellar redshift. The Galactic reddening toward NED02 is $E(B-V)=0.0293$ \citep{2011ApJ...737..103S}, and we deredden both the MISTRAL and DESI spectra by this value in the fits. In the DESI spectrum, the ratio of the total (broad plus narrow) H$\beta$ flux to the $[\mathrm{O\,\textsc{iii}}]\,\lambda5007$ flux is $1.69\pm0.03$, classifying NED02 as a Seyfert 1.5 ($0.33<R<2.0$, \citealt{1992MNRAS.257..677W}). With broad H$\beta$ alone, $R=1.55\pm0.03$, also in the Seyfert 1.5 range. \citet{2023A&A...680A.100A} classified NED02 as a generic Seyfert from a MISTRAL spectrum taken in 2022 February, in which they did not detect H$\beta$. \citet{2023A&A...680A.100A}'s H$\alpha$ and [N\,\textsc{ii}]\,$\lambda6584$ fluxes sum to 6.1 times their [O\,\textsc{iii}]\,$\lambda5007$ flux. In the DESI spectrum, the same ratio is 5.9 if broad H$\alpha$ is included and 1.3 for the narrow lines alone, so broad H$\alpha$ was present in 2022 at a similar strength. \citet{2023A&A...680A.100A}'s upper limit on H$\beta$, 0.15 times the [O\,\textsc{iii}] flux, is close to the narrow H$\beta$/[O\,\textsc{iii}] ratio of 0.14 in NED02's DESI spectrum.

\subsection{MISTRAL spectroscopy}\label{sec:mistralobs}
MISTRAL is the faint-object spectrograph and imager of the 1.93 m telescope of the Observatoire de Haute-Provence (OHP), and is described in \citet{2024A&A...687A.198S}. We used MISTRAL's blue setting, which covers about 4000--8000\,\AA\ at an average resolving power of 700. Our spectra cover 4093--8105\,\AA\ (observed) with a dispersion of 2.01\,\AA\ per pixel. The arc lines of a raw arc frame from 2024 February 5 have a FWHM of 5.8\,\AA\ ($R\approx900$) at the observed [O\,\textsc{iii}]\,$\lambda5007$ and 6.1\,\AA\ at the observed H$\alpha$ ($R\approx1100$), narrower than the 8.1 and 8.4\,\AA\ predicted for the blue setting by \citet{2024A&A...687A.198S} (their Appendix C), and the fitted narrow-line widths agree with the measured values. Our fits assume 8\,\AA. We keep these fits and include the difference from a refit with 6\,\AA\ as a systematic. It changes broad H$\alpha$/[O\,\textsc{iii}] by $-0.007$ dex on average (0.038 dex rms per night), the broad-line velocity by $-12$ \kms\ and its FWHM by $+19$ \kms\ (\S\ref{sec:MISTRALIntflux}, \S\ref{sec:mass}).

\begin{figure}[!t]
    \centering
    \includegraphics[width=0.9\columnwidth]{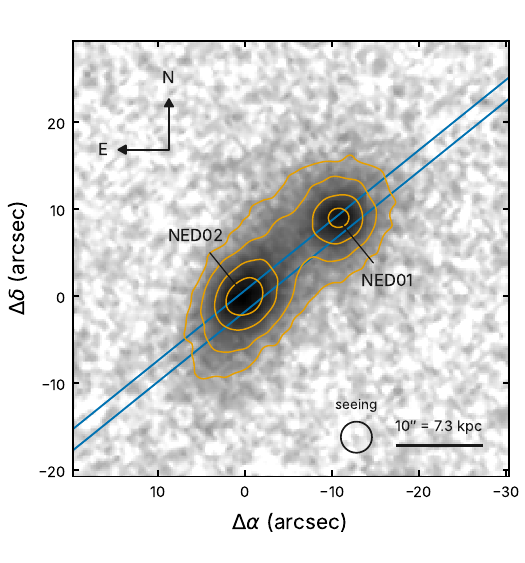}
    \caption{MISTRAL slit-viewer image of CGCG 077-102 (4\,s, 2024 April 17 02:50 UT, airmass 1.31), with north up and east to the left, and with angular offsets relative to the NED02 nucleus. This acquisition frame is from the night of 2024 April 16, which is not among the nights of Table \ref{tab:exposures}, but the slit was set the same way on every night. The blue outline marks the 1.9\arcsec\ slit at position angle $129^\circ$ east of north ($132^\circ$ as set on the telescope, \S\ref{sec:mistralobs}), which covers both nuclei at a 14.3\arcsec\ (10.5 kpc) projected separation. Orange contours show isophotes at 10, 20, 40 and 70\% of the NED02 peak in this frame. The circle shows the stellar FWHM in this frame (3.6\arcsec).}
    \label{fig:slit}
\end{figure}

The 1.9\arcsec\ slit was set to a position angle of $132^\circ$ east of north on every night, to cover both galaxies at once. Because of a $3^\circ$ offset between the telescope setting and the sky, the true angle is $129^\circ$, as we measure on the acquisition image (Figure \ref{fig:slit}). The slit was not aligned with the parallactic angle. During our exposures, the differential atmospheric refraction between $[\mathrm{O\,\textsc{iii}}]\,\lambda5007$ and H$\alpha$ (5190 and 6800\,\AA\ observed) was 0.37--0.66\arcsec\ \citep{1982PASP...94..715F}. We compute its component across the slit for each night and test the line ratios against it in \S\ref{sec:MISTRALIntflux}.

We observed the two galaxies on 13 nights between 2024 January 22 and June 17, with 25 exposures of 900--1800\,s (Table \ref{tab:exposures}), at airmasses of 1.23--1.86 with seeing of 1.7--6.3\arcsec, measured on a star near the targets in the acquisition images. The CCD temperature was $-90.28^\circ$C, constant to within $0.01^\circ$C over the campaign. We use each night's evening date as its label and combine that night's exposures into one spectrum.

\begin{table}[t]
	\centering
	\caption{MISTRAL exposures used in this work, with the visit ID, the UTC date and time at the end of the exposure, the Julian date at the same time, the exposure time, the airmass at the start of the exposure and the seeing. Nights are labeled by the date of their evening. For example, IDs 22 and 23 form the night of 2024 June 3. IDs 20 and 21 (2024 April 15 and May 3) were not used because of their low S/N.}
	\label{tab:exposures}
    \scriptsize
	\begin{tabular}{lccccc}
		\hline
		ID & Obs. Date & Julian Date & Exp. time (s) & AM & Seeing \\
		\hline
1   & 2024 01 23 03:55   &    2460332.66319  &1800  & 1.86 & 6.3\arcsec  \\
2   & 2024 01 23 04:26   &    2460332.68472  &1800  & 1.64 & 6.3\arcsec  \\
3   & 2024 01 31 04:37   &    2460340.69236  &1800  & 1.44 & 2.8\arcsec  \\
4   & 2024 02 04 05:22   &    2460344.72361  &1800  & 1.28 & 4.1\arcsec  \\
5   & 2024 02 05 05:06   &    2460345.7125   &1800  & 1.30 & 4.2\arcsec  \\
6   & 2024 02 06 03:42   &    2460346.65417  &1800  & 1.56 & 3.9\arcsec  \\
7   & 2024 02 06 04:13   &    2460346.67569  &1800  & 1.44 & 3.9\arcsec  \\
8   & 2024 02 06 04:44   &    2460346.69722  &1800  & 1.34 & 3.9\arcsec  \\
9   & 2024 02 18 02:24   &    2460358.60000  &1800  & 1.75 & 3.1\arcsec  \\
10  & 2024 04 11 02:52   &    2460411.61944  &1200  & 1.25 & 4.5\arcsec  \\
11  & 2024 04 11 03:13   &    2460411.63403  &1200  & 1.28 & 4.5\arcsec  \\
12  & 2024 04 12 03:50   &    2460412.65972  &1500  & 1.36 & 2.2\arcsec  \\
13  & 2024 04 13 03:16   &    2460413.63611  &1800  & 1.28 & 2.4\arcsec  \\
14  & 2024 04 14 00:15   &    2460414.51042  &1800  & 1.35 & 1.8\arcsec  \\
15  & 2024 04 14 00:46   &    2460414.53194  &1800  & 1.29 & 1.8\arcsec  \\
16  & 2024 04 15 00:31   &    2460415.52153  & 900  & 1.28 & 3.8\arcsec  \\
17  & 2024 04 15 00:46   &    2460415.53194  & 900  & 1.28 & 3.8\arcsec  \\
18  & 2024 04 15 01:02   &    2460415.54306  & 900  & 1.24 & 3.8\arcsec  \\
19  & 2024 04 15 01:18   &    2460415.55417  & 900  & 1.23 & 3.8\arcsec  \\
22  & 2024 06 03 23:38   &    2460465.48472  &1800  & 1.26 & 3.3\arcsec  \\
23  & 2024 06 04 00:09   &    2460465.50625  &1800  & 1.31 & 1.7\arcsec  \\
24  & 2024 06 17 21:06   &    2460479.37917  & 900  & 1.23 & 2.4\arcsec  \\
25  & 2024 06 17 21:44   &    2460479.40556  &1800  & 1.23 & 2.4\arcsec  \\
26  & 2024 06 17 22:27   &    2460479.43542  &1800  & 1.25 & 2.4\arcsec  \\
27  & 2024 06 17 23:11   &    2460479.46597  &1800  & 1.31 & 2.4\arcsec  \\
\hline
	\end{tabular}
\end{table}
\normalsize

\subsection{Data reduction}\label{sec:reduction}
The frames were reduced with the MISTRAL pipeline\footnote{\url{https://ohp.osupytheas.fr/wp-content/uploads/2024/06/CookBook_main.pdf}, p.37.}, which is based on ASPIRED \citep{2023AJ....166...13L}. Raw frames were bias-subtracted and flat-fielded. Dark current is negligible for this detector ($<3$ electrons per hour per pixel, \citealt{2024A&A...687A.198S}). The wavelength calibration used Hg, Ar and Xe arc lamps \citep{2023A&A...680A.100A} observed at the position of the target. The galaxies were placed on the slit at their optical centers, with a typical positioning uncertainty of $\approx1$\arcsec\ (FWHM) from night to night. Each galaxy was extracted separately, over a window along the slit adjusted by hand to the seeing to include most of its flux, and the sky was subtracted using 10-pixel ($\approx4.8$\arcsec) regions on both sides of each window. The spectra were flux-calibrated with the spectrophotometric standard star Hiltner 600, observed on the same night when possible and otherwise on the most recent night with similar conditions, and corrected for atmospheric extinction with the OHP extinction curve. The exposures of each night were median-combined, and the combined spectra were resampled to 1\,\AA\ per pixel in air wavelengths, which we convert to vacuum before fitting \citep{1991ApJS...77..119M}.

The pipeline does not provide errors for the reduced spectra, so we estimate the noise of each spectrum from the data, as the rolling median of the flux differences between neighboring pixels over $\pm25$ pixels, measured on the line-free continuum and interpolated across the emission lines. Resampling correlates adjacent pixels ($r=0.64$) and makes the spectrum noise estimate too low, so we rescale the pixel uncertainties in our fits by factors of 1.1--2.0 (median 1.4, as in \S\ref{sec:MCMCKDE}, \ref{app:telluric}).

The telluric O$_2$ B band, near 6870\,\AA\ observed, falls on the red wing of broad H$\alpha$. We correct it (\ref{app:telluric}) with a model atmospheric transmission spectrum \citep{2012A&A...543A..92N,2013A&A...560A..91J,2021ascl.soft09007L}, computed for each night's airmass scaled by the ratio of the atmospheric pressures at OHP and Paranal. Its wavelength shift and depth are fitted to the same band in the NED01 spectrum, which was observed through the same slit at the same time, and only the absorption bands are divided out, not the smooth atmospheric extinction. We also exclude the core of the band (6862--6905\,\AA\ observed) from the fits. Residual telluric O$_2$ absorption is below 3\% of the broad H$\alpha$ flux on the two nights (2024 April 10 and 14) where it remains visible \textit{after} the SkyCalc correction.

\subsection{DESI spectroscopy}\label{sec:desiobs}
NED02 was observed by the Dark Energy Spectroscopic Instrument (DESI) on 2021 June 18 (TARGETID 39627993345165072, single-epoch coadd, 849\,s exposure), and its spectrum is included in DESI Data Release 1 \citep{2022AJ....164..207D,2026AJ....171..285D,2023AJ....165..144G}. We retrieved it with the SPARCL Python client \citep{2025ASPC..541...77J}, querying R.A. $230.800\textrm{--}230.805^\circ$, Dec. $8.545\textrm{--}8.555^\circ$ and $0.03<z<0.04$. Only one exposure is available, so we use the DESI spectrum for the narrow-line, outflow and black-hole mass analysis, and consider MISTRAL for variability analysis. The DESI fiber is 1.5\arcsec\ (1.1 kpc) in diameter \citep{2023AJ....165....9S}. The DESI FWHM resolution is 1.54--1.64\,\AA\ over our fitted range (5th--95th percentiles) and 1.63\,\AA\ ($\approx94$ \kms, $R\approx3200$) at $[\mathrm{O\,\textsc{iii}}]\,\lambda5007$.

\section{Spectral Fitting}\label{sec:fitting}
The spectral fits serve four purposes. They classify the nucleus (\S\ref{sec2.1}, \S\ref{sec:outflowstruct}), measure the kinematics and physical conditions of the narrow-line gas and the outflow rate (\S\ref{sec:desires}), give the black-hole mass and accretion rate (\S\ref{sec:mass}), and test the broad lines for variability (\S\ref{sec:mistral}). The DESI spectrum explores the first three, and the MISTRAL spectra the last.

\subsection{Common setup}\label{sec:fitcommon}
We fit both the DESI and MISTRAL data sets with BADASS3 \citep{2021MNRAS.500.2871S} (version 10.2.0). Each model combines a host-galaxy component, a power-law continuum, the optical Fe\,\textsc{ii} template of \citet{2004A&A...417..515V}, and emission lines with pseudo-Voigt profiles (\ref{pseudovoigt}). A pseudo-Voigt profile combines a Gaussian and a Lorentzian with the same FWHM. The shape parameter $\eta$ sets their weights, with 1 for a pure Gaussian and 0 for a pure Lorentzian. We model the host emission as a combination of E-MILES single-stellar-population templates \citep{2016MNRAS.463.3409V} with solar metallicity, a Kroupa initial mass function and ages of 1, 5, and 10 Gyr (resolution 2.51\,\AA\ FWHM), with a free velocity and dispersion and with weights refitted by non-negative least squares at every model evaluation. Line widths are fitted as observed, instrument-broadened widths. We report intrinsic widths after subtracting the instrumental width in quadrature. Before fitting, BADASS removes the Galactic reddening of \S\ref{sec2.1} with the extinction curve of \citet{1989ApJ...345..245C}, with the optical coefficients of \citet{1994ApJ...422..158O} and $R_V=3.1$. It evaluates the curve at rest-frame rather than observed wavelengths, but at $E(B-V)=0.029$, this changes the correction by less than 0.5\% and the line ratios by less than 0.1\%.

We sample the posterior with the affine-invariant ensemble sampler emcee \citep{2013PASP..125..306F}. Every derived quantity (line fluxes, ratios, velocities, luminosities) is computed for each posterior sample, so its median and 68\% interval include the correlations between the fitted parameters. We quote posterior medians and 16th--84th percentiles unless stated otherwise. \ref{app:mcmc} gives the convergence criteria and their results for each fit.

\subsection{DESI model}\label{sec:desifit}
We fit the DESI spectrum over 4200--7200\,\AA\ (rest frame) in the frame $z=0.03660$, with a constant instrumental FWHM of 1.57\,\AA, the median of the DESI resolution data over this range (1.54--1.64\,\AA). At $[\mathrm{O\,\textsc{iii}}]\,\lambda5007$, where the FWHM is 1.63\,\AA, this changes the intrinsic dispersions by less than 1 \kms. The host component has a free velocity and dispersion. The E-MILES stars lie at $-11\pm5$ \kms\ in this host frame, with a fitted dispersion of $81\pm8$ \kms. However, this dispersion is not the stellar dispersion itself. BADASS broadens the templates to the instrumental resolution only where the instrument has the lower resolution, and the E-MILES templates (2.51\,\AA\ FWHM) are coarser than the DESI spectrum (1.51\,\AA\ in the rest frame), so the fitted dispersion adds to the resolution of the templates. Correcting for both gives $(\sigma_{\mathrm{fit}}^2+\sigma_{\mathrm{temp}}^2-\sigma_{\mathrm{inst}}^2)^{1/2}=95\pm9$ \kms\ at 5200\,\AA\ (92--99 \kms\ over 4500--6000\,\AA). We therefore refitted the spectrum by maximum likelihood with the stars modeled by the 50 Indo-US stellar templates \citep{2004ApJS..152..251V} (1.35\,\AA\ FWHM), which BADASS broadens to the DESI resolution and fits with pPXF \citep{2017MNRAS.466..798C}. This fit gives $\sigma_*=87\pm5$ \kms\ and a stellar velocity of $+9\pm4$ \kms\ in the fit frame, i.e. $z_*=0.03663\pm0.00002$, both of which we adopt. Its emission lines agree with those of the MCMC fit: the narrow-line velocities differ by 0.2 \kms, the fluxes in Table \ref{tab:linediag} by less than $0.5\sigma$ except for the faint [O\,\textsc{i}] wing ($+0.12$ dex, $1.6\sigma$), and the FWHM of broad H$\alpha$ by 7 \kms. We therefore keep the MCMC posterior for the lines and quote DESI velocities relative to the Indo-US stars, subtracting from each posterior sample a stellar velocity drawn from a normal distribution with this mean and dispersion. Relative to the E-MILES stars, these velocities would be $20\pm7$ \kms\ less negative, but velocity differences between lines and line widths are independent of the choice of stellar template.

Every narrow line has two kinematic components, which we call the core and the wing. Each component has one velocity, one width and one shape, shared by all narrow lines, and a free flux for each line: H$\gamma$, [O\,\textsc{iii}]\,$\lambda4363$, He\,\textsc{ii}\,$\lambda4686$, H$\beta$, [O\,\textsc{iii}]\,$\lambda\lambda4959, 5007$, [O\,\textsc{i}]\,$\lambda\lambda6300, 6364$, [N\,\textsc{ii}]\,$\lambda\lambda6548, 6583$, H$\alpha$, [S\,\textsc{ii}]\,$\lambda\lambda6716, 6731$ and [Ar\,\textsc{iii}]\,$\lambda7136$. We fix the doublet ratios [O\,\textsc{iii}]\,$\lambda5007/\lambda4959=2.98$ \citep{2000MNRAS.312..813S}, [N\,\textsc{ii}]\,$\lambda6583/\lambda6548=3.049$ \citep{2023AdSpR..71.1219D}, and [O\,\textsc{i}]\,$\lambda6300/\lambda6364=3.0$ \citep{2000MNRAS.312..813S}. In each component we require narrow H$\alpha$/H$\beta\geq2.86$ and H$\gamma$/H$\beta\leq0.468$, the case~B values \citep{2006agna.book.....O}. The coronal lines [Fe\,\textsc{vii}]\,$\lambda\lambda5721, 6087$ and [Fe\,\textsc{x}]\,$\lambda6374$ share one velocity and one width. We compare models with the Bayesian information criterion, $\mathrm{BIC}=\chi^2+k\ln N$, where $k$ is the number of free parameters, $N$ the number of fitted pixels, and $\chi^2$ is computed for both models against the same error spectrum. A difference $\Delta$BIC above 10 is usually taken as strong evidence for choosing one model over another \citep{Kass01061995}. All the comparisons below are between maximum-likelihood fits started from the same point. Two pseudo-Voigt components describe the narrow lines better than three Gaussian components ($\Delta\mathrm{BIC}=+103$ in favor of the pseudo-Voigt model, which has two more free parameters but a $\chi^2$ smaller by 119), and the BPT ratios of the two models differ by at most 0.07 dex.

The broad Balmer lines (H$\gamma$, H$\beta$, H$\alpha$) share one pseudo-Voigt profile and a second, Lorentzian component on the red side, which we call the red shoulder. Broad He\,\textsc{ii}\,$\lambda4686$ and He\,\textsc{i}\,$\lambda\lambda5876, 6678, 7065$ share the velocity and shape of the broad Balmer lines, with their own widths (one for the He\,\textsc{i} lines). Na\,\textsc{i}\,D absorption is modeled with two Gaussian absorption lines. The complete spectral line list has 65 free parameters. We ran emcee with 136 walkers, and the chain reached the 40,000-iteration cap before meeting the autocorrelation criterion of \S\ref{sec:specfitting}. We discarded the first 10,000 iterations, leaving 30,000, or 15--26 autocorrelation times ($\tau\approx1150\textrm{--}2000$ iterations) for the quantities we check. Replacing the pseudo-Voigt broad profile with three Gaussian components is disfavored ($\Delta\mathrm{BIC}=+98$), so we use the three-Gaussian fit to estimate the profile systematic on the broad-line width and the narrow-line ratios (\S\ref{sec:outflowstruct}, \S\ref{sec:mass}). Two Gaussian components fail at fitting the broad-line wings ($\Delta\mathrm{BIC}=+1025$). 

\begin{figure*}
    \centering
    \includegraphics[width=\linewidth]{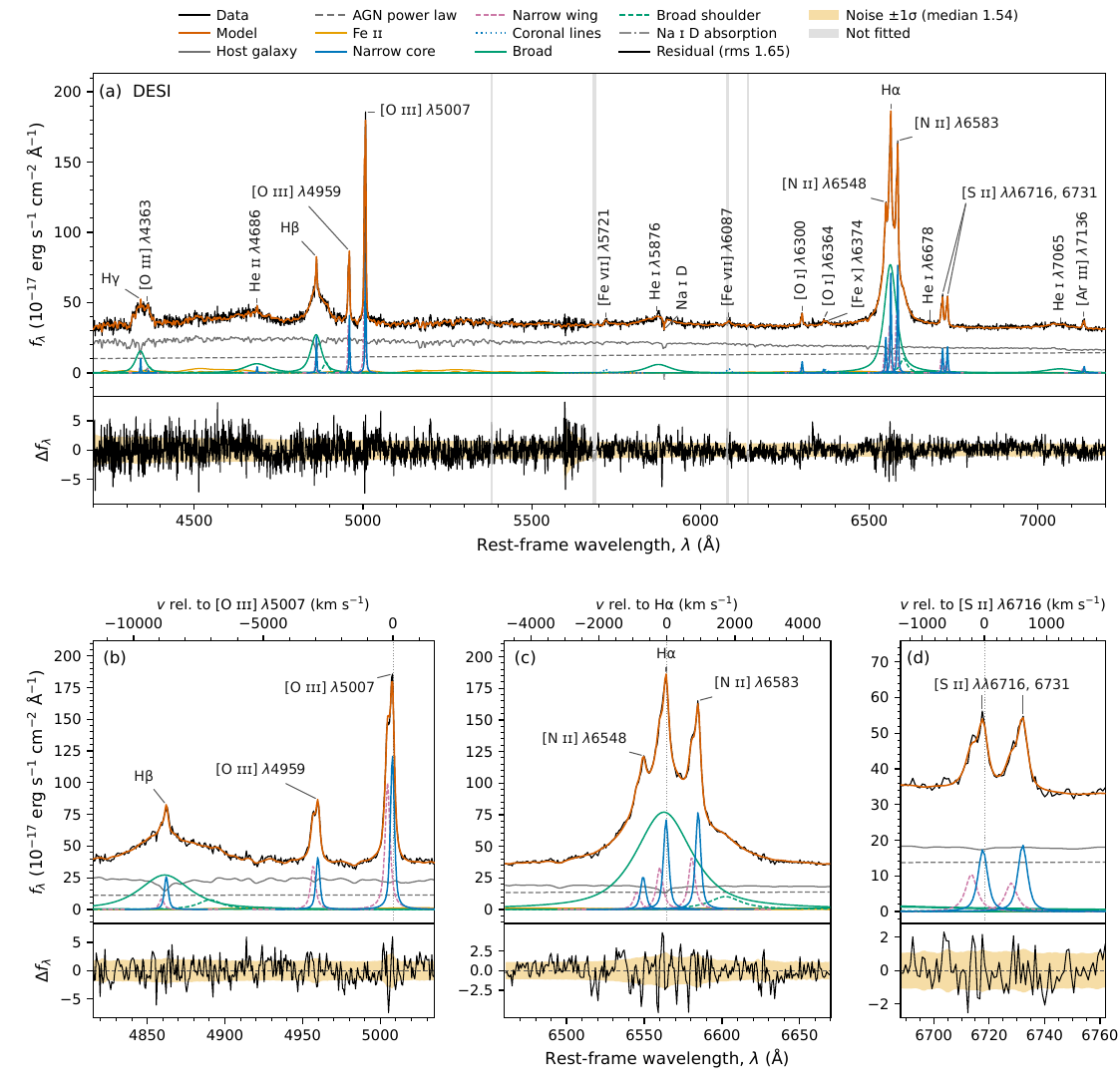}
    \caption{BADASS fit to the DESI spectrum of NED02 (2021 June 18), evaluated at the posterior-median parameters. (a) The fitted range, (b) H$\beta$ and [O\,\textsc{iii}]\,$\lambda\lambda4959, 5007$, (c) H$\alpha$ and [N\,\textsc{ii}]\,$\lambda\lambda6548, 6583$, and (d) [S\,\textsc{ii}]\,$\lambda\lambda6716, 6731$. Black shows the data (corrected for Galactic extinction), orange-red the total model, gray solid and dashed lines the host galaxy and power-law continuum, and orange the Fe\,\textsc{ii} template. Every narrow line has a core (blue) and a blueshifted wing (purple, dashed), with kinematics shared by all narrow lines. The broad Balmer lines (green) have a main pseudo-Voigt component and a Lorentzian red shoulder (green, dashed). Top axes: velocity in the fit frame $z=0.03660$, in which the stars lie at $+9\pm4$ \kms. Lower panels: residuals, with the $\pm1\sigma$ noise bands shaded. Gray bands: masked pixels excluded from the fit.}
    \label{fig:DESIfits}
\end{figure*}

Figure \ref{fig:DESIfits} shows the accepted DESI fit.

\subsection{MISTRAL model}\label{sec:specfitting}
We fit each night's MISTRAL spectrum over 4700--6800\,\AA\ (rest frame) with the same continuum components (\S\ref{sec:fitcommon}). The model assumes a resolution of 8\,\AA\ FWHM at all wavelengths (\S\ref{sec:mistralobs}). Each narrow line ([O\,\textsc{iii}]\,$\lambda\lambda4959, 5007$, H$\beta$, [N\,\textsc{ii}]\,$\lambda\lambda6548, 6583$, H$\alpha$, [S\,\textsc{ii}]\,$\lambda\lambda6716, 6731$) has a single component, because MISTRAL does not resolve the core and the wing ($185$ \kms\ apart). Broad H$\alpha$ is one pseudo-Voigt component. The red shoulder is not modeled, because at this resolution it blends with [N\,\textsc{ii}]\,$\lambda6583$. H$\beta$ (broad and narrow) is included so that the continuum near H$\beta$ is fitted correctly, but we do not report the H$\beta$ fluxes, which are not constrained night to night.

\textit{Velocities.} [O\,\textsc{iii}] has its own velocity, and the red narrow lines ([N\,\textsc{ii}], narrow H$\alpha$, [S\,\textsc{ii}]) share a second one. The wavelength scale is anchored at the red end by the telluric O$_2$ B band, whose shifts range from $-3.1$ to $+1.1$\,\AA\ between nights (Section \ref{sec:reduction}). The blue end has night-dependent offsets. The red-minus-blue narrow-line velocity scatters by 63 \kms\ between nights and reaches $+430$ and $-348$ \kms\ on 2024 February 3 and 17 (Figure \ref{fig:wavecal}). We therefore measure the broad-line velocity relative to the red narrow lines, which lie in the same blend as broad H$\alpha$.

\textit{Width ties.} At MISTRAL's resolution, the split of the H$\alpha$ blend into narrow and broad H$\alpha$ is degenerate. Giving the red narrow lines one free width of their own changes the broad H$\alpha$ flux by $-9$ to $+16\%$ on the nine nights where [O\,\textsc{iii}] remains resolved ($-8\%$ on 2024 April 13, the night with the highest S/N). On seven of these nights the data prefer the tie ($\Delta\mathrm{BIC}=+3$ to $+14$). On April 12 and 13 they prefer the free width ($\Delta\mathrm{BIC}=-90$ and $-12$), which changes broad H$\alpha$ by $+16$ and $-8\%$ (0.06 and 0.03 dex), within the per-night decomposition systematic of \S\ref{sec:MISTRALIntflux}. On the other four nights the free width is also preferred ($\Delta\mathrm{BIC}=-1$ to $-41$), but the fitted [O\,\textsc{iii}] then becomes narrower than the 8\,\AA\ resolution assumed in the fits, and broad H$\alpha$ falls by up to 54\%. We therefore tie the observed widths of [N\,\textsc{ii}] and the narrow Balmer lines to that of [O\,\textsc{iii}]\,$\lambda5007$ with a ratio of 0.828, and the width of [S\,\textsc{ii}] with 0.818. We measured these ratios on the DESI narrow-line profiles (core plus wing) convolved to the MISTRAL resolution. Fits with one free width for the red narrow lines give a consistent median ratio (0.81) on the nine nights where [O\,\textsc{iii}] is resolved. Narrow H$\beta$ has the intrinsic width of narrow H$\alpha$. Any fixed tie stabilizes the decomposition from night to night. The chosen ratio also sets the absolute broad H$\alpha$ flux. Ratios estimated from the MISTRAL spectra alone (0.593 and 0.719) give broad H$\alpha$/[O\,\textsc{iii}] fluxes 0.051 dex higher on average, with 0.028 dex rms per night, and broad-line velocities 52 \kms\ more positive (Sections \ref{sec:MISTRALIntflux} and \ref{sec:dvrel}).

\textit{Masks and residuals.} We exclude the night-sky lines ([O\,\textsc{i}]\,$\lambda5577$ within $\pm16$\,\AA, [O\,\textsc{i}]\,$\lambda6300$ within $\pm10$\,\AA, [O\,\textsc{i}]\,$\lambda6364$ and Na\,\textsc{i}\,D within $\pm8$\,\AA, observed wavelengths) and the core of the O$_2$ B band. He\,\textsc{i}\,$\lambda5876$ and [O\,\textsc{i}]\,$\lambda6300$ are not in the MISTRAL model and leave small local residuals on the nights with the highest S/N (\ref{app:telluric}). Both lie well outside the [O\,\textsc{iii}] and H$\alpha$+[N\,\textsc{ii}] regions from which we measure fluxes. [O\,\textsc{i}]\,$\lambda6300$ lies 12,000 \kms\ blueward of H$\alpha$, where the fitted broad profile is below 1\% of its peak, so we expect leaving these two lines out to change the reported fluxes by much less than the continuum systematic of \S\ref{sec:MISTRALIntflux}. Absorption by the host's Balmer lines under broad H$\alpha$ is 0.6--6.6\% of the broad H$\alpha$ flux (median 2.0\%) and changes $\log$ broad H$\alpha$ by 0.009 dex rms between nights. It is largest on 2024 January 22, February 3 and April 14, where the fitted host mix is young (equivalent width of the host's H$\beta$ absorption $>5$\,\AA) and the power law vanishes.

\begin{figure*}
    \centering
    \includegraphics[width=\linewidth]{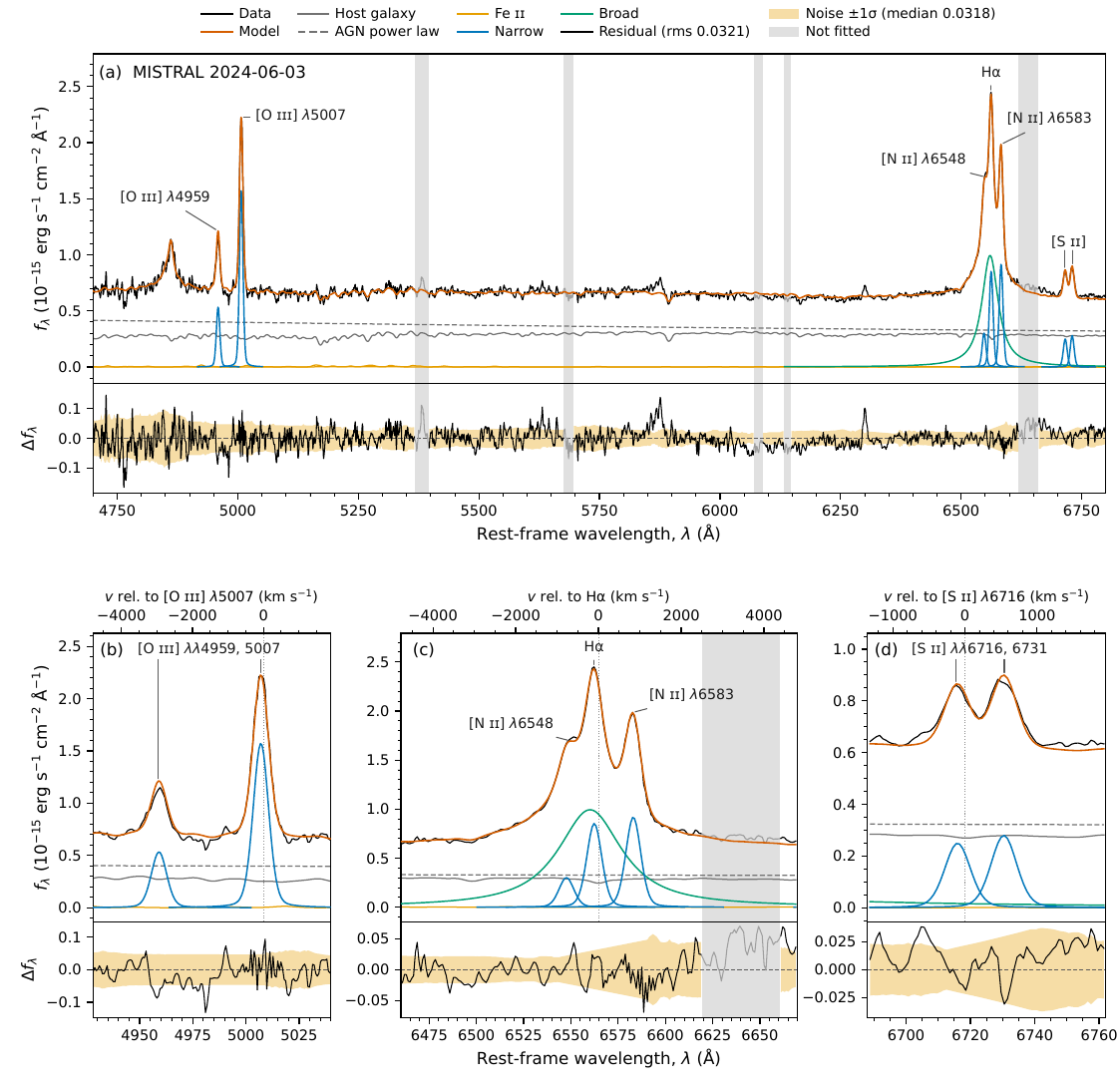}
    \caption{BADASS fit to the MISTRAL spectrum of 2024 June 3 (evening date), the night with the smallest fractional uncertainties on broad H$\alpha$ and [O\,\textsc{iii}], evaluated at the posterior-median parameters. Panels and colors as in Figure \ref{fig:DESIfits}, except (b), which shows [O\,\textsc{iii}] only. At MISTRAL's resolution each narrow line is a single component (blue). [N\,\textsc{ii}], narrow H$\alpha$ and [S\,\textsc{ii}] share one velocity and [O\,\textsc{iii}] has its own (\S\ref{sec:specfitting}), and their widths are tied to the [O\,\textsc{iii}] width with ratios measured on the DESI profiles. Broad H$\alpha$ (green) is one pseudo-Voigt component. H$\beta$ is in the model but not drawn. Gray bands mark pixels excluded from the fit, i.e. night-sky lines ([O\,\textsc{i}]\,$\lambda\lambda5577, 6300, 6364$ and Na\,\textsc{i}\,D, observed frame) and the core of the telluric O$_2$ B band (6862--6905\,\AA\ observed), which falls on the red wing of broad H$\alpha$ in (c). The noise band is the input error spectrum used in the fit, estimated from the line-free continuum, interpolated across the emission lines, and scaled by BADASS to a reduced $\chi^2$ of 1 (by 1.57 on this night, \S\ref{sec:MCMCKDE}).}
    \label{fig:BADASSspec}
\end{figure*}

\textit{Sampling.} The model has 24 free parameters, and we use 54 walkers. Each MCMC chain runs until it is longer than 20 autocorrelation times, with the autocorrelation time stable to 5\% (5000--40,000 iterations). The chain then continues for 15,000 iterations. All 13 nights converged after 9500--28,000 iterations. On 2024 February 5, the 40,000-iteration cap left 12,000 iterations after convergence. Figure \ref{fig:BADASSspec} shows the fit for 2024 June 3. Figures \ref{fig:gallery} and \ref{fig:gallery2} show all nights.

\subsection{Uncertainties}\label{sec:MCMCKDE}
The MISTRAL error spectra (\S\ref{sec:reduction}) are too small, by a factor of about 1.2 on the faintest nights, and the brightest nights also show a per-pixel model mismatch of about 3\% (\ref{app:telluric}). BADASS rescales the noise of each fit to a reduced $\chi^2$ of 1 (by factors of 1.1--2.0 for MISTRAL, median 1.4), so the posteriors include both effects. For DESI we use the pipeline errors (inverse variance), with bad pixels de-weighted. BADASS changes them by a median factor of only 0.97.

For DESI, 74 of the 78 quantities we check pass all the convergence tests in \ref{app:mcmc}. The walkers moved on 90\% of the stored steps, and none is stuck. The exceptions are the fluxes of core [O\,\textsc{iii}]\,$\lambda5007$, core [N\,\textsc{ii}]\,$\lambda\lambda6548, 6583$, and wing H$\gamma$. Their 68\% widths differ by 21--33\% between walker groups. Several derived quantities ($\sigma_*$, the red-shoulder velocity, the broad Balmer decrement, and ratios of the summed components) show similar width differences, but their medians are unaffected. With at least 15 autocorrelation times, the 68\% widths are known to about $\pm10$\%. For MISTRAL, four nights (2024 January 30, February 3, April 12, and June 3) pass all eight checks. On the other nights, one to four quantities have 68\% widths that differ by 10--46\% between chain segments or walker groups. The width and flux of broad H$\alpha$ are the most common failures. On February 5 and April 11, walker-group medians also differ by about one-third of the 68\% width. These failures have little effect on our results because posterior errors make up only a small part of the night-to-night scatter in broad H$\alpha$/[O\,\textsc{iii}] (reduced $\chi^2=6.1$, Section \ref{sec:MISTRALIntflux}).

\section{The DESI spectrum: narrow-line components and outflow}\label{sec:desires}

\subsection{Kinematics}\label{sec:DESI}
Relative to the stars, the narrow-line core lies at $-35\pm5$ \kms\ and the wing at $-220\pm5$ \kms. Their intrinsic dispersions at [O\,\textsc{iii}] are $67\pm2$ and $88\pm4$ \kms, after subtracting the instrumental dispersion of the fit (1.57\,\AA\ FWHM, 38 \kms) in quadrature. Using the 1.63\,\AA\ instrumental FWHM measured at [O\,\textsc{iii}] (40 \kms), as we do for $\sigma_{\mathrm{wing}}$ in Table \ref{tab:outflow}, makes each dispersion 1 \kms\ smaller. Both components are dominated by Lorentzian profiles (shape $0.27\pm0.05$ and $0.09^{+0.06}_{-0.05}$) and have extended wings. Because the two components overlap, the split between them describes an asymmetric profile rather than a unique decomposition. The non-parametric quantities below do not depend on it, and the ratios in \S\ref{sec:outflowstruct} carry the correlation between the components through the posterior. The wing carries 52\% of the [O\,\textsc{iii}]\,$\lambda5007$ flux, 38\% of the narrow H$\alpha$ flux and 30\% of the narrow H$\beta$ flux. At the DESI resolution of 94 \kms\ FWHM, the 185 \kms\ separation of the two components is resolved. At MISTRAL's resolution (270--335 \kms\ FWHM, \S\ref{sec:mistralobs}), it is not.

The [O\,\textsc{iii}]\,$\lambda5007$ profile as a whole has $v_{50}=-115\pm5$, $v_{10}=-377\pm7$ and $v_{90}=+96\pm6$ \kms, and $W_{80}=v_{90}-v_{10}=473\pm7$ \kms. We compute these quantiles from the intrinsic model profile, integrated within $\pm1500$ \kms. Because the components are Lorentzian, integrating within $\pm1000$ or $\pm3000$ \kms\ instead changes $v_{10}$ by $+15$ or $-15$ \kms\ and $W_{80}$ by $-22$ or $+24$ \kms. Using the observed, instrument-broadened widths makes $W_{80}$ 36 \kms\ larger. Subtracting the instrumental dispersion in quadrature from each component is exact only for the Gaussian part of the profile. If we instead deconvolve each component within the pseudo-Voigt family so that the instrument-broadened model is reproduced, $W_{80}$ is 17 \kms\ larger and $v_{10}$ 8 \kms\ more negative. We treat these differences as a systematic uncertainty (\ref{pseudovoigt}). The DESI pipeline redshift (\S\ref{sec2.1}), which is sensitive to the strong emission lines, lies 110 \kms\ below the stellar redshift, consistent with the [O\,\textsc{iii}]\,$\lambda5007$ median velocity.

The coronal lines lie at $-198\pm41$ \kms. They are weak (peak S/N 1.5--1.8), and [Fe\,\textsc{x}]\,$\lambda6374$ has a Lorentzian profile with $W_{80}\approx2000$ \kms, so its fitted flux, $(5.1\pm0.8)\times10^{-16}$~erg~s$^{-1}$~cm$^{-2}$, may include continuum or Fe\,\textsc{ii} structure. We therefore treat it as tentative and quote the 97.5th percentile of its posterior, $6.7\times10^{-16}$~erg~s$^{-1}$~cm$^{-2}$, as an upper limit, i.e. [Fe\,\textsc{x}]/[O\,\textsc{iii}]\,$\lambda5007<0.06$.

\subsection{Line ratios, reddening and ionization}\label{sec:outflowstruct}
\begin{figure*}
    \centering
    \includegraphics[width=\linewidth]{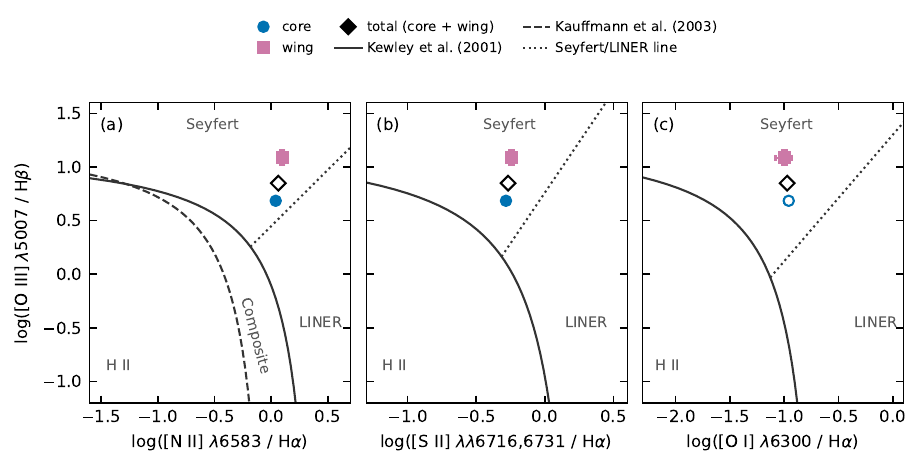}
    \caption{BPT diagrams of the DESI narrow-line components. (a) [N\,\textsc{ii}]\,$\lambda6583$/H$\alpha$, (b) [S\,\textsc{ii}]\,$\lambda\lambda6716,6731$/H$\alpha$, and (c) [O\,\textsc{i}]\,$\lambda6300$/H$\alpha$, each against [O\,\textsc{iii}]\,$\lambda5007$/H$\beta$, for the core, the wing and their sum (68\% intervals, per posterior sample). Circles mark the core, squares the wing and diamonds their sum. The solid line is the maximum-starburst line \citep{2001ApJ...556..121K}, the dashed line in (a) is the empirical star-forming boundary \citep{2003MNRAS.346.1055K}, and the dotted lines are the Seyfert--LINER divisions of \citet{2007MNRAS.382.1415S} in (a) and \citet{2006MNRAS.372..961K} in (b) and (c). Open symbols label the ratios whose 68\% widths differ by more than 10\% between walker groups or chain segments (core [O\,\textsc{i}]/H$\alpha$, total [O\,\textsc{iii}]/H$\beta$ and total [N\,\textsc{ii}]/H$\alpha$, so the total is open in every panel). Their medians are unaffected.}
    \label{fig:bpt}
\end{figure*}

Table \ref{tab:linediag} lists the fluxes and diagnostics of the two components. As in Figure \ref{fig:bpt}, both components and their sum lie in the Seyfert region of the three BPT diagrams (\citealt{1981PASP...93....5B,1987ApJS...63..295V}), at least 0.46 dex above the demarcation lines of \citet{2001ApJ...556..121K,2006MNRAS.372..961K}. The three-Gaussian broad-line model moves the wing ratios by $-0.04$ to $-0.08$ dex and the core ratios by $-0.02$ to $-0.03$ dex, which does not change the classification.

\textit{Reddening.} With an intrinsic H$\alpha$/H$\beta$ of 3.1 for AGN narrow-line regions \citep{1983ApJ...269L..37H,1984PASP...96..393G} and the extinction curve of \citet{1989ApJ...345..245C}, the Balmer decrements give $E(B-V)=0.18\pm0.06$ for the core and $0.55\pm0.16$ for the wing (a $\approx2\sigma$ difference). The blueshifted wing is thus the more reddened component. With the case B value of 2.86 \citep{2006agna.book.....O}, both values rise by 0.08 mag.

\textit{Density.} The [S\,\textsc{ii}]\,$\lambda6716/\lambda6731$ ratios  $0.93\pm0.05$ (core) and $1.31\pm0.11$ (wing) imply electron densities $n_e=652^{+153}_{-126}$ and $97^{+108}_{-75}$ cm$^{-3}$ at $10^4$ K \citep{2016ApJ...816...23S}.

\textit{Ionization.} We estimate the ionization parameter with the calibration of \citet{2019MNRAS.486.4290B},
\begin{equation}\label{eq:logU}
\log U=a_1+a_2\,x+a_3\,x^2+a_4\,y+a_5\,y^2,
\end{equation}
where $x=\log([\mathrm{O\,\textsc{iii}}]\,\lambda5007/\mathrm{H}\beta)$ and $y=\log([\mathrm{N\,\textsc{ii}}]\,\lambda6583/\mathrm{H}\alpha)$ are reddening-corrected ratios and $(a_1,a_2,a_3,a_4,a_5)=(-3.766,0.191,0.778,-0.251,0.342)$. The calibration is valid for $-3.8\leq\log U\leq-2.0$, with an uncertainty of 0.11 dex, the typical deviation from their photoionization models. Equation \ref{eq:logU} gives $\log U=-3.29\pm0.03$ for the core and $-2.72^{+0.12}_{-0.10}$ for the wing (statistical errors), so the wing is more highly ionized by $0.57\pm0.11$ dex. The reddening-corrected $\log$([O\,\textsc{iii}]/[S\,\textsc{ii}]) is correspondingly higher in the wing, $0.83\pm0.07$ against $0.47\pm0.03$.

A wing of matter-bounded clouds would also have weaker [S\,\textsc{ii}] and [O\,\textsc{i}] relative to H$\alpha$, which arise in partially ionized gas, and stronger He\,\textsc{ii} relative to H$\beta$ \citep{1996A&A...312..365B}. Instead, $\log$([S\,\textsc{ii}]/H$\alpha$) ($-0.28\pm0.02$ and $-0.24\pm0.03$), $\log$([O\,\textsc{i}]/H$\alpha$) ($-0.96\pm0.04$ and $-1.00\pm0.08$) and He\,\textsc{ii}/H$\beta$ ($0.16\pm0.05$ and $0.21^{+0.14}_{-0.12}$) are the same in the two components within their errors. The wing's higher [O\,\textsc{iii}]/[S\,\textsc{ii}] ratio follows from its higher [O\,\textsc{iii}]/H$\beta$, so invoking a matter-bounded cloud model is not required. 

We assume that both components are photoionized by the AGN. Shocks in the outflow would raise [N\,\textsc{ii}], [S\,\textsc{ii}] and [O\,\textsc{i}] relative to the Balmer lines \citep{2008ApJS..178...20A}, but the wing lies well inside the Seyfert region of all three diagrams and its [S\,\textsc{ii}]/H$\alpha$ and [O\,\textsc{i}]/H$\alpha$ match the core, so we find no sign that shocks dominate it.

\textit{Metallicity.} The N2 calibration of \citet{2020MNRAS.492.5675C} gives $12+\log(\mathrm{O/H})=8.68$ for the core and 8.72 for the wing (statistical errors $\leq0.02$ dex), both close to solar ($12+\log(\mathrm{O/H})_\odot=8.69$, \citealt{2009ARA&A..47..481A}). The calibration, $Z/Z_\odot=4.01^{\mathrm{N2}}-0.07$ with $\mathrm{N2}=\log([\mathrm{N\,\textsc{ii}}]\,\lambda6583/\mathrm{H}\alpha)$, holds for $-0.7\lesssim\mathrm{N2}\lesssim0.6$, which includes both components ($\mathrm{N2}=0.04$ and 0.10). Its systematic uncertainty comes from the range of ionization parameters, densities, and ionizing spectra. It is comparable to the error propagated from the measured N2 \citep{2020MNRAS.492.5675C}.

\begin{table*}[t]
\centering
\caption{DESI narrow-line fluxes and diagnostics for the NLR core and the blueshifted wing (MCMC posterior medians and 68\% intervals, computed per sample). Fluxes are observed (corrected for Galactic extinction only), in $\log_{10}(f/\mathrm{erg\,s^{-1}\,cm^{-2}})$. $E(B-V)$ uses the Balmer decrement with intrinsic 3.10 and the extinction curve of \citet{1989ApJ...345..245C}. The electron density $n_e$ uses the [S\,\textsc{ii}] calibration of \citet{2016ApJ...816...23S}. $\log U$ is Equation \ref{eq:logU} applied to the reddening-corrected ratios, and $12+\log(\mathrm{O/H})$ uses the N2 calibration of \citet{2020MNRAS.492.5675C}.}
\label{tab:linediag}
\setlength{\tabcolsep}{4pt}
\footnotesize
\begin{tabular}{lcc}
\hline
Quantity & NLR core & Blueshifted wing \\
\hline
$\log f$(H$\beta$) & $-14.956 \pm 0.027$ & $-15.320 \pm 0.071$ \\
$\log f$($[\mathrm{O\,\textsc{iii}}]\,\lambda5007$) & $-14.271 \pm 0.014$ & $-14.233 \pm 0.014$ \\
$\log f$(H$\alpha$) & $-14.389 \pm 0.016$ & $-14.595 \pm 0.029$ \\
$\log f$($[\mathrm{N\,\textsc{ii}}]\,\lambda6583$) & $-14.350 \pm 0.014$ & $-14.496 \pm 0.022$ \\
$\log f$($[\mathrm{S\,\textsc{ii}}]\,\lambda6716$) & $-14.989 \pm 0.022$ & $-15.085 \pm 0.030$ \\
$\log f$($[\mathrm{S\,\textsc{ii}}]\,\lambda6731$) & $-14.957 \pm 0.021$ & $-15.201 \pm 0.035$ \\
$\log f$($[\mathrm{O\,\textsc{i}}]\,\lambda6300$) & $-15.346 \pm 0.039$ & $-15.591^{+0.071}_{-0.084}$ \\
$\log f$(He\,\textsc{ii}\,$\lambda4686$) & $-15.743^{+0.103}_{-0.135}$ & $-16.006^{+0.214}_{-0.349}$ \\
\hline
$\log([\mathrm{O\,\textsc{iii}}]/\mathrm{H}\beta)$ & $0.685 \pm 0.026$ & $1.087^{+0.075}_{-0.063}$ \\
$\log([\mathrm{N\,\textsc{ii}}]/\mathrm{H}\alpha)$ & $0.039 \pm 0.012$ & $0.097 \pm 0.026$ \\
$\log([\mathrm{S\,\textsc{ii}}]/\mathrm{H}\alpha)$ & $-0.283 \pm 0.016$ & $-0.243 \pm 0.030$ \\
$\log([\mathrm{O\,\textsc{i}}]/\mathrm{H}\alpha)$ & $-0.957 \pm 0.037$ & $-0.996 \pm 0.077$ \\
$[\mathrm{S\,\textsc{ii}}]\,\lambda6716/\lambda6731$ & $0.93 \pm 0.05$ & $1.31 \pm 0.11$ \\
$\log([\mathrm{O\,\textsc{iii}}]/[\mathrm{S\,\textsc{ii}}])$ & $0.400 \pm 0.014$ & $0.605 \pm 0.023$ \\
H$\alpha$/H$\beta$ & $3.70 \pm 0.23$ & $5.32^{+1.00}_{-0.73}$ \\
$E(B-V)$ (mag) & $0.18 \pm 0.06$ & $0.55 \pm 0.16$ \\
$\log([\mathrm{O\,\textsc{iii}}]/[\mathrm{S\,\textsc{ii}}])$, corrected & $0.472 \pm 0.029$ & $0.827 \pm 0.069$ \\
$\log U$ & $-3.29 \pm 0.03$ & $-2.72^{+0.12}_{-0.10}$ \\
$12+\log(\mathrm{O/H})$ & $8.68 \pm 0.01$ & $8.72 \pm 0.02$ \\
$n_e$ (cm$^{-3}$) & $652^{+153}_{-126}$ & $97^{+108}_{-75}$ \\
He\,\textsc{ii}/H$\beta$ & $0.16 \pm 0.05$ & $0.21^{+0.14}_{-0.12}$ \\
\hline
\end{tabular}
\end{table*}
\normalsize

\subsection{Mass outflow rate}\label{sec:outflowrate}
We estimate the wing's mass outflow rate from its reddening-corrected H$\alpha$ luminosity, $L_{\mathrm{H}\alpha}=10^{40.46}$ erg s$^{-1}$. We assume that the wing traces outflowing gas. For fully ionized gas with $n_p\approx n_e$, the ionized mass is
\begin{equation}
\begin{split}
M_{\mathrm{ion}}&=\frac{\mu\, m_p L_{\mathrm{H}\alpha}}{\gamma_{\mathrm{H}\alpha} n_e}\\
&\approx3.3\times10^5\left(\frac{L_{\mathrm{H}\alpha}}{10^{40}\,\mathrm{erg\,s^{-1}}}\right)\left(\frac{100\,\mathrm{cm^{-3}}}{n_e}\right)M_\odot,
\end{split}
\end{equation}
where $\mu=1.4$ is the mass per hydrogen atom in units of $m_p$ and $\gamma_{\mathrm{H}\alpha}=3.56\times10^{-25}$ erg~cm$^3$~s$^{-1}$ is the case B H$\alpha$ emissivity coefficient at $10^4$ K \citep{1995MNRAS.272...41S,2006agna.book.....O}. For an outflow of radius $R$ and velocity $v_{\mathrm{out}}$,
\begin{equation}
    \dot{M}=C\,\frac{M_{\mathrm{ion}}\,v_{\mathrm{out}}}{R},\quad \dot{E}=\frac{1}{2}\dot{M}v_{\mathrm{out}}^2,\quad \dot{p}=\dot{M}v_{\mathrm{out}},
\end{equation}
with $C=3$ for a uniformly filled spherical or conical outflow and $C=1$ for a thin shell \citep{2012MNRAS.425L..66M,2017A&A...601A.143F}.

We do not measure these inputs directly, so we explore the ranges in Table \ref{tab:outflow}. Our fiducial estimate uses the [S\,\textsc{ii}] density of the wing, the 0.55 kpc DESI fiber radius, and [O\,\textsc{iii}] $|v_{10}|$ as the outflow velocity. For $C=3$, these values give $\dot{M}\approx2$ \msunyr, a kinetic power $\dot{E}\approx1.9\times10^{-3}\,L_{\mathrm{bol}}$, and a momentum rate $\dot{p}c\approx3.0\,L_{\mathrm{bol}}$ ($L_{\mathrm{bol}}$ from \S\ref{sec:mass}). Across densities of 97--1000 cm$^{-3}$, radii of 0.1--1 kpc (comparable to ionized outflows mapped in nearby Seyferts, e.g. \citealt{2018ApJ...856...46R}), and velocities from the wing centroid (220 \kms) to $|v_{\mathrm{wing}}|+2\sigma_{\mathrm{wing}}$ (395 \kms), the rate ranges from 0.06 to 12 \msunyr\ for $C=3$. It is three times lower for $C=1$. We also estimate the density from the ionization parameter, $n_e\approx1.2\,n_{\mathrm{H}}=1.2\,Q(\mathrm{H})/(4\pi R^2 c\,U)$, using the wing's $\log U$. For the rate of hydrogen-ionizing photons, $Q(\mathrm{H})$, we assume that 40\% of $L_{\mathrm{bol}}$ is emitted above 13.6 eV, with a mean photon energy of 40 eV. Both values depend on the unobserved ionizing spectrum, and $n_e$ scales linearly with the assumed fraction ($\dot{M}$ inversely). At 0.55 kpc, this gives $n_e=175$ cm$^{-3}$ and $\dot{M}=0.1\textrm{--}2$ \msunyr\ across the same ranges in radius and velocity. Overall, the ionized outflow rate is $\sim1\textrm{--}2$ \msunyr, uncertain by roughly an order of magnitude in either direction.

\begin{table*}
\centering
\caption{Inputs to the ionized mass outflow rate of the wing component, and their effect. $L_{\mathrm{H}\alpha}$ is the wing's reddening-corrected H$\alpha$ luminosity, and $\sigma_{\mathrm{wing}}$ is its intrinsic dispersion with the 1.63\,\AA\ instrumental FWHM measured at [O\,\textsc{iii}] (\S\ref{sec:desiobs}). The range of $\dot{M}$ combines the ranges of $n_e$, $v_{\mathrm{out}}$ and $R$ at the fiducial $L_{\mathrm{H}\alpha}$. The $\pm0.17$ dex in $L_{\mathrm{H}\alpha}$ widens it to $0.04\textrm{--}18$ \msunyr.}
\label{tab:outflow}
\small
\setlength{\tabcolsep}{4pt}
\begin{tabular}{p{0.12\linewidth}p{0.28\linewidth}p{0.42\linewidth}l}
\hline
Input & Fiducial & Range explored & $\dot{M}\propto$ \\
\hline
$L_{\mathrm{H}\alpha}$ & $10^{40.46}$~erg~s$^{-1}$ ($E(B-V)=0.55$) & $\pm0.17$~dex (error of $E(B-V)$) & $L_{\mathrm{H}\alpha}$ \\
$n_e$ & 97 cm$^{-3}$ ([S\,\textsc{ii}]) & 97--1000 cm$^{-3}$, or 175 cm$^{-3}$ from $\log U$ at 0.55 kpc & $n_e^{-1}$ \\
$v_{\mathrm{out}}$ & $|v_{10}|$ of [O\,\textsc{iii}], 377 \kms\ & 220 \kms\ (wing centroid) to 395 \kms\ ($|v_{\mathrm{wing}}|+2\sigma_{\mathrm{wing}}$) & $v_{\mathrm{out}}$ \\
$R$ & 0.55 kpc (DESI fiber radius) & 0.1--1 kpc & $R^{-1}$ \\
$C$ & 3 (filled sphere or cone) & 1 (thin shell) & $C$ \\
\hline
$\dot{M}$ & $\approx2$ \msunyr & 0.06--12 \msunyr\ ($C=3$) & \\
\hline
\end{tabular}
\end{table*}

\section{MISTRAL monitoring}\label{sec:mistral}

\subsection{Flux normalization}\label{sec:fluxnorm}
\begin{figure*}
    \centering
    \includegraphics[width=\linewidth]{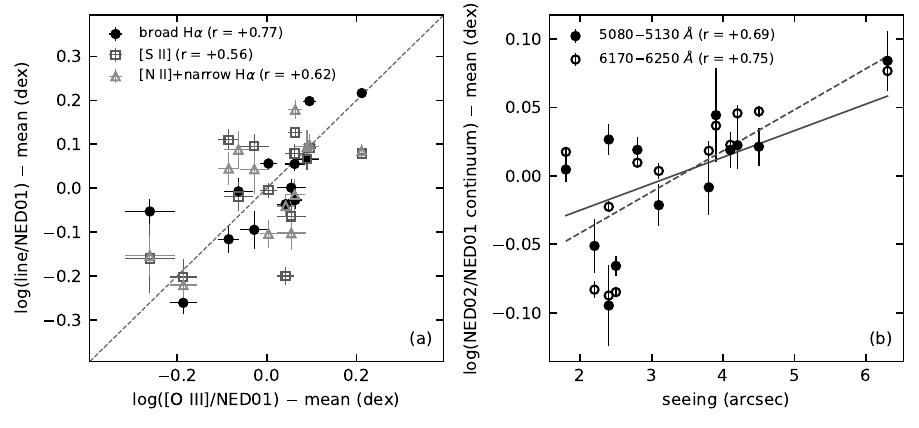}
    \caption{Why we normalize by [O\,\textsc{iii}] rather than by NED01. (a) $\log$(line flux/NED01 continuum) for broad H$\alpha$, [S\,\textsc{ii}] and [N\,\textsc{ii}]+narrow H$\alpha$ against $\log$([O\,\textsc{iii}]/NED01 continuum), one point per night, relative to their means. The lines follow [O\,\textsc{iii}] ($r=+0.56$ to $+0.77$), so they share a per-night factor that the NED01 continuum does not follow. (b) The NED02/NED01 continuum ratio in 5080--5130 and 6170--6250\,\AA\ against the seeing ($r=+0.69$ and $+0.75$).}
    \label{fig:norm}
\end{figure*}

To correct for slit losses, transparency, and calibration errors, we need a reference observed through the same slit. We first considered NED01's continuum, since it was observed in the same slit, but it fails to track the line-flux changes (Figure \ref{fig:norm}). Divided by the NED01 continuum, the NED02 line fluxes scatter by 31--34\% between nights, and they share a per-night factor. A common mode of 28\% rms accounts for 77\% of the variance of the narrow lines and leaves 14\% line-specific scatter. Broad H$\alpha$ follows the same factor ($r=0.77$ with [O\,\textsc{iii}]). The NED02/NED01 continuum ratio at 5100 or 6200\,\AA\ is uncorrelated with the line fluxes ($|r|\leq0.17$ for broad H$\alpha$ and [O\,\textsc{iii}]) and instead tracks the seeing. The correlation coefficients are $+0.69$ and $+0.75$, with a seeing trend of $+0.019$ dex per arcsec. We have not identified the cause of the common factor. A plausible explanation is the position of the nucleus across the 1.9\arcsec\ slit. The telescope places the targets on the slit to about 1\arcsec\ (FWHM) from night to night (\S\ref{sec:reduction}), half the slit width, and such offsets affect compact line emission more than the extended continuum of NED01. The effect correlates with neither the seeing nor the refraction across the slit (Section \ref{sec:mistralobs}, with $p>0.1$ in both cases). Whatever its origin, it affects the nuclear emission lines and not the continuum of NED01, so NED01 cannot remove it.

We therefore normalize each line flux by the [O\,\textsc{iii}]\,$\lambda5007$ flux measured in the same spectrum, as in spectroscopic reverberation mapping \citep{1992PASP..104..700V,1995PASP..107..579P,2017PASP..129b4007F}. The narrow-line region should remain stable over our 147-day campaign. Its size, $\gtrsim100$ pc \citep{netzer2002agn}, implies a light-travel time of $\gtrsim300$ years. Even at $n_e\approx10^4$ cm$^{-3}$, the upper end of the densities inferred for Seyfert narrow-line regions and their outflows \citep{2012MNRAS.427.1266V,2020MNRAS.498.4150D} and well above both DESI components, the recombination time is $\approx12$ years \citep{2006agna.book.....O}. [O\,\textsc{iii}] is observed in the same exposure and fitted independently of the narrow/broad decomposition of H$\alpha$. If its emitting region is small compared with the seeing disk (1.7--6.3\arcsec, or 1.2--4.6 kpc), it suffers the same slit losses as the broad-line region. We have not measured the extent of [O\,\textsc{iii}] along the slit, so we test this assumption by checking its consequence. Broad H$\alpha$/[O\,\textsc{iii}] does not correlate with the seeing ($r=+0.06$), while the NED02/NED01 continuum ratio, which includes the extended host, does ($r=+0.69$). Seeing changes therefore affect [O\,\textsc{iii}] and broad H$\alpha$ alike, as expected if both come from regions much smaller than the seeing disk. Dividing by [O\,\textsc{iii}] reduces the rms scatter in broad H$\alpha$ from 33.8\% to 23.3\%, in [S\,\textsc{ii}] from 31.9\% to 23.8\%, and in [N\,\textsc{ii}]+narrow H$\alpha$ from 31.0\% to 23.0\%.

\subsection{Control ratios}\label{sec:nlrstab}
We expect [S\,\textsc{ii}]/[O\,\textsc{iii}] and ([N\,\textsc{ii}]+narrow H$\alpha$)/[O\,\textsc{iii}] to remain constant. Their scatter measures what our method does to quantities that cannot vary. Against their posterior errors (median 0.024 and 0.028 dex per night), their reduced $\chi^2$ values are 18.4 and 14.2. Their maximum-likelihood fits give additional scatter of 21.6\% and 20.4\% per night (jointly $21.0\%$, 68\% interval 17.8--25.0\%).

This extra scatter does not correlate with broad H$\alpha$/[O\,\textsc{iii}] ($r=+0.05$ and $+0.10$), so it is not an error in the [O\,\textsc{iii}] flux, which all three ratios share. We attribute this extra scatter to the red narrow lines themselves, which are weak and are deblended from the broad H$\alpha$ profile at MISTRAL's resolution. We therefore show it for comparison (Figure \ref{fig:lightcurves}) but do not subtract it as a floor from broad H$\alpha$/[O\,\textsc{iii}]. Instead, we estimate the systematics of the broad-line decomposition directly (\S\ref{sec:MISTRALIntflux}).

\subsection{Broad-line light curve}\label{sec:MISTRALIntflux}
\begin{figure*}
    \centering
    \includegraphics[width=0.75\linewidth]{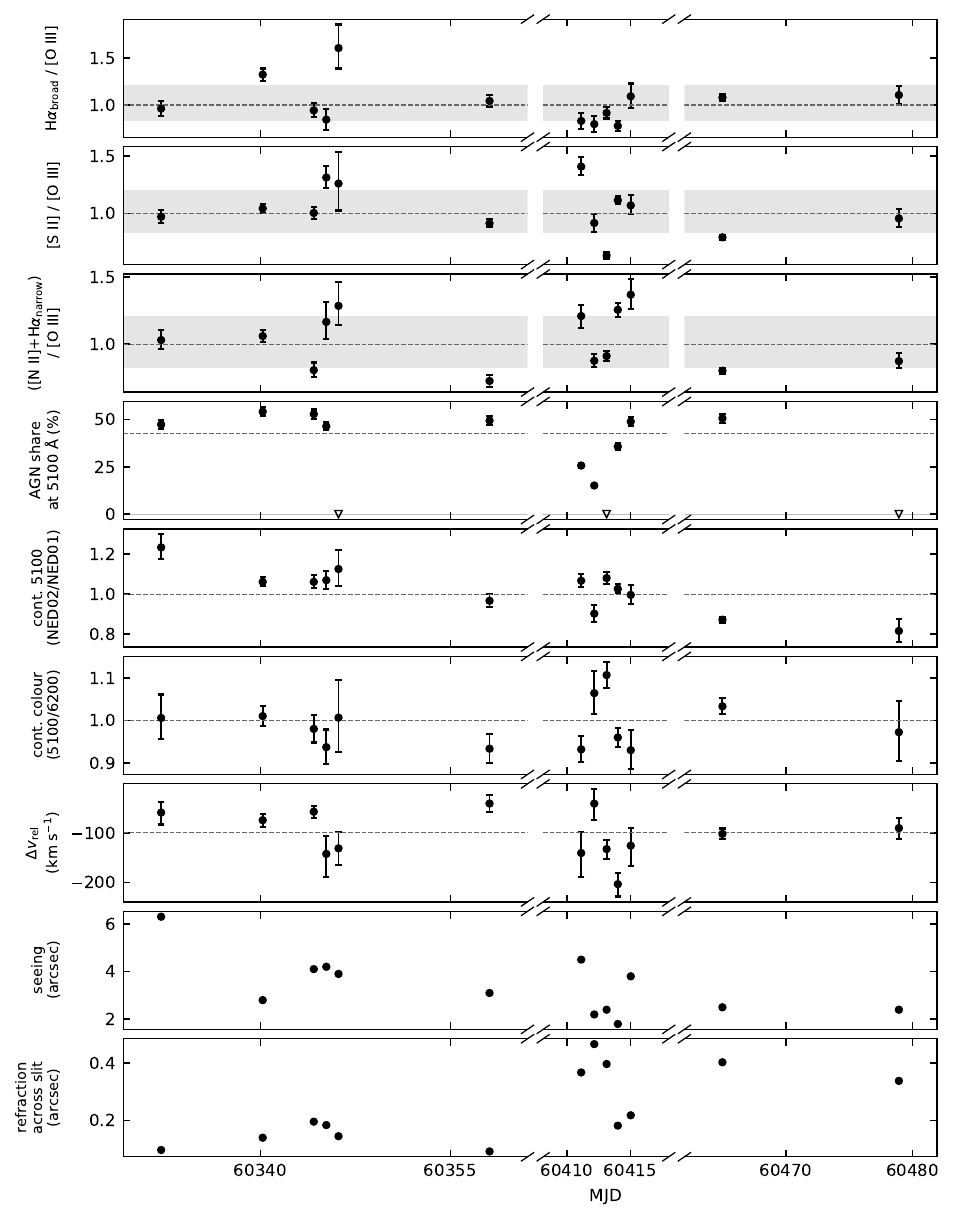}
    \caption{MISTRAL light curves of NED02 over the 13 nights (broken time axis, nights labeled by evening date). All rows with ratios are normalized to their means, and dashed horizontal lines denote sample means in the fit measurements. From top to bottom, the rows show broad H$\alpha$/[O\,\textsc{iii}], the control ratios [S\,\textsc{ii}]/[O\,\textsc{iii}] and ([N\,\textsc{ii}]+narrow H$\alpha$)/[O\,\textsc{iii}] (which must be constant), the AGN share of the 5100\,\AA\ continuum in fits with the power-law slope fixed (\S\ref{sec:continuum}, open triangles below 5\%), the NED02/NED01 continuum ratio at 5100\,\AA\ and its color, the broad H$\alpha$ velocity relative to the red narrow lines, the seeing, and the refraction across the slit. Error bars are 68\% posterior intervals. Shaded bands in the three ratio rows show the $\pm1\sigma$ extra scatter of the control ratios (21\%) for comparison. It is not added to the errors of broad H$\alpha$/[O\,\textsc{iii}] (\S\ref{sec:nlrstab}).}
    \label{fig:lightcurves}
\end{figure*}

Figure \ref{fig:lightcurves} shows the light curves. Broad H$\alpha$/[O\,\textsc{iii}] scatters by 23.3\% rms over the 13 nights, with a reduced $\chi^2$ of 6.1 against the posterior errors alone. Attributing all scatter beyond the posterior errors to the AGN gives an intrinsic scatter of 17.4\% (68\% interval 13.1--23.4\%), with a 95\% upper limit of 31.7\%. We treat this as an upper limit on variability because it includes systematic errors not represented in the posteriors. Broad H$\alpha$/[O\,\textsc{iii}] scatters about as much as the two control ratios, which cannot vary.

Three tests measure the decomposition systematics directly. Refitting all nights with the MISTRAL-only width ties (\S\ref{sec:specfitting}) moves broad H$\alpha$/[O\,\textsc{iii}] by 0.028 dex rms per night ($r=0.96$ with the adopted values). Fixing the power-law slope at $f_\lambda\propto\lambda^{-1}$ moves it by 0.078 dex rms ($r=0.74$). Assuming a resolution of 6\,\AA\ rather than 8\,\AA\ (\S\ref{sec:mistralobs}), with the width ties recomputed for 6\,\AA, moves it by 0.038 dex rms ($r=0.92$) and shifts its mean by only $-0.007$ dex. All three comparisons use batches of the same kind (MCMC with MCMC, maximum likelihood with maximum likelihood), so they isolate the model change. Adding the largest shift in quadrature to each night's error reduces the intrinsic scatter to 0\% (0--12.5\%), with a 95\% upper limit of 23.9\%. Adding all three shifts gives 0\% (0--11.3\%) and a 95\% upper limit of 23.2\%. The total flux of the H$\alpha$+[N\,\textsc{ii}] blend does not depend on how the fit divides it among broad H$\alpha$, narrow H$\alpha$ and [N\,\textsc{ii}], although it still depends on the continuum beneath it. Divided by [O\,\textsc{iii}], it scatters by 17.5\% rms. Its intrinsic scatter is 12.2\% (9.3--16.3\%), with a 95\% upper limit of 22.0\%. Broad H$\alpha$ makes up 67\% of the blend (median over nights). If the narrow lines are constant, this corresponds to 18.8\% for broad H$\alpha$ (95\% upper limit 34.8\%), consistent with the direct measurement.

The three observing seasons give the same mean broad H$\alpha$/[O\,\textsc{iii}] ($\chi^2=4.6$ for 2 degrees of freedom, $p=0.10$), and broad H$\alpha$/[O\,\textsc{iii}] correlates with neither the seeing ($r=+0.06$), the airmass ($+0.16$), the refraction across the slit ($-0.36$, $p=0.22$) nor time ($-0.19$). We therefore detect no variability of the broad H$\alpha$ flux over the 147 days, and limit its intrinsic rms to $<32\%$ (95\%), or $<24\%$ including the decomposition systematics. Computed with only the posterior errors, the fractional variability amplitude is $F_{\mathrm{var}}=0.21\pm0.03$ \citep{2003MNRAS.345.1271V}, which would suggest a detection. We do not adopt it, because the decomposition variants alone move individual nights by as much as the observed scatter.

\subsection{Continuum}\label{sec:continuum}
The NED02/NED01 continuum ratio at 5100\,\AA\ tracks the seeing ($r=+0.69$) and declines through the campaign ($r=-0.79$ with time), while the seeing improved. After removing the seeing trend ($+0.019$ dex per arcsec), the continuum ratio has 6.8\% rms residual scatter (68\% interval 5.2--8.9\%), and the June nights lie 0.07 dex below the others ($p=0.03$). This fit also removes any real trend that follows the seeing. The color of the ratio (5100\,\AA\ against 6200\,\AA) has only 4.5\% extra scatter, with no trend with time or seeing. Since the host emission is constant, the AGN continuum's fractional rms is limited to $6.8\%/a$, where $a$ is the AGN share of the 5100\,\AA\ continuum in the MISTRAL aperture. For $a\approx0.35$, the share in the DESI fiber (\S\ref{sec:mass}), the limit is $\lesssim20\%$. The MISTRAL aperture includes more host light, so $a$ is probably smaller and the limit correspondingly weaker.

The AGN continuum cannot be separated from the host night by night. With the power-law slope fixed at $f_\lambda\propto\lambda^{-1}$ and the host dispersion fixed at the DESI value, the AGN share at 5100\,\AA\ ranges from 0 to 53\% between nights (below 5\% on three nights), and it jumps from 46\% to 0 (2024 February 4 to 5) and from 0 to 36\% (April 12 to 13) between consecutive nights, while the total continuum changes by only $\pm0.02$ dex. The color of a $\lambda^{-1}$ power law ($f_{5100}/f_{6200}=1.22$) equals that of the 1 Gyr host template, so the split rests on weak absorption features at this resolution and S/N.

\subsection{Time lags}\label{sec:lags}
The 13 nights fall into three groups. Six span 26 days in January and February, five are consecutive nights in April, and two are 14 days apart in June. The interpolated cross-correlation function \citep{1987ApJS...65....1G,1998PASP..110..660P} of the seeing-corrected continuum and broad H$\alpha$/[O\,\textsc{iii}] peaks at $r_{\max}=0.27$. We simulate uncorrelated light curves as damped random walks \citep{2009ApJ...698..895K,2010ApJ...721.1014M} with damping times of 20--100 days. This range brackets the $30^{+28}_{-12}$ days measured from the ZTF light curve of NED02 \citep{2023A&A...680A.100A}. The simulated light curves exceed the observed cross-correlation peak in 71--72\% of trials. Even a real lag would be hard to recover. An injected lag of 7 days, close to the lag predicted below, is recovered within $\pm50\%$ in only 19--29\% of the simulations, and a 14-day lag in about half of them (\ref{app:lags}, Figure \ref{fig:ccf}). The radius--luminosity relation \citep{2013ApJ...767..149B} predicts an H$\beta$ lag of $\approx7$ days at $\lambda L_{5100}=10^{42.70}$ erg s$^{-1}$ (\S\ref{sec:mass}), and H$\alpha$ lags are typically 1.2--1.5 times longer \citep{2010ApJ...716..993B}. The 2024 data therefore cannot measure the lag. Broad H$\alpha$/[O\,\textsc{iii}] shows no variability beyond the decomposition systematics, so no other method could measure it either. The nine nightly MISTRAL spectra of 2026 sample timescales of 1--9 days far better, but the run lasts only about one expected H$\alpha$ lag (\S\ref{sec:disc_future}).

\subsection{Broad-line kinematics}\label{sec:dvrel}
Broad H$\alpha$ is blueshifted relative to the red narrow lines. The broad H$\alpha$ weighted mean is $\Delta v_{\mathrm{rel}}=-99\pm13$ \kms, with 40 \kms\ (30--52 \kms) of extra scatter between nights. The three seasons agree ($p=0.18$). $\Delta v_{\mathrm{rel}}$ correlates with airmass ($r=+0.56$, $p=0.047$), but this is one of about 50 correlations we tested, so it is not significant. The width tie dominates the systematic error, and the MISTRAL-only ties (\S\ref{sec:specfitting}) give $-47$ \kms. In the DESI spectrum, the main broad component lies at $-99\pm9$ \kms\ relative to the stars and $-64\pm8$ \kms\ relative to the narrow-line core. The MISTRAL offset is measured against a different reference, because the single MISTRAL narrow component blends the core and the wing. Convolved to the MISTRAL resolution and fitted with one component, as in the MISTRAL model, the DESI red narrow lines lie at $\approx-97$ \kms\ relative to the stars, close to the $-111$ \kms\ of the MISTRAL red narrow lines ($-102$ \kms\ in the fit frame, \ref{app:telluric}). Against this reference, the DESI broad line lies at $\approx0$ \kms, so broad H$\alpha$ is $45\textrm{--}100$ \kms\ bluer in the MISTRAL spectra, depending on the width tie. This is one to two times the systematic error, and we do not interpret it as a change in the broad-line region.

\section{Black-hole mass and accretion rate}\label{sec:mass}
We estimate the black-hole mass from the broad H$\alpha$ line in the DESI spectrum. Measured over the whole broad profile, including the red shoulder, its luminosity is $L_{\mathrm{H}\alpha}=10^{41.212\pm0.004}$ erg s$^{-1}$ and its intrinsic FWHM is $2024\pm31$ \kms, after subtracting the instrumental FWHM of 69 \kms\ in quadrature. The broad Balmer decrement, H$\alpha$/H$\beta=2.99\pm0.05$, is typical of unreddened broad-line regions \citep{2008MNRAS.383..581D}, so we do not correct the broad line for reddening. We use two calibrations. The first is that of \citet{2005ApJ...630..122G},
\begin{equation}\label{eq:virialrel}
\begin{split}
\log\left(\frac{M_{BH}}{M_\odot}\right)={}&a+b\log\left(\frac{L_{\textrm{H}\alpha}}{10^{44}\;\textrm{erg s}^{-1}}\right)\\
&+c\log\left(\frac{\textrm{FWHM}_{\textrm{H}\alpha}}{\textrm{km s}^{-1}}\right),\\
(a,b,c)={}&(1.221,0.55,2.06).
\end{split}
\end{equation}
The second is that of \citet{2015ApJ...813...82R}, which re-derives this estimator with the radius--luminosity relation of \citet{2013ApJ...767..149B} and an empirically calibrated virial factor, $\langle f\rangle=4.3$ \citep{2013ApJ...773...90G}.
\begin{equation}\label{eq:rv15}
\begin{split}
\log\left(\frac{M_{BH}}{M_\odot}\right)={}&\log\epsilon+6.57\\
&+0.47\log\left(\frac{L_{\mathrm{H}\alpha}}{10^{42}\,\mathrm{erg\,s^{-1}}}\right)\\
&+2.06\log\left(\frac{\mathrm{FWHM}_{\mathrm{H}\alpha}}{10^3\,\mathrm{km\,s^{-1}}}\right),\quad\epsilon=1.075
\end{split}
\end{equation}
(their Equation 1, with $\epsilon=\langle f\rangle/4$). We adopt Equation \ref{eq:rv15}, which is widely used for low-mass AGN. It gives $\log(M_{\mathrm{BH}}/M_\odot)=6.86$, while Equation \ref{eq:virialrel} gives 6.50. The statistical error is 0.01 dex. Refitting the broad Balmer lines as a sum of three Gaussians (\S\ref{sec:desifit}) gives a 7\% larger FWHM and a mass higher by 0.04 dex, and excluding the red shoulder lowers it by 0.05 dex. Both are small compared with the systematic uncertainty of single-epoch virial masses, 0.4--0.5 dex \citep{2013BASI...41...61S,2015ApJ...813...82R,2024ApJS..272...26S}. We adopt the upper value and report $\log(M_{\mathrm{BH}}/M_\odot)=6.86\pm0.5$ (or $6.50\pm0.5$).

\begin{figure*}
    \centering
    \includegraphics[width=\linewidth]{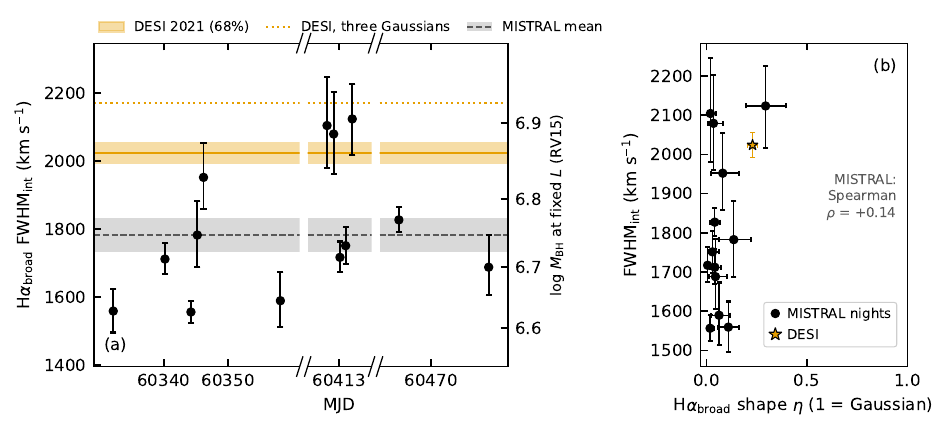}
    \caption{Width of broad H$\alpha$. (a) Intrinsic FWHM on each MISTRAL night (68\% posterior intervals, broken time axis), with their weighted mean ($1782\pm50$ \kms, dashed line and gray band) and the DESI value ($2024\pm31$ \kms, orange band, 2021 June 18). The nights scatter about the mean by a further 160 \kms. Without the red shoulder, the DESI value is $1948\pm32$ \kms. The dotted line is the three-Gaussian DESI fit (profile systematic). The right axis converts FWHM to $\log M_{\mathrm{BH}}$ at fixed $L_{\mathrm{H}\alpha}$ with Equation \ref{eq:rv15}. (b) FWHM$_{\mathrm{int}}$ against the pseudo-Voigt shape parameter (1 = Gaussian, 0 = Lorentzian). FWHM$_{\mathrm{int}}=(\mathrm{FWHM}_{\mathrm{obs}}^2-\mathrm{FWHM}_{\mathrm{inst}}^2)^{1/2}$, where FWHM$_{\mathrm{obs}}$ is measured on the fitted broad profile (for DESI, the main component plus the red shoulder) and FWHM$_{\mathrm{inst}}$ is 352 \kms\ for MISTRAL (the assumed 8\,\AA\ at the observed H$\alpha$) and 69 \kms\ for DESI. The quadrature correction is exact for Gaussians and differs by $\lesssim2\%$ for these Lorentzian-dominated profiles.}
    \label{fig:hawidth}
\end{figure*}

The MISTRAL spectra show a narrower broad H$\alpha$ line (Figure \ref{fig:hawidth}). The weighted mean of the nightly intrinsic FWHM measurements is $1782\pm50$ \kms, with 160 \kms\ (123--209 \kms) of extra scatter between nights. This is $242\pm58$ \kms\ ($4.1\sigma$) narrower than the DESI value, or 0.11 dex lower in mass at fixed luminosity. However, the MISTRAL model omits the red shoulder. The main DESI component alone has FWHM$_{\mathrm{int}}=1948\pm32$ \kms, so the like-for-like difference is $166\pm59$ \kms\ ($2.8\sigma$, 0.08 dex in mass). The width tie changes the MISTRAL FWHM by 53 \kms, and assuming a 6\,\AA\ rather than 8\,\AA\ resolution raises it by 19 \kms, so we cannot tell whether the line changed between 2021 and 2024. The seasonal means (Jan--Feb $1682\pm72$, April $1924\pm83$, June $1766\pm122$ \kms) are consistent with one another ($p=0.085$).

\textit{Eddington ratio.} Because host starlight dominates the continuum, we infer AGN luminosity from broad H$\alpha$ rather than the 5100\,\AA\ continuum. With \citet{2005ApJ...630..122G}'s formalism, we measure $\lambda L_{5100}=10^{42.70}$ erg s$^{-1}$ for NED02. With a bolometric correction of 9.8 \citep{2004MNRAS.352.1390M}, as used by \citet{2007ApJ...667..131G}, $L_{\mathrm{bol}}=10^{43.69}$ erg s$^{-1}$. \citet{2023A&A...680A.100A} measured a typical X-ray luminosity of $\approx5\times10^{42}$ erg s$^{-1}$ (0.5--7 keV), so $L_{\mathrm{bol}}/L_X\approx10$, within the range of X-ray bolometric corrections of Seyferts at this luminosity \citep{2020A&A...636A..73D}. For $L_{\mathrm{Edd}}=1.26\times10^{38}(M_{\mathrm{BH}}/M_\odot)$ erg s$^{-1}$, the Eddington ratio is $\lambda_{\mathrm{Edd}}=0.053$ for the adopted mass (0.017--0.17 over the $\pm0.5$ dex mass uncertainty), or 0.12 (0.039--0.39) for the \citet{2005ApJ...630..122G}-derived mass. The DESI power law accounts for 35\% of the continuum at 5100\,\AA\ in the fiber ($\lambda L_{5100}=10^{42.27}$ erg s$^{-1}$), which would imply $\lambda_{\mathrm{Edd}}\approx0.02$, 0.43 dex below our adopted estimate. In the fit with Indo-US templates, the power law accounts for only 25\%. However, its slope $f_\lambda\propto\lambda^{+0.64}$ is much redder than an AGN continuum. As in the MISTRAL fits (\S\ref{sec:continuum}), the power law and the host are probably not cleanly separated, so we estimate the AGN luminosity from broad H$\alpha$ rather than from the fitted power law.

\section{Discussion}\label{sec:discussion}

\subsection{The two narrow-line components}\label{sec:disc_nlr}
The DESI spectrum resolves two components in NED02's narrow-line region. The core is slightly blueshifted from the stars ($-35\pm5$ \kms), while the wing lies at $-220\pm5$ \kms\ and carries about half of the [O\,\textsc{iii}] flux. The core is narrower ($\sigma=67$ against 88 \kms), denser (650 against 100 cm$^{-3}$), and less ionized ($\log U=-3.29$ against $-2.72$) than the wing. If both are photoionized by the nucleus, $U\propto Q(\mathrm{H})/(r^2n_e)$ implies $r_{\mathrm{wing}}/r_{\mathrm{core}}=[(n_{\mathrm{core}}/n_{\mathrm{wing}})(U_{\mathrm{core}}/U_{\mathrm{wing}})]^{1/2}\approx1.3$. The two components could therefore lie at similar distances from the nucleus, with the wing representing more diffuse gas. This estimate assumes the [S\,\textsc{ii}] densities apply to the gas that emits [O\,\textsc{iii}] and H$\beta$. However, [S\,\textsc{ii}] arises in partially ionized gas and may underestimate the density of the outflowing gas \citep{2020MNRAS.498.4150D}.

Only the blueshifted side of the outflow is seen. In biconical outflow models, the receding cone is hidden when it lies behind the dust of the host, and the [O\,\textsc{iii}] profile becomes blue-asymmetric \citep{2013ApJS..209....1F,2016ApJ...828...97B}. The approaching gas itself is more reddened than the core ($E(B-V)=0.55\pm0.16$ against $0.18\pm0.06$), which suggests that dust is mixed with the outflowing gas or lies in the host along the line of sight to it. Because the broad lines show no reddening (\S\ref{sec:mass}), this dust does not cover the nucleus, which favors dust mixed with the narrow-line gas. Rotation of the narrow-line region would produce a redshifted counterpart of similar strength, which we do not see, so we interpret the wing as an outflow. Taken together, the data are consistent with an outflow of lower-density, more highly ionized gas at a distance from the nucleus similar to that of the core, of which we see only the approaching side. Its geometry (opening angle, inclination and extent), and hence the geometry factor $C$ of \S\ref{sec:outflowrate}, requires spatially resolved spectroscopy (\S\ref{sec:disc_future}).

The higher [O\,\textsc{iii}]/[S\,\textsc{ii}] ratio in the wing could indicate matter-bounded clouds, which lack the partially ionized gas that emits [S\,\textsc{ii}]. Although the wing's [S\,\textsc{ii}]/H$\alpha$, [O\,\textsc{i}]/H$\alpha$ and He\,\textsc{ii}/H$\beta$ ratios agree with those of the core (\S\ref{sec:outflowstruct}), its higher [O\,\textsc{iii}]/[S\,\textsc{ii}] can be explained by its higher ionization alone. Both components have about solar oxygen abundance.

\subsection{Energetics and fate of the outflow}\label{sec:disc_outflow}
The fiducial outflow rate is $\approx2$ \msunyr. It uses the [S\,\textsc{ii}] density measured in the wing and is therefore toward the upper end of the plausible range (Table \ref{tab:outflow}). \citet{2020MNRAS.498.4150D} argue that outflowing ionized gas in local AGN is denser than [S\,\textsc{ii}] suggests, of order $10^3$ cm$^{-3}$ or more. At $10^3\textrm{--}10^4$ cm$^{-3}$, the rate would be 0.2--0.02 \msunyr. The kinetic power is $1.9\times10^{-3}\,L_{\mathrm{bol}}$ at the fiducial values and ranges from $\sim10^{-5}$ to $\sim10^{-2}\,L_{\mathrm{bol}}$ over the inputs of Table \ref{tab:outflow}. Only the most extreme combination approaches the 0.5--5\% invoked in simulations in which AGN feedback regulates the host \citep{2005Natur.433..604D,2010MNRAS.401....7H}. The outflow of NED02 is therefore a modest one. Our fiducial rate lies above the ionized-outflow relation of \citet{2017A&A...601A.143F} extrapolated to $L_{\mathrm{bol}}\approx5\times10^{43}$ erg s$^{-1}$, which predicts $\sim10^{-2}$ \msunyr. This is within its 1--2 dex scatter. At the densities favored by \citet{2020MNRAS.498.4150D}, the rate falls to 0.02--0.2 \msunyr, close to the relation. The fiducial momentum rate, $\dot{p}c\approx3\,L_{\mathrm{bol}}$, exceeds the momentum flux of the AGN radiation, but at these densities it falls to $0.03\textrm{--}0.3\,L_{\mathrm{bol}}$.

Most of this gas probably remains bound to NED02. For a singular isothermal halo with the stellar dispersion, $\sigma_*=87\pm5$ \kms\ (\S\ref{sec:desifit}), the escape velocity at the outflow radius is $\approx3.6\textrm{--}4.7\,\sigma_*\approx315\textrm{--}410$ \kms\ for a halo extending to 10--100 times that radius \citep{2002ApJ...570..588R}. The wing centroid (220 \kms) is well below this, and only the fastest gas ($|v_{10}|\approx380$ \kms) reaches it. Even gas that escapes the bulge would join the ICM only if ram pressure then removed it from the galaxy. If an outflow of $\sim1$ \msunyr\ lasted for a typical AGN lifetime of $10^7\textrm{--}10^8$ yr \citep{2002MNRAS.335..965Y,2004cbhg.symp..169M,2004MNRAS.351..169M}, it would move $10^7\textrm{--}10^8$ \msun\ of gas with about solar abundance within the galaxy. Our data cannot tell whether any of this gas reaches the ICM. An X-ray abundance map around the pair could help answer that question \citep{2017MNRAS.472.2877M}.

\subsection{The broad-line region}\label{sec:disc_blr}
We detect no variability of broad H$\alpha$ over 147 days, with a 95\% upper limit of 32\% on its intrinsic rms (24\% including the decomposition systematics). The broad Balmer lines of nearby low-mass Seyferts typically vary by $\sim5\textrm{--}20\%$ rms over a few months \citep{2009ApJ...705..199B,2015ApJS..217...26B}, so our limit does not exclude typical behavior. The limit is set by systematics rather than by photon noise. At MISTRAL's resolution, the narrow/broad decomposition of the H$\alpha$ blend, the assumed resolution and the continuum model each move individual nights by 0.03--0.08 dex, as much as the observed scatter. The [O\,\textsc{iii}] normalization itself works, since broad H$\alpha$/[O\,\textsc{iii}] does not depend on the seeing, unlike the NED02/NED01 continuum ratio. Fixing the narrow-line profiles to the DESI template convolved to the MISTRAL resolution, and fitting only their scale, would remove most of the remaining freedom in the decomposition.

In the DESI spectrum, broad H$\alpha$ is blueshifted by $-64\pm8$ \kms\ relative to the narrow-line core. Offsets of this size between the broad and narrow Balmer lines are common in broad-line AGN, for example in SDSS quasars \citep{2016ApJ...831....7S}. The MISTRAL offset, $-99\pm13$ \kms\ (with $\approx50$ \kms\ systematic uncertainty), is measured against narrow lines that blend the core and the wing, and against the same reference the two data sets differ by $45\textrm{--}100$ \kms\ (\S\ref{sec:dvrel}). The MISTRAL width is 9\% smaller than that of the main DESI component, which, like the MISTRAL model, excludes the red shoulder ($166\pm59$ \kms, $2.8\sigma$). The MISTRAL decomposition depends on the width tie and on the assumed resolution (\S\ref{sec:mistralobs}, \S\ref{sec:mass}), so we cannot tell whether the line changed between 2021 and 2024. The red shoulder of the DESI profile, at $+1700\pm30$ \kms\ and with 8\% of the broad H$\alpha$ flux, has a flat Balmer decrement (H$\alpha$/H$\beta\approx1.8$, against 3.2 for the main component). The three-Gaussian fit recovers it with a similar velocity (within 60 \kms) and decrement (1.8), so it is not an artifact of the profile family. Flatter decrements in the high-velocity wings of the broad Balmer lines than in their cores are well documented, and are attributed to dense, optically thick gas close to the nucleus \citep{1982ApJ...259...48S,1986ApJS...62..821C,2007ApJ...669..126S}. Velocity-resolved reverberation mapping of five AGN in \citet{2024ApJ...972..105L} finds that the decrement is lower where the lag is shorter in 4/5 AGN, so gas with a flatter decrement lies closer to the ionizing source. In two of these AGN, the decrement falls from the blue to the red side of the line. This suggests that the redshifted gas lies closer to the black hole than the blueshifted gas, although an inflow could produce a similar signature. Eccentric BLR models also reproduce such asymmetric decrements \citep{2026ApJ..1012...84W}. The red shoulder of NED02 could be a similar feature, but a single epoch cannot test this. Because the shoulder's H$\beta$ flux is free while its velocity and width are tied to H$\alpha$, part of its flat decrement may instead reflect a small difference between the H$\alpha$ and H$\beta$ profiles.

\subsection{Black-hole mass and comparison with NGC 4151}\label{sec:disc_mass}
The virial mass, $\log(M_{\mathrm{BH}}/M_\odot)=6.86\pm0.5$, is consistent with the value predicted by the stellar dispersion. The $M_{\mathrm{BH}}\textrm{--}\sigma_*$ relation of \citet{2013ARA&A..51..511K} gives $6.90\pm0.12$ for $\sigma_*=87\pm5$ \kms\ (\S\ref{sec:desifit}), with an intrinsic scatter of 0.29 dex. However, that relation is calibrated on ellipticals and classical bulges, whereas NED02 is an Sab spiral \citep{2023A&A...680A.100A}. If NED02's bulge is a pseudobulge, its black hole may lie below the \citet{2013ARA&A..51..511K} relation and be lighter than predicted. From the damping time of NED02's ZTF optical light curve, \citet{2023A&A...680A.100A} derived a mass estimate of $10^{6.4}$--$10^{6.7}$ \msun\ and adopted $\sim10^6$ \msun\ overall, which agrees with our virial mass estimate. NED02 is thus a low-mass Seyfert accreting at about 5\% of the Eddington rate (2--17\% over the uncertainty of the mass). NED02 is also a Seyfert 1.5, like NGC 4151 \citep{1976MNRAS.176P..61O}, and its optical spectrum shows the same lines \citep{1990PAZh...16..884S,1992Ap&SS.197...77S,2000ApJ...531..257N}. Its coronal lines are faint. [Fe\,\textsc{vii}] is weak, and [Fe\,\textsc{x}] is only tentative. The [Fe\,\textsc{x}]/[O\,\textsc{iii}] ratio is $<0.06$. In NGC 4151, [Fe\,\textsc{x}]\,$\lambda6374$ is also weak, about 15\% of its blend with [O\,\textsc{i}]\,$\lambda6364$ \citep{1987A&A...182....9P}, so our limit is consistent with NGC 4151.

\subsection{Environment}\label{sec:disc_env}
NED02 and NED01 are 10.5 kpc apart in projection. Their redshifts ($z_*=0.03663$ for NED02 and $z=0.03439$ for NED01, from SDSS, \citealt{2023A&A...680A.100A}) differ by 650 \kms\ along the line of sight. Abell 2063 lies at $z\approx0.035$ and has a velocity dispersion $\sigma_{\mathrm{cl}}=639$ \kms, measured from 177 spectroscopic members within $1^\circ$ of its center \citep{2023A&A...680A.100A}. This gives $R_{200}=\sqrt{3}\,\sigma_{\mathrm{cl}}/[10\,H(z)]=1.57$ Mpc \citep{1997ApJ...478..462C}, close to the $\approx1.5$ Mpc that \citet{2023A&A...680A.100A} derive from the cluster's X-ray temperature of 4.1 keV \citep{1998MNRAS.301..881E}. The mean redshift of the members is not known more precisely than $z\approx0.035$. A change of 0.0005 would move the velocities of both galaxies relative to the cluster by 145 \kms\ ($0.23\,\sigma_{\mathrm{cl}}$), but not their velocity difference. In projected phase space, both galaxies lie among the virialized members and ancient infallers \citep{2015MNRAS.448.1715J,2017ApJ...843..128R}. This is consistent with the dynamical analysis of \citet{2023A&A...680A.100A}, which found that the two galaxies are more tightly bound to the cluster than 95\% of its members. That analysis concerns their binding to the cluster, not to each other.

The velocity difference between NED01 and NED02 is comparable to $\sigma_{\mathrm{cl}}$. For two bodies to be bound, the condition is $v^2r<2GM$ \citep{1982ApJ...257...23B}. The projected separation and line-of-sight velocity difference are lower limits on $r$ and $v$. The required mass is $M\gtrsim5\times10^{11}$ \msun\ within 10.5 kpc. That mass requirement is an order of magnitude more than $2\sigma_*^2r/G\approx4\times10^{10}$ \msun\ for NED02. To supply the rest, NED01 would need a stellar dispersion of $\gtrsim310$ \kms. NED01 and NED02 are therefore more likely to be passing each other within the cluster core, or aligned along the line of sight, than to be bound to each other. \citet{2023A&A...680A.100A} also found no star formation in the outskirts of NED02 that an interaction might have induced. A close encounter can drive gas to the center by tidal torques \citep{2011MNRAS.418.2043E}, although a fast encounter perturbs the galaxies less than a slow one, and ram pressure can do so too \citep{2017Natur.548..304P,2022ApJ...927..130P}. Our data cannot tell which, if either, fuels NED02. Ram pressure is unlikely to remove the gas within the central kiloparsec, which is bound by the bulge \citep{1972ApJ...176....1G}, and that is where the narrow-line region lies, so the survival of the nuclear gas supply in this environment is not surprising.

\subsection{Prospects}\label{sec:disc_future}
We obtained nine further MISTRAL spectra of both galaxies on nine of ten consecutive nights, from 2026 March 31 to April 9, and will analyze them in a second paper. They provide 36 pairs of nights separated by 1--9 days, 11 of them by 5--9 days, against 17 and 3 in the 2024 campaign, whose longest run of consecutive nights spans four days. Variability on these timescales is expected to be small, however. For the damped random walks of \ref{app:lags} (damping times of 20--100 days), the rms difference between nights 1 and 9 days apart is 10--22\% and 29--60\%, respectively, of that between widely separated nights \citep{2010ApJ...721.1014M}. For the 5--20\% rms typical of low-mass Seyferts over a few months (\S\ref{sec:disc_blr}), nights within the run should therefore differ by $\approx1\textrm{--}17\%$, comparable to or smaller than the per-night decomposition systematics of the 2024 fits (0.03--0.08 dex, i.e. 7--20\%). To test for variability on these timescales, we will reduce these systematics by fixing the narrow-line profiles to the DESI template convolved to the MISTRAL resolution and fitting only their fluxes (\S\ref{sec:disc_blr}). The run is also about as long as the expected H$\alpha$ lag of $\approx8\textrm{--}10$ days (\S\ref{sec:lags}), whereas reliable cross-correlation lags generally require campaigns at least three times longer than the lag \citep{2004PASP..116..465H}, so it cannot measure the lag on its own. Model-based lag methods \citep{2011ApJ...735...80Z,2021MNRAS.508.5449D}, which describe the continuum as a damped random walk across the gaps, will combine both seasons, but a robust lag measurement at this cadence would need about a month of nightly spectra.

The two-dimensional MISTRAL frames of both seasons, in which both nuclei fall in the slit, will also give the spatial extent of [O\,\textsc{iii}], the most uncertain input to the outflow rate, and the velocity curves of both galaxies. An MMT spectrum of NED02, which we have also obtained, will check the narrow-line decomposition at a third resolution and epoch. Finally, photoionization models of the two components \citep{2023RMxAA..59..327C}, with emulators to make Bayesian fits tractable, will test whether they are radiation-bounded gas at similar radii, as \S\ref{sec:disc_nlr} suggests.

\section{Conclusions}\label{sec:conclusions}
We have analyzed an archival DESI spectrum and 13 nights of MISTRAL monitoring of CGCG 077-102 NED02, a Seyfert 1.5 nucleus near the core of Abell 2063. Our results lead to the following conclusions.

\begin{enumerate}
    \item Every narrow emission line in the DESI spectrum separates into a core component at $-35\pm5$ \kms\ and a wing component at $-220\pm5$ \kms\ relative to the host stars (shifting by +20 \kms\ if the E-MILES stellar templates are used instead). The $[\mathrm{O\,\textsc{iii}}]\,\lambda5007$ profile has $v_{50}=-115\pm5$ \kms, $v_{10}=-377\pm7$ \kms\ and $W_{80}=473\pm7$ \kms. The core, the wing and their sum all lie in the Seyfert region of the three BPT diagrams.
    \item Compared to the core, the wing component is more reddened ($E(B-V)=0.55\pm0.16$ against $0.18\pm0.06$), more highly ionized ($\log U=-2.72^{+0.12}_{-0.10}$ against $-3.29\pm0.03$) and less dense ($n_e=97^{+108}_{-75}$ against $652^{+153}_{-126}$ cm$^{-3}$). Its higher reddening-corrected $[\mathrm{O\,\textsc{iii}}]/[\mathrm{S\,\textsc{ii}}]$ ratio follows from the higher ionization, so it does not require matter-bounded clouds. The data are consistent with an outflow of more diffuse gas at about 1.3 times the distance of the core from the nucleus (if the $[\mathrm{S\,\textsc{ii}}]$ densities apply), of which we see only the approaching side. Its opening angle, inclination and extent require spatially resolved spectroscopy.
    \item Assuming a uniformly filled outflow with a radius 0.55 kpc, with the wing's $[\mathrm{S\,\textsc{ii}}]$ density and its $|v_{10}|$ as the velocity, we derive an ionized mass outflow rate of $\approx2$ \msunyr\ and a kinetic power of $\approx1.9\times10^{-3}\,L_{\mathrm{bol}}$. Over plausible densities, radii and velocity ranges, the outflow rate spans  0.06--12 \msunyr, uncertain by about an order of magnitude in either direction.
    \item Broad H$\alpha$ yields a virial black hole mass of $\log(M_{\mathrm{BH}}/M_\odot)=6.86\pm0.5$ using the \citet{2015ApJ...813...82R} calibration (or $6.50\pm0.5$ with \citealt{2005ApJ...630..122G}), consistent with the $6.90\pm0.12$ predicted by the stellar velocity dispersion of $87\pm5$ \kms. Refitting the broad lines as a sum of Gaussians raises the mass by 0.04 dex. With a bolometric luminosity of $10^{43.69}$~erg~s$^{-1}$, the Eddington ratio is 0.053, or 0.017--0.17 over the 0.5 dex mass uncertainty (or 0.12, ranging 0.039--0.39, for the lower mass estimate).
    \item Relative to the NED01 continuum, the MISTRAL emission-line fluxes share a night-to-night factor of 28\% rms that the NED01 continuum does not track, while the NED02/NED01 continuum ratio follows the seeing. Dividing each line by the $[\mathrm{O\,\textsc{iii}}]\,\lambda5007$ flux of the same spectrum removes this factor.
    \item Broad H$\alpha$/$[\mathrm{O\,\textsc{iii}}]$ scatters by 23\% rms over the 147-day campaign, as much as the two narrow-line control ratios (23--24\%), which cannot vary. Switching the narrow-line model, the continuum model or the assumed resolution shifts individual nights by $0.03\textrm{--}0.08$ dex, comparable to this scatter, so we detect no broad-line variability. Attributing all scatter beyond the posterior uncertainties to the AGN gives an intrinsic rms of 17\% (13--23\%) and a 95\% upper limit of 32\% (dropping to 24\% when the continuum-model systematic is included). The total flux of the H$\alpha$+$[\mathrm{N\,\textsc{ii}}]$ blend, which is the same however the fit divides it among broad H$\alpha$, narrow H$\alpha$ and $[\mathrm{N\,\textsc{ii}}]$, gives a consistent upper limit.
    \item The 2024 sampling cannot measure the broad-line lag. Simulated 7-day lags are recovered in only 19--29\% of trials (for damping times of 20--100 days), and the observed cross-correlation is consistent with noise (false-alarm probability 0.71--0.72). The radius--luminosity relation predicts $\approx7$ light-days \citep{2013ApJ...767..149B}.
    \item In the MISTRAL spectra, broad H$\alpha$ is blueshifted by $-99\pm13$ \kms\ relative to the red narrow lines (with a systematic uncertainty of $\approx50$ \kms\ from the narrow-line model). Against the same blend of core and wing, the DESI broad line lies at $\approx0$ \kms, so the two epochs differ by one to two times the systematic uncertainty. The intrinsic FWHM of broad H$\alpha$ in the MISTRAL spectra, $1782\pm50$ \kms, is $166\pm59$ \kms\ ($2.8\sigma$) narrower than that of the main DESI component, which, like the MISTRAL model, excludes the red shoulder.
    \item NED02 and NED01 lie 10.5 kpc apart in projection, but their line-of-sight velocities differ by 650 \kms, about the velocity dispersion of Abell 2063. Unless they retain far more mass within 10 kpc than their stellar dispersions imply, they are not bound to each other, and are more likely in a fast encounter within the cluster core than in a merger.
\end{enumerate}
Nine further MISTRAL spectra, taken on nine of ten consecutive nights in 2026, will test for broad-line variability on timescales of 1--9 days, though setting tight limits on the lag will need a longer nightly campaign.

\section*{CRediT authorship contribution statement}
\textbf{J.T. Harry:} Conceptualization, Methodology, Software, Formal analysis, Investigation, Visualization, Writing -- original draft.

\textbf{M.P. Ulmer:} Conceptualization, Supervision, Project administration, Writing -- review \& editing. 

\textbf{C. Adami:} Investigation, Data curation, Resources, Supervision, Writing -- review \& editing.

\section*{Declaration of generative AI and AI-assisted technologies in the manuscript preparation process}
During the preparation of this work, the authors used Anthropic’s Claude (claude.ai) for prose proofreading and assisting with Python and matplotlib scripts for data processing and figure plotting. All scientific modeling, data verification, and physical interpretations were performed and validated independently by the authors. After using this tool/service, the authors reviewed and edited the content as needed and take full responsibility for the content of the published article.

\section*{Declaration of competing interest}
The authors declare that they have no known competing financial interests or personal relationships that could have appeared to influence the work reported in this paper.

\section*{Data availability}
The archival DESI Data Release 1 spectrum analyzed in this work is publicly available through the NSF NOIRLab SPectra Analysis and Retrievable Catalog Lab (SPARCL). The MISTRAL spectroscopic monitoring data collected at the Observatoire de Haute-Provence are available from the corresponding author upon reasonable request.

\section*{Acknowledgements}
This work is part of the doctoral research of J.T. Harry at Northwestern University. J.T. Harry thanks M.P. Ulmer, as Ph.D. advisor, for guidance and support throughout, and C. Adami for obtaining and reducing the MISTRAL observations.

This work is based on observations made with the MISTRAL spectrograph on the 1.93 m telescope of the Observatoire de Haute-Provence (CNRS), France, and we thank the OHP staff for their support of these observations. This research has made use of the MISTRAL database, operated at CeSAM (LAM), Marseille, France.

This research used data obtained with the Dark Energy Spectroscopic Instrument (DESI). DESI construction and operations is managed by the Lawrence Berkeley National Laboratory. This material is based upon work supported by the U.S. Department of Energy, Office of Science, Office of High-Energy Physics, under Contract No. DE--AC02--05CH11231, and by the National Energy Research Scientific Computing Center, a DOE Office of Science User Facility under the same contract. Additional support for DESI was provided by the U.S. National Science Foundation (NSF), Division of Astronomical Sciences under Contract No. AST-0950945 to the NSF's National Optical-Infrared Astronomy Research Laboratory; the Science and Technology Facilities Council of the United Kingdom; the Gordon and Betty Moore Foundation; the Heising-Simons Foundation; the French Alternative Energies and Atomic Energy Commission (CEA); the National Council of Humanities, Science and Technology of Mexico (CONAHCYT); the Ministry of Science, Innovation and Universities of Spain (MICIU/AEI/10.13039/501100011033), and by the DESI Member Institutions: \url{https://www.desi.lbl.gov/collaborating-institutions}. The DESI collaboration is honored to be permitted to conduct scientific research on I'oligam Du'ag (Kitt Peak), a mountain with particular significance to the Tohono O'odham Nation. Any opinions, findings, and conclusions or recommendations expressed in this material are those of the author(s) and do not necessarily reflect the views of the U.S. National Science Foundation, the U.S. Department of Energy, or any of the listed funding agencies.

This research uses services or data provided by the SPectra Analysis and Retrievable Catalog Lab (SPARCL; \citealt{2025ASPC..541...77J}) and the Astro Data Lab \citep{2014SPIE.9149E..1TF,2020A&C....3300411N}, which are both part of the Community Science and Data Center (CSDC) Program of NSF's National Optical-Infrared Astronomy Research Laboratory (NOIRLab). NOIRLab is operated by the Association of Universities for Research in Astronomy (AURA), Inc. under a cooperative agreement with the U.S. National Science Foundation.

This work made use of observations obtained with XMM-Newton, an ESA science mission with instruments and contributions directly funded by ESA Member States and NASA. This research has made use of the NASA/IPAC Extragalactic Database (NED), which is funded by the National Aeronautics and Space Administration and operated by the California Institute of Technology, and of NASA's Astrophysics Data System Bibliographic Services.

\textit{Software:} BADASS \citep{2021MNRAS.500.2871S}, emcee \citep{2013PASP..125..306F}, pPXF \citep{2017MNRAS.466..798C}, the SPARCL client \citep{2025ASPC..541...77J}, skycalc\_ipy \citep{2021ascl.soft09007L} with the ESO SkyCalc sky model \citep{2012A&A...543A..92N,2013A&A...560A..91J}, Astropy \citep{2013A&A...558A..33A,2018AJ....156..123A,2022ApJ...935..167A}, NumPy \citep{2020Natur.585..357H}, SciPy \citep{2020NaMet..17..261V}, pandas \citep{2010scpy.soft.....M} and Matplotlib \citep{2007CSE.....9...90H}.

This research did not receive any specific grant from funding agencies in the public, commercial, or not-for-profit sectors.

\appendix

\section{Pseudo-Voigt profile}\label{pseudovoigt}
Every emission line is modeled as
\begin{equation}
    f(v)=A\,\frac{\eta\,G(v)+(1-\eta)\,L(v)}{\eta\,G(v_0)+(1-\eta)\,L(v_0)},
\end{equation}
where $A$ is the peak amplitude (\texttt{*\_AMP}), $v_0$ is the line center (\texttt{*\_VOFF}), and $\eta$ is the shape parameter (\texttt{*\_SHAPE}). The shape is 1 for a Gaussian and 0 for a Lorentzian.
\begin{equation}
\begin{split}
G(v)&=\frac{2}{\Gamma}\sqrt{\frac{\ln 2}{\pi}}\exp\left[-\frac{4\ln 2\,(v-v_0)^2}{\Gamma^2}\right],\\
L(v)&=\frac{1}{\pi}\,\frac{\Gamma/2}{(v-v_0)^2+(\Gamma/2)^2}
\end{split}
\end{equation}
are a Gaussian and a Lorentzian of unit area with the same FWHM, $\Gamma=2\sqrt{2\ln 2}\,\sigma$, where $\sigma$ is the fitted dispersion parameter (\texttt{*\_DISP}). This is the convention of BADASS's line-profile function, in which both components share the FWHM. Over an infinite range, the integrated flux is
\begin{equation}
    F=\frac{\pi\Gamma A/2}{1+\left(\sqrt{\pi\ln 2}-1\right)\eta}.
\end{equation}
BADASS instead integrates the model numerically over the fit region (\texttt{*\_FLUX}), which misses the Lorentzian wings beyond it. For broad H$\alpha$ in the MISTRAL fits, whose region ends $\approx10,700$ \kms\ redward of H$\alpha$, this is 2--3\% of the flux and varies by less than 1\% between nights. In the DESI fit, which extends further, it is below 1\%.

BADASS does not convolve the line model with the instrumental profile, so $\sigma$ is the observed, instrument-broadened dispersion. For intrinsic widths and the intrinsic [O\,\textsc{iii}] quantiles (\S\ref{sec:DESI}), we subtract the instrumental dispersion from $\sigma$ in quadrature, keep $\eta$, and evaluate the profile. This is exact for a Gaussian but not for a Lorentzian. Convolution with a Gaussian produces a Voigt profile, whose width does not add in quadrature. Convolving our intrinsic [O\,\textsc{iii}] model with the instrumental Gaussian gives $W_{80}=490$ \kms, against 510 \kms\ for the observed model. If we instead fit each component's intrinsic $\sigma$ and $\eta$ so that the convolved model reproduces the observed one, $W_{80}$ is 17 \kms\ larger and $v_{10}$ 8 \kms\ more negative than with the quadrature correction. We quote the quadrature values and give these differences as a systematic uncertainty.

\section{Fit parameters and derived quantities}\label{fitparamdefs}
The list below gives the BADASS parameters and derived quantities used in this work. The wildcard * stands for a line or component name.
\begin{itemize}
    \item \texttt{*\_VOFF}: velocity of the line center (\kms) in the fit frame. For both data sets, $z=0.03660$. The observed wavelength is $\lambda=\lambda_{\mathrm{lab}}(1+\texttt{VOFF}/c)(1+z)$, using vacuum laboratory wavelengths. The DESI velocities in the text are relative to the stars of the Indo-US fit, \texttt{*\_VOFF} $-$ \texttt{STEL\_VEL}, with \texttt{STEL\_VEL} drawn for each posterior sample from a normal distribution of mean $+9.0$ and standard deviation 4.5 \kms\ (\S\ref{sec:desifit}).
    \item \texttt{*\_DISP}: the observed, instrument-broadened dispersion parameter $\sigma$ (\kms, see \ref{pseudovoigt}).
    \item \texttt{*\_DISP\_CORR}: the intrinsic dispersion, $(\sigma^2-\sigma_{\mathrm{inst}}^2)^{1/2}$, where $\sigma_{\mathrm{inst}}$ is the instrumental FWHM (1.57\,\AA\ for DESI, the assumed 8\,\AA\ for MISTRAL) divided by $2\sqrt{2\ln2}$ and converted to \kms\ at the line's observed wavelength.
    \item \texttt{*\_FWHM}, \texttt{*\_FWHM\_CORR}: the FWHM measured on the model profile, and the same with the instrumental FWHM subtracted in quadrature (FWHM$_{\mathrm{int}}$ in the text).
    \item \texttt{*\_SHAPE}: the pseudo-Voigt shape parameter $\eta$.
    \item \texttt{*\_AMP}: the peak amplitude, in the fit's normalized flux units.
    \item \texttt{*\_FLUX}, \texttt{*\_LUM}: the logarithm of the integrated flux (erg~s$^{-1}$~cm$^{-2}$, in the observed frame and corrected for Galactic extinction) and of the luminosity ($D_L=162.1$ Mpc).
    \item Combined lines, \texttt{*\_TOT}: the sum of a line's components, e.g. core plus wing for the DESI narrow lines, or main component plus red shoulder for broad H$\alpha$.
    \item \texttt{HOST\_TEMP\_VEL}, \texttt{HOST\_TEMP\_DISP}: the velocity of the E-MILES templates, and the dispersion of the Gaussian that broadens them. For DESI the latter is not the stellar dispersion, because the templates have the lower resolution (\S\ref{sec:desifit}).  
    \item \texttt{STEL\_VEL}, \texttt{STEL\_DISP}: the stellar velocity and dispersion from the alternative fit with the Indo-US templates, which we adopt for $\sigma_*$ and as the velocity zero point.
    \item \texttt{POWER\_AMP}, \texttt{POWER\_SLOPE}: the power-law continuum ($f_\lambda\propto\lambda^{\texttt{POWER\_SLOPE}}$). The \texttt{L\_CONT\_TOT\_5100}, \\
    \texttt{L\_CONT\_AGN\_5100} and \texttt{L\_CONT\_HOST\_5100} fields give the total, power-law and host continuum luminosities at 5100\,\AA.
    \item For each MISTRAL posterior sample, we derive broad H$\alpha$/[O\,\textsc{iii}] and the control ratios (\S\ref{sec:nlrstab}), the whole H$\alpha$+[N\,\textsc{ii}] blend (broad and narrow H$\alpha$ and [N\,\textsc{ii}]\,$\lambda\lambda6548, 6583$) divided by [O\,\textsc{iii}], and $\Delta v_{\mathrm{rel}}$, the velocity of broad H$\alpha$ minus that of the red narrow lines.
    \item For each DESI posterior sample, we derive the [O\,\textsc{iii}] quantiles $v_{10}$, $v_{50}$, $v_{90}$ and $W_{80}=v_{90}-v_{10}$ of the intrinsic core-plus-wing profile within $\pm1500$ \kms\ of the stellar velocity (\S\ref{sec:DESI}). We do not use BADASS's own \texttt{*\_W80}. Its \texttt{calculate\_w80} function takes the 10th and 91st (not 90th) percentiles of the observed model over the whole fit region, which gives 599 \kms\ for the [O\,\textsc{iii}] model of the DESI fit, against 572 \kms\ for $v_{90}-v_{10}$ over the same region and 510 \kms\ within $\pm1500$ \kms.
\end{itemize}

\section{Priors}\label{fitparambounds}
Table \ref{tab:priors} lists the bounds on velocities and dispersions. Line velocities have BADASS's default Gaussian priors, centered on the starting value of the fit, with a standard deviation of one fifth of the larger absolute bound (e.g. 90 \kms\ for the wing and 24 \kms\ for the core), truncated at the bounds. These are much wider than the posteriors, except for the coronal lines ($\pm41$ \kms\ against a prior of 100 \kms). All other priors are uniform. BADASS normalizes each spectrum by its maximum within the fit region. In these units, emission-line amplitudes range from 0 to 2, absorption-line amplitudes from $-1$ to 0, and the amplitudes of the host, power-law and Fe\,\textsc{ii} components from 0 to 1.5. The shape parameters are bounded by 0 and 1, and the power-law slope by $-6$ and $+6$. Tied parameters have no priors of their own.

In addition, the DESI fit requires the wing to be bluer than and at least as broad as the core, broad H$\alpha$ to be at least three times as broad as the wing, $0.4315\leq$ [S\,\textsc{ii}]\,$\lambda6716/\lambda6731\leq1.4498$ in each component (the high- and low-density limits at $10^4$ K, \citealt{2016ApJ...816...23S}), and narrow H$\alpha$/H$\beta\geq2.86$ and H$\gamma$/H$\beta\leq0.468$ in each component. The MISTRAL fits require the same [S\,\textsc{ii}] limits, and broad H$\alpha$ to be at least twice as broad as [O\,\textsc{iii}]. None of these constraints is active at the posterior medians.

We measure what fraction of each posterior lies within 2\% of a prior bound. Apart from shape parameters, three quantities have more than 5\% of their posterior there. The dispersion of the coronal lines in the DESI fit has 10\% within 5 \kms\ of its 300 \kms\ upper bound, so the width is a lower limit. Their fluxes are upper limits as well (\S\ref{sec:DESI}). The dispersion of the Na\,\textsc{i}\,D absorption has 18\% at its 20 \kms\ lower bound. That is below the instrumental dispersion (34 \kms), so the absorption is unresolved. Broad H$\beta$ in the MISTRAL fits reaches its 500 \kms\ lower bound with 6--31\% of its posterior on seven nights. We include it only to fit the continuum and do not use it.

Shape parameters reach their physical limits of 0 (Lorentzian) and 1 (Gaussian) more often. In the DESI fit, [Fe\,\textsc{x}] is at the Lorentzian limit in every sample, and the wing, [Fe\,\textsc{vii}]\,$\lambda5721$ and [Fe\,\textsc{vii}]\,$\lambda6087$ have 6--8\% of their posterior at a limit. In the MISTRAL fits, broad H$\alpha$ is at the Lorentzian limit with 14--95\% of its posterior on ten nights (most on 2024 April 12), and the narrow-line shape has 6--12\% at a limit on two nights. Where broad H$\alpha$ is at the Lorentzian limit, the data favor wings at least as extended as a Lorentzian. The posteriors of its flux and width are then conditional on that limit, and their errors may be slightly underestimated.

\begin{table*}
\centering
\caption{Prior bounds on velocities (in the fit frame, $z=0.03660$) and observed dispersions, in \kms. Line velocities have Gaussian priors within these bounds (\ref{fitparambounds}). Lines not listed share the kinematics of the line they are tied to (\S\ref{sec:desifit}, \S\ref{sec:specfitting}).}
\label{tab:priors}
\small
\setlength{\tabcolsep}{4pt}
\begin{tabular}{llcc}
\hline
Fit & Component & Velocity & Dispersion \\
\hline
DESI & narrow core (all narrow lines) & $-120$ to $+80$ & 40 to 250 \\
     & narrow wing (all narrow lines) & $-450$ to $-20$ & 40 to 600 \\
     & coronal lines ([Fe\,\textsc{vii}], [Fe\,\textsc{x}]) & $-500$ to $+200$ & 40 to 300 \\
     & broad H$\alpha$ (main, shared by all broad lines) & $-600$ to $+800$ & 500 to 4000 \\
     & broad H$\beta$ and H$\gamma$ (main) & tied & 500 to 4500 \\
     & broad He\,\textsc{i} and He\,\textsc{ii} & tied & 500 to 3000 \\
     & red shoulder (H$\alpha$, H$\beta$, H$\gamma$) & $-1000$ to $+3500$ & 200 to 4000 \\
     & Na\,\textsc{i}\,D absorption & $-300$ to $+300$ & 20 to 400 \\
\hline
MISTRAL & [O\,\textsc{iii}]\,$\lambda\lambda4959, 5007$, narrow H$\beta$ & $-700$ to $+500$ & 50 to 600 \\
        & red narrow lines ([N\,\textsc{ii}], narrow H$\alpha$, [S\,\textsc{ii}]) & $-400$ to $+300$ & tied \\
        & broad H$\alpha$ & $-600$ to $+800$ & 500 to 4000 \\
        & broad H$\beta$ & tied & 500 to 4500 \\
\hline
Both & host galaxy (E-MILES) & $-500$ to $+500$ & 0 to 500 \\
     & Fe\,\textsc{ii} template, broad & fixed & 500 to 5000 \\
     & Fe\,\textsc{ii} template, narrow & fixed & 0.1 to 500 \\
\hline
\end{tabular}
\end{table*}

\section{Telluric correction, wavelength calibration and residual systematics}\label{app:telluric}
\begin{figure*}
    \centering
    \includegraphics[width=0.8\linewidth]{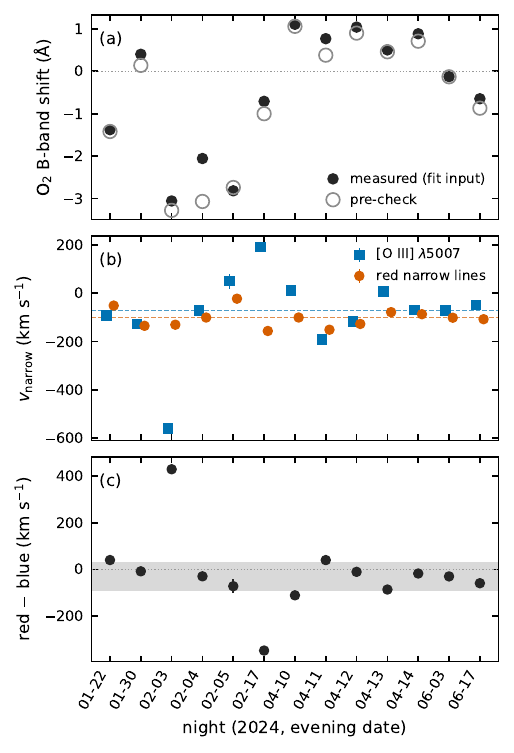}
    \caption{MISTRAL wavelength calibration, night by night (evening dates). (a) Shift of the telluric O$_2$ B band, fitted on the NED01 spectrum. Filled circles: the shifts removed before the spectral fits. Open circles: an independent fit of the same band, made beforehand as a check, with a quadratic continuum and the resolution fixed at 8\,\AA. The two agree within 0.4\,\AA\ ($\approx17$ \kms) on 12 of the 13 nights and differ by 1.0\,\AA\ on 2024 February 3. (b) Velocities of [O\,\textsc{iii}] and of the red narrow lines ([N\,\textsc{ii}], narrow H$\alpha$, [S\,\textsc{ii}]) in the fit frame, after the O$_2$ shift is removed. (c) Red-minus-blue velocity difference. The red lines are stable, while the blue end shows night-dependent offsets, largest on 2024 February 3 and 17.}
    \label{fig:wavecal}
\end{figure*}

\textit{Telluric correction.} The O$_2$ B band falls near 6870\,\AA\ (observed), on the red wing of broad H$\alpha$. For each night we compute a model atmospheric transmission spectrum \citep{2012A&A...543A..92N,2013A&A...560A..91J,2021ascl.soft09007L} at the night's airmass, scaled by the ratio of the atmospheric pressures at OHP and Paranal. We divide the model by its smooth envelope, so that only the absorption bands are removed and the smooth atmospheric extinction is left to the flux calibration. We fit the wavelength shift of the band and the depth of the absorption (as a power of the transmission) to the same band in the NED01 spectrum, which was observed through the same slit at the same time. NED01's continuum is smooth there. In NED02, the band sits on the broad-line wing, which biases the fit of its depth. The fitted shifts range from $-3.1$ to $+1.1$\,\AA\ between nights (Figure \ref{fig:wavecal}a). On two nights (2024 April 10 and 14) the band is under-corrected by $\approx7\times10^{-17}$ erg~s$^{-1}$~cm$^{-2}$~\AA$^{-1}$ over $\approx10$\,\AA, less than 3\% of the broad H$\alpha$ flux. We therefore exclude the core of the band (6862--6905\,\AA\ observed) from every fit.

\textit{Wavelength calibration.} With the O$_2$ shift removed, the red narrow lines are stable between nights. Their median velocity is $-102$ \kms, with a robust standard deviation of 38 \kms\ (Figure \ref{fig:wavecal}b). The [O\,\textsc{iii}] velocity varies more, with a median of $-71$ \kms\ and a robust standard deviation of 83 \kms. The difference between the two velocities (Figure \ref{fig:wavecal}c) has a median of $-29$ \kms\ and a robust standard deviation of 63 \kms. It reaches $+430$ and $-348$ \kms\ on 2024 February 3 and 17. The blue end of the wavelength scale therefore has night-dependent offsets. This is why [O\,\textsc{iii}] has its own velocity in the MISTRAL model and why we measure the broad-line velocity relative to the red narrow lines (Section \ref{sec:specfitting}). We do not use the MISTRAL [O\,\textsc{iii}] velocities.

\textit{Noise model.} The input error spectra are estimated from the data (\S\ref{sec:reduction}). The noise that BADASS needs to reach a reduced $\chi^2$ of 1 is 1.1--2.0 times the input error (median 1.43), and it rises with the S/N of the night as $\approx(1.4+(0.031\,\mathrm{S/N})^2)^{1/2}$, where S/N is the median per-pixel S/N of the NED02 continuum at 5750\,\AA\ (11--51, with a correlation coefficient of 0.91 and an rms deviation from the relation of 0.10). The input errors are thus $\approx1.2$ times too small even on the faintest nights, partly because the resampled pixels are correlated (correlation coefficient 0.64 between neighbors), and on the brightest nights a per-pixel model mismatch of $\approx3\%$ dominates. Part of the mismatch comes from two lines that the MISTRAL model omits, He\,\textsc{i}\,$\lambda5876$ and [O\,\textsc{i}]\,$\lambda6300$, which leave local residuals on the brightest nights, and part from the continuum shape between 5500 and 6050\,\AA. Because the rescaling is global, the line errors are conservative on the brightest nights.

\section{MCMC convergence}\label{app:mcmc}
For DESI, we start the walkers in a small ball around the maximum-likelihood fit, with a radius of 0.3 times the maximum-likelihood uncertainties. For MISTRAL, the starting ball is 1\% of each prior range. Each MISTRAL chain stops when it is longer than 20 autocorrelation times $\tau$ of the key parameters, with $\tau$ stable to 5\% between checks (at least 5000 and at most 40,000 iterations). It then continues for 15,000 iterations, which form the posterior. In our fit, the DESI chain reached the 40,000-iteration cap before meeting the same criterion, and we discarded its first 10,000 iterations.

The stopping criterion alone does not guarantee reliable 68\% widths, so we check each quantity we report on the post-burn-in chain. (i) We split it into four consecutive segments. The 68\% widths of the last two must agree within 10\%, and the width must not grow by more than 20\% from the first segment to the last. (ii) We split the walkers into four groups. Their 68\% widths must agree within 20\%, and their medians must fall within 0.3 times the overall 68\% width. We also report the chain length in units of $\tau$, and check for walkers that stop moving.

On each MISTRAL night, we check eight quantities. These are the fluxes of broad H$\alpha$, [O\,\textsc{iii}], narrow H$\alpha$, and [N\,\textsc{ii}], along with broad H$\alpha$/[O\,\textsc{iii}], $\Delta v_{\mathrm{rel}}$, broad H$\alpha$ width, and the continuum at 5100\,\AA. Table \ref{tab:convergence} lists the results. Broad H$\alpha$/[O\,\textsc{iii}], our main result, passes on all 13 nights. In failed checks, 68\% widths between segments or walker groups differ by 10--46\%, so the corresponding error estimates are uncertain by a similar amount. On two nights, walker-group medians differ by about one-third of a 68\% width. 

For DESI, 74 of the 78 quantities we check pass after 30,000 post-burn-in iterations ($15\textrm{--}26\,\tau$, with $\tau\approx1150\textrm{--}2000$ iterations). The walkers moved on 90\% of the stored steps, and none were stuck. The 4 failed checks are the fluxes of core [O\,\textsc{iii}]\,$\lambda5007$, core [N\,\textsc{ii}]\,$\lambda\lambda6548, 6583$, and wing H$\gamma$. Their widths differ by 21--33\% between walker groups, as do those of a few derived quantities ($\sigma_*$, the red-shoulder velocity, the broad Balmer decrement, and several ratios of the summed components). Their medians are unaffected.

\begin{figure*}
    \centering
    \includegraphics[width=0.75\linewidth]{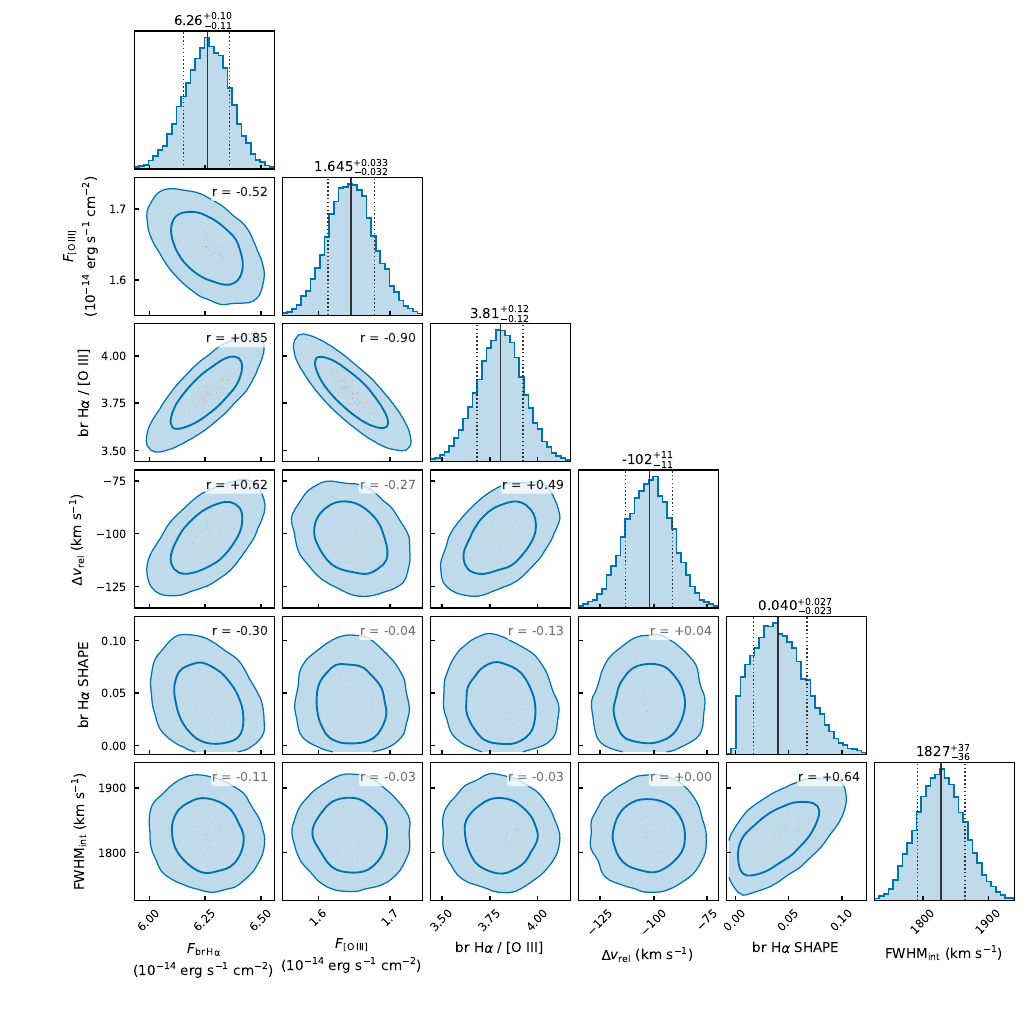}
    \caption{Posterior distributions of the main MISTRAL quantities on 2024 June 3 (evening date). The panels show the fluxes of broad H$\alpha$ and [O\,\textsc{iii}], their ratio, $\Delta v_{\mathrm{rel}}$, and the shape and intrinsic FWHM of broad H$\alpha$, with their correlation coefficients. Contours mark 68\% and 95\% intervals. The two fluxes are anticorrelated because of the width tie (\ref{app:mcmc}), and this correlation is included in the error of their ratio.}
    \label{fig:corner}
\end{figure*}

Figure \ref{fig:corner} shows the posterior of the main MISTRAL quantities for 2024 June 3. The [O\,\textsc{iii}] and broad H$\alpha$ fluxes are anticorrelated ($r\approx-0.5$ on the nights we checked) because of the width tie. A broader [O\,\textsc{iii}] line widens the red narrow lines, which take flux from broad H$\alpha$. Because we compute broad H$\alpha$/[O\,\textsc{iii}] sample by sample, this correlation is included in its error.

\begin{table*}
\centering
\caption{Convergence of the MISTRAL chains. The table lists total iterations, burn-in (the iteration at which the auto-stop criterion was met), iterations kept, and how many of the eight light-curve quantities passed. Code w means the 68\% widths of chain segments differ. Code g means the 68\% widths of walker groups differ by the percentage given. Code m means the medians of walker groups differ by the listed fraction of the 68\% width.}
\label{tab:convergence}
\small
\setlength{\tabcolsep}{3pt}
\begin{tabular}{lrrrcl}
\hline
Night & Total & Burn-in & Kept & Passed & Failures \\
\hline
2024 Jan 22 & 31500 & 16500 & 15000 & 7/8 & [O\,\textsc{iii}] flux (g 28\%) \\
2024 Jan 30 & 28000 & 13000 & 15000 & 8/8 & \\
2024 Feb 3  & 31500 & 16500 & 15000 & 8/8 & \\
2024 Feb 4  & 28250 & 13240 & 15000 & 6/8 & narrow H$\alpha$ flux (g 21\%); continuum (g 22\%) \\
2024 Feb 5  & 40000 & 28000 & 12000 & 6/8 & broad H$\alpha$ width (g 25\%); continuum (m 0.32) \\
2024 Feb 17 & 28500 & 13500 & 15000 & 7/8 & broad H$\alpha$ width (w 14\%) \\
2024 Apr 10 & 32250 & 17240 & 15000 & 5/8 & broad H$\alpha$ flux (w 11\%); width (w 11\%, g 46\%); continuum (g 23\%) \\
2024 Apr 11 & 38750 & 23740 & 15000 & 4/8 & broad H$\alpha$ flux (w 10\%, g 21\%, m 0.33); narrow H$\alpha$ flux (g 21\%); \\
            &       &       &       &     & \quad [N\,\textsc{ii}] flux (m 0.34); broad H$\alpha$ width (w 20\%) \\
2024 Apr 12 & 29750 & 14740 & 15000 & 8/8 & \\
2024 Apr 13 & 29250 & 14240 & 15000 & 6/8 & [N\,\textsc{ii}] flux (g 22\%); broad H$\alpha$ width (g 23\%) \\
2024 Apr 14 & 28750 & 13740 & 15000 & 6/8 & [N\,\textsc{ii}] flux (g 26\%); $\Delta v_{\mathrm{rel}}$ (g 28\%) \\
2024 Jun 3  & 24500 &  9500 & 15000 & 8/8 & \\
2024 Jun 17 & 27000 & 12000 & 15000 & 7/8 & broad H$\alpha$ flux (g 20\%) \\
\hline
\end{tabular}
\end{table*}

\section{MISTRAL fits for every night}\label{app:gallery}
Figures \ref{fig:gallery} and \ref{fig:gallery2} show the MISTRAL fit of every night, in the format of Figure \ref{fig:BADASSspec}.

\begin{figure*}
    \centering
    \includegraphics[width=0.9\linewidth]{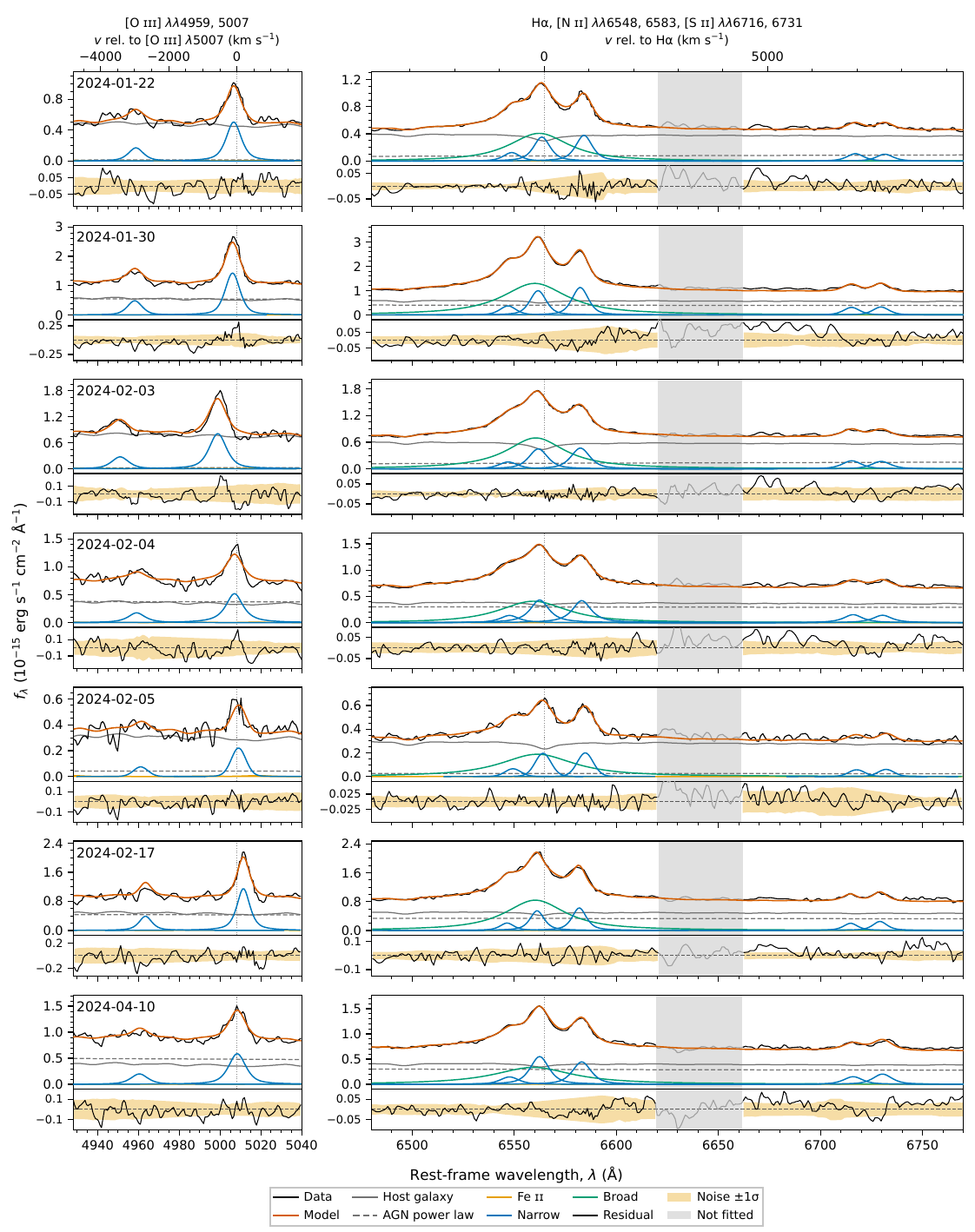}
    \caption{BADASS fits to the MISTRAL spectra, nights 2024 January 22 to April 10 (evening dates), evaluated at the posterior-median parameters. The left panels show the [O\,\textsc{iii}] region and the right panels H$\alpha$ to [S\,\textsc{ii}]. Colors follow Figure \ref{fig:BADASSspec}. Residuals are shown below each panel with the $\pm1\sigma$ noise shaded. Gray bands mark pixels excluded from the fit.}
    \label{fig:gallery}
\end{figure*}

\begin{figure*}
    \centering
    \includegraphics[width=\linewidth]{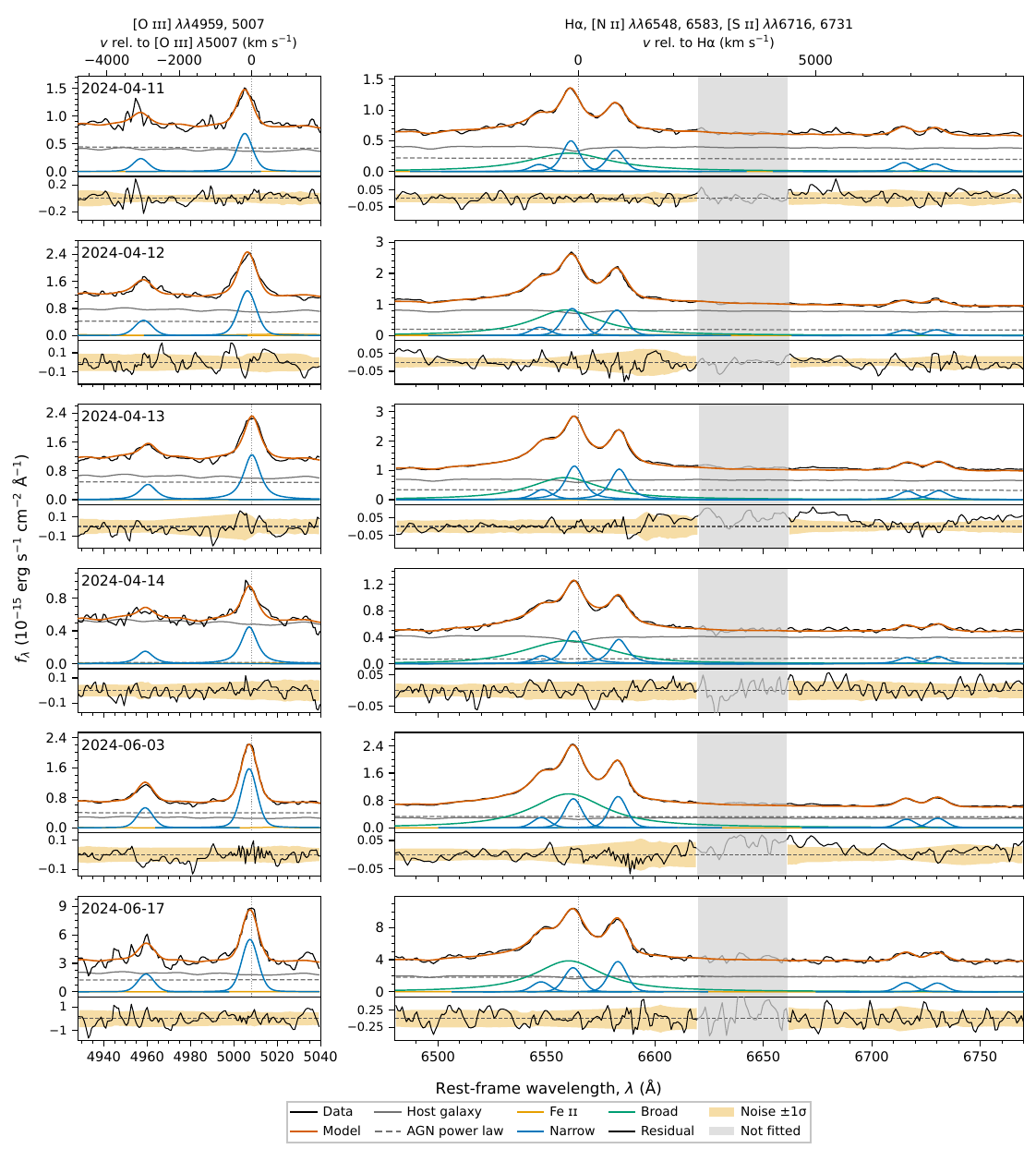}
    \caption{Continuation of figure \ref{fig:gallery} with the nights from 2024 April 11 to June 17.}
    \label{fig:gallery2}
\end{figure*}

\section{Lag-recovery simulations}\label{app:lags}
We compute the interpolated cross-correlation function \citep{1987ApJS...65....1G,1998PASP..110..660P} of the seeing-corrected NED02/NED01 continuum at 5100\,\AA\ (the driver) and broad H$\alpha$/[O\,\textsc{iii}] (the responder), both in logarithmic units, at lags of $-25$ to $+25$ days, averaging the two interpolation directions. The centroid is the mean lag of the points with $r\geq0.8\,r_{\max}$. Flux randomization and random subset selection (2000 realizations) give the distribution of the centroid.

\begin{figure*}
    \centering
    \includegraphics[width=\linewidth]{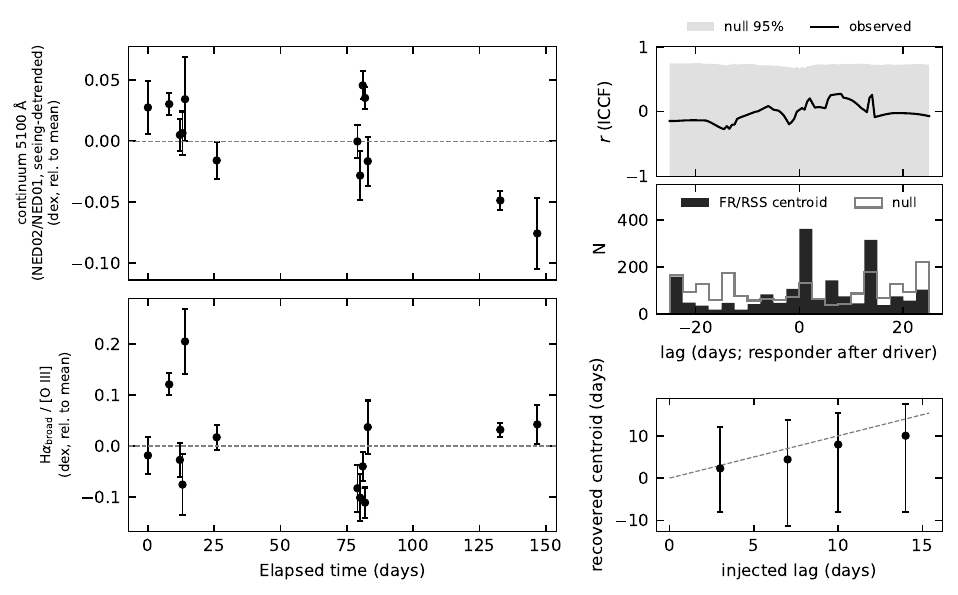}
    \caption{Cross-correlation of the seeing-corrected NED02/NED01 continuum at 5100\,\AA\ and broad H$\alpha$/[O\,\textsc{iii}]. Left: the two light curves. Right: the interpolated cross-correlation function with the 95\% envelope of uncorrelated simulated light curves, the centroid distributions of the data and of the null simulations, and the recovered against the injected lag (damping time 40 days). Light curves in dex relative to their means.}
    \label{fig:ccf}
\end{figure*}

We assess significance and recoverability with simulated light curves. For the null hypothesis we draw 1000 pairs of independent damped random walks \citep{2009ApJ...698..895K,2010ApJ...721.1014M} with a damping time of 40 days, sample them at the observed epochs, match their intrinsic rms to that of the data (the observed variance minus the mean squared error), and add the observed errors. The observed peak, $r_{\max}=0.27$, is exceeded in 71\% of these pairs. To test recovery, we draw a driver in the same way, make the responder by smoothing it with a top-hat transfer function spanning 0.5--1.5 times the lag, scale it to the responder's intrinsic rms and add its errors, 500 times for each of four lags. The recovered centroid lies within $\pm50\%$ of the true lag in 15, 24, 44 and 56\% of the trials for lags of 3, 7, 10 and 14 days (Figure \ref{fig:ccf}). These fractions depend weakly on the assumed damping time. For 20 and 100 days they are 18, 29, 45 and 57\% and 11, 19, 36 and 53\%, respectively, and the observed $r_{\max}$ is exceeded in 72\% of the null pairs in both cases.

\clearpage


\bibliographystyle{elsarticle-harv} 
\bibliography{example}

\begin{thebibliography}{123}
\expandafter\ifx\csname natexlab\endcsname\relax\def\natexlab#1{#1}\fi
\providecommand{\url}[1]{\texttt{#1}}
\providecommand{\href}[2]{#2}
\providecommand{\path}[1]{#1}
\providecommand{\DOIprefix}{doi:}
\providecommand{\ArXivprefix}{arXiv:}
\providecommand{\URLprefix}{URL: }
\providecommand{\Pubmedprefix}{pmid:}
\providecommand{\doi}[1]{\href{http://dx.doi.org/#1}{\path{#1}}}
\providecommand{\Pubmed}[1]{\href{pmid:#1}{\path{#1}}}
\providecommand{\bibinfo}[2]{#2}
\ifx\xfnm\relax \def\xfnm[#1]{\unskip,\space#1}\fi
\bibitem[{{Adami} et~al.(2023){Adami}, {Parra Ramos}, {Harry}, {Ulmer}, {Lima Neto} and {Amram}}]{2023A&A...680A.100A}
\bibinfo{author}{{Adami}, C.}, \bibinfo{author}{{Parra Ramos}, K.}, \bibinfo{author}{{Harry}, J.T.}, \bibinfo{author}{{Ulmer}, M.P.}, \bibinfo{author}{{Lima Neto}, G.B.}, \bibinfo{author}{{Amram}, P.}, \bibinfo{year}{2023}.
\newblock \bibinfo{title}{{The active CGCG 077-102 NED02 galaxy within the Abell 2063 galaxy cluster}}.
\newblock \bibinfo{journal}{\aap} \bibinfo{volume}{680}, \bibinfo{pages}{A100}.
\newblock \DOIprefix\doi{10.1051/0004-6361/202244616}, \href{http://arxiv.org/abs/2307.10772}{{\tt arXiv:2307.10772}}.
\bibitem[{{Allen} et~al.(2008){Allen}, {Groves}, {Dopita}, {Sutherland} and {Kewley}}]{2008ApJS..178...20A}
\bibinfo{author}{{Allen}, M.G.}, \bibinfo{author}{{Groves}, B.A.}, \bibinfo{author}{{Dopita}, M.A.}, \bibinfo{author}{{Sutherland}, R.S.}, \bibinfo{author}{{Kewley}, L.J.}, \bibinfo{year}{2008}.
\newblock \bibinfo{title}{{The MAPPINGS III Library of Fast Radiative Shock Models}}.
\newblock \bibinfo{journal}{\apjs} \bibinfo{volume}{178}, \bibinfo{pages}{20--55}.
\newblock \DOIprefix\doi{10.1086/589652}, \href{http://arxiv.org/abs/0805.0204}{{\tt arXiv:0805.0204}}.
\bibitem[{{Asplund} et~al.(2009){Asplund}, {Grevesse}, {Sauval} and {Scott}}]{2009ARA&A..47..481A}
\bibinfo{author}{{Asplund}, M.}, \bibinfo{author}{{Grevesse}, N.}, \bibinfo{author}{{Sauval}, A.J.}, \bibinfo{author}{{Scott}, P.}, \bibinfo{year}{2009}.
\newblock \bibinfo{title}{{The Chemical Composition of the Sun}}.
\newblock \bibinfo{journal}{\araa} \bibinfo{volume}{47}, \bibinfo{pages}{481--522}.
\newblock \DOIprefix\doi{10.1146/annurev.astro.46.060407.145222}, \href{http://arxiv.org/abs/0909.0948}{{\tt arXiv:0909.0948}}.
\bibitem[{{Astropy Collaboration} et~al.(2022){Astropy Collaboration}, {Price-Whelan}, {Lim}, {Earl}, {Starkman}, {Bradley}, {Shupe}, {Patil}, {Corrales}, {Brasseur} and et~al.}]{2022ApJ...935..167A}
\bibinfo{author}{{Astropy Collaboration}}, \bibinfo{author}{{Price-Whelan}, A.M.}, \bibinfo{author}{{Lim}, P.L.}, \bibinfo{author}{{Earl}, N.}, \bibinfo{author}{{Starkman}, N.}, \bibinfo{author}{{Bradley}, L.}, \bibinfo{author}{{Shupe}, D.L.}, \bibinfo{author}{{Patil}, A.A.}, \bibinfo{author}{{Corrales}, L.}, \bibinfo{author}{{Brasseur}, C.E.}, \bibinfo{author}{et~al.}, \bibinfo{year}{2022}.
\newblock \bibinfo{title}{{The Astropy Project: Sustaining and Growing a Community-oriented Open-source Project and the Latest Major Release (v5.0) of the Core Package}}.
\newblock \bibinfo{journal}{\apj} \bibinfo{volume}{935}, \bibinfo{pages}{167}.
\newblock \DOIprefix\doi{10.3847/1538-4357/ac7c74}, \href{http://arxiv.org/abs/2206.14220}{{\tt arXiv:2206.14220}}.
\bibitem[{{Astropy Collaboration} et~al.(2018){Astropy Collaboration}, {Price-Whelan}, {Sip{\H{o}}cz}, {G{\"u}nther}, {Lim}, {Crawford}, {Conseil}, {Shupe}, {Craig}, {Dencheva} and et~al.}]{2018AJ....156..123A}
\bibinfo{author}{{Astropy Collaboration}}, \bibinfo{author}{{Price-Whelan}, A.M.}, \bibinfo{author}{{Sip{\H{o}}cz}, B.M.}, \bibinfo{author}{{G{\"u}nther}, H.M.}, \bibinfo{author}{{Lim}, P.L.}, \bibinfo{author}{{Crawford}, S.M.}, \bibinfo{author}{{Conseil}, S.}, \bibinfo{author}{{Shupe}, D.L.}, \bibinfo{author}{{Craig}, M.W.}, \bibinfo{author}{{Dencheva}, N.}, \bibinfo{author}{et~al.}, \bibinfo{year}{2018}.
\newblock \bibinfo{title}{{The Astropy Project: Building an Open-science Project and Status of the v2.0 Core Package}}.
\newblock \bibinfo{journal}{\aj} \bibinfo{volume}{156}, \bibinfo{pages}{123}.
\newblock \DOIprefix\doi{10.3847/1538-3881/aabc4f}, \href{http://arxiv.org/abs/1801.02634}{{\tt arXiv:1801.02634}}.
\bibitem[{{Astropy Collaboration} et~al.(2013){Astropy Collaboration}, {Robitaille}, {Tollerud}, {Greenfield}, {Droettboom}, {Bray}, {Aldcroft}, {Davis}, {Ginsburg}, {Price-Whelan} and et~al.}]{2013A&A...558A..33A}
\bibinfo{author}{{Astropy Collaboration}}, \bibinfo{author}{{Robitaille}, T.P.}, \bibinfo{author}{{Tollerud}, E.J.}, \bibinfo{author}{{Greenfield}, P.}, \bibinfo{author}{{Droettboom}, M.}, \bibinfo{author}{{Bray}, E.}, \bibinfo{author}{{Aldcroft}, T.}, \bibinfo{author}{{Davis}, M.}, \bibinfo{author}{{Ginsburg}, A.}, \bibinfo{author}{{Price-Whelan}, A.M.}, \bibinfo{author}{et~al.}, \bibinfo{year}{2013}.
\newblock \bibinfo{title}{{Astropy: A community Python package for astronomy}}.
\newblock \bibinfo{journal}{\aap} \bibinfo{volume}{558}, \bibinfo{pages}{A33}.
\newblock \DOIprefix\doi{10.1051/0004-6361/201322068}, \href{http://arxiv.org/abs/1307.6212}{{\tt arXiv:1307.6212}}.
\bibitem[{{Bae} and {Woo}(2016)}]{2016ApJ...828...97B}
\bibinfo{author}{{Bae}, H.J.}, \bibinfo{author}{{Woo}, J.H.}, \bibinfo{year}{2016}.
\newblock \bibinfo{title}{{The Prevalence of Gas Outflows in Type 2 AGNs. II. 3D Biconical Outflow Models}}.
\newblock \bibinfo{journal}{\apj} \bibinfo{volume}{828}, \bibinfo{pages}{97}.
\newblock \DOIprefix\doi{10.3847/0004-637X/828/2/97}, \href{http://arxiv.org/abs/1606.05348}{{\tt arXiv:1606.05348}}.
\bibitem[{{Baldwin} et~al.(1981){Baldwin}, {Phillips} and {Terlevich}}]{1981PASP...93....5B}
\bibinfo{author}{{Baldwin}, J.A.}, \bibinfo{author}{{Phillips}, M.M.}, \bibinfo{author}{{Terlevich}, R.}, \bibinfo{year}{1981}.
\newblock \bibinfo{title}{{Classification parameters for the emission-line spectra of extragalactic objects.}}
\newblock \bibinfo{journal}{\pasp} \bibinfo{volume}{93}, \bibinfo{pages}{5--19}.
\newblock \DOIprefix\doi{10.1086/130766}.
\bibitem[{{Baron} and {Netzer}(2019)}]{2019MNRAS.486.4290B}
\bibinfo{author}{{Baron}, D.}, \bibinfo{author}{{Netzer}, H.}, \bibinfo{year}{2019}.
\newblock \bibinfo{title}{{Discovering AGN-driven winds through their infrared emission - II. Mass outflow rate and energetics}}.
\newblock \bibinfo{journal}{\mnras} \bibinfo{volume}{486}, \bibinfo{pages}{4290--4303}.
\newblock \DOIprefix\doi{10.1093/mnras/stz1070}, \href{http://arxiv.org/abs/1903.11076}{{\tt arXiv:1903.11076}}.
\bibitem[{{Barth} et~al.(2015){Barth}, {Bennert}, {Canalizo}, {Filippenko}, {Gates}, {Greene}, {Li}, {Malkan}, {Pancoast}, {Sand} and et~al.}]{2015ApJS..217...26B}
\bibinfo{author}{{Barth}, A.J.}, \bibinfo{author}{{Bennert}, V.N.}, \bibinfo{author}{{Canalizo}, G.}, \bibinfo{author}{{Filippenko}, A.V.}, \bibinfo{author}{{Gates}, E.L.}, \bibinfo{author}{{Greene}, J.E.}, \bibinfo{author}{{Li}, W.}, \bibinfo{author}{{Malkan}, M.A.}, \bibinfo{author}{{Pancoast}, A.}, \bibinfo{author}{{Sand}, D.J.}, \bibinfo{author}{et~al.}, \bibinfo{year}{2015}.
\newblock \bibinfo{title}{{The Lick AGN Monitoring Project 2011: Spectroscopic Campaign and Emission-line Light Curves}}.
\newblock \bibinfo{journal}{\apjs} \bibinfo{volume}{217}, \bibinfo{pages}{26}.
\newblock \DOIprefix\doi{10.1088/0067-0049/217/2/26}, \href{http://arxiv.org/abs/1503.01146}{{\tt arXiv:1503.01146}}.
\bibitem[{{Beers} et~al.(1982){Beers}, {Geller} and {Huchra}}]{1982ApJ...257...23B}
\bibinfo{author}{{Beers}, T.C.}, \bibinfo{author}{{Geller}, M.J.}, \bibinfo{author}{{Huchra}, J.P.}, \bibinfo{year}{1982}.
\newblock \bibinfo{title}{{Galaxy clusters with multiple components. I. The dynamics of Abell 98.}}
\newblock \bibinfo{journal}{\apj} \bibinfo{volume}{257}, \bibinfo{pages}{23--32}.
\newblock \DOIprefix\doi{10.1086/159958}.
\bibitem[{{Bentz} et~al.(2013){Bentz}, {Denney}, {Grier}, {Barth}, {Peterson}, {Vestergaard}, {Bennert}, {Canalizo}, {De Rosa}, {Filippenko} and et~al.}]{2013ApJ...767..149B}
\bibinfo{author}{{Bentz}, M.C.}, \bibinfo{author}{{Denney}, K.D.}, \bibinfo{author}{{Grier}, C.J.}, \bibinfo{author}{{Barth}, A.J.}, \bibinfo{author}{{Peterson}, B.M.}, \bibinfo{author}{{Vestergaard}, M.}, \bibinfo{author}{{Bennert}, V.N.}, \bibinfo{author}{{Canalizo}, G.}, \bibinfo{author}{{De Rosa}, G.}, \bibinfo{author}{{Filippenko}, A.V.}, \bibinfo{author}{et~al.}, \bibinfo{year}{2013}.
\newblock \bibinfo{title}{{The Low-luminosity End of the Radius-Luminosity Relationship for Active Galactic Nuclei}}.
\newblock \bibinfo{journal}{\apj} \bibinfo{volume}{767}, \bibinfo{pages}{149}.
\newblock \DOIprefix\doi{10.1088/0004-637X/767/2/149}, \href{http://arxiv.org/abs/1303.1742}{{\tt arXiv:1303.1742}}.
\bibitem[{{Bentz} et~al.(2009){Bentz}, {Walsh}, {Barth}, {Baliber}, {Bennert}, {Canalizo}, {Filippenko}, {Ganeshalingam}, {Gates}, {Greene} and et~al.}]{2009ApJ...705..199B}
\bibinfo{author}{{Bentz}, M.C.}, \bibinfo{author}{{Walsh}, J.L.}, \bibinfo{author}{{Barth}, A.J.}, \bibinfo{author}{{Baliber}, N.}, \bibinfo{author}{{Bennert}, V.N.}, \bibinfo{author}{{Canalizo}, G.}, \bibinfo{author}{{Filippenko}, A.V.}, \bibinfo{author}{{Ganeshalingam}, M.}, \bibinfo{author}{{Gates}, E.L.}, \bibinfo{author}{{Greene}, J.E.}, \bibinfo{author}{et~al.}, \bibinfo{year}{2009}.
\newblock \bibinfo{title}{{The Lick AGN Monitoring Project: Broad-line Region Radii and Black Hole Masses from Reverberation Mapping of H{\ensuremath{\beta}}}}.
\newblock \bibinfo{journal}{\apj} \bibinfo{volume}{705}, \bibinfo{pages}{199--217}.
\newblock \DOIprefix\doi{10.1088/0004-637X/705/1/199}, \href{http://arxiv.org/abs/0908.0003}{{\tt arXiv:0908.0003}}.
\bibitem[{{Bentz} et~al.(2010){Bentz}, {Walsh}, {Barth}, {Yoshii}, {Woo}, {Wang}, {Treu}, {Thornton}, {Street}, {Steele} and et~al.}]{2010ApJ...716..993B}
\bibinfo{author}{{Bentz}, M.C.}, \bibinfo{author}{{Walsh}, J.L.}, \bibinfo{author}{{Barth}, A.J.}, \bibinfo{author}{{Yoshii}, Y.}, \bibinfo{author}{{Woo}, J.H.}, \bibinfo{author}{{Wang}, X.}, \bibinfo{author}{{Treu}, T.}, \bibinfo{author}{{Thornton}, C.E.}, \bibinfo{author}{{Street}, R.A.}, \bibinfo{author}{{Steele}, T.N.}, \bibinfo{author}{et~al.}, \bibinfo{year}{2010}.
\newblock \bibinfo{title}{{The Lick AGN Monitoring Project: Reverberation Mapping of Optical Hydrogen and Helium Recombination Lines}}.
\newblock \bibinfo{journal}{\apj} \bibinfo{volume}{716}, \bibinfo{pages}{993--1011}.
\newblock \DOIprefix\doi{10.1088/0004-637X/716/2/993}, \href{http://arxiv.org/abs/1004.2922}{{\tt arXiv:1004.2922}}.
\bibitem[{{Binette} et~al.(1996){Binette}, {Wilson} and {Storchi-Bergmann}}]{1996A&A...312..365B}
\bibinfo{author}{{Binette}, L.}, \bibinfo{author}{{Wilson}, A.S.}, \bibinfo{author}{{Storchi-Bergmann}, T.}, \bibinfo{year}{1996}.
\newblock \bibinfo{title}{{Excitation and temperature of extended gas in active galaxies. II. Photoionization models with matter-bounded clouds.}}
\newblock \bibinfo{journal}{\aap} \bibinfo{volume}{312}, \bibinfo{pages}{365--379}.
\bibitem[{{Cappellari}(2017)}]{2017MNRAS.466..798C}
\bibinfo{author}{{Cappellari}, M.}, \bibinfo{year}{2017}.
\newblock \bibinfo{title}{{Improving the full spectrum fitting method: accurate convolution with Gauss-Hermite functions}}.
\newblock \bibinfo{journal}{\mnras} \bibinfo{volume}{466}, \bibinfo{pages}{798--811}.
\newblock \DOIprefix\doi{10.1093/mnras/stw3020}, \href{http://arxiv.org/abs/1607.08538}{{\tt arXiv:1607.08538}}.
\bibitem[{{Cardelli} et~al.(1989){Cardelli}, {Clayton} and {Mathis}}]{1989ApJ...345..245C}
\bibinfo{author}{{Cardelli}, J.A.}, \bibinfo{author}{{Clayton}, G.C.}, \bibinfo{author}{{Mathis}, J.S.}, \bibinfo{year}{1989}.
\newblock \bibinfo{title}{{The Relationship between Infrared, Optical, and Ultraviolet Extinction}}.
\newblock \bibinfo{journal}{\apj} \bibinfo{volume}{345}, \bibinfo{pages}{245}.
\newblock \DOIprefix\doi{10.1086/167900}.
\bibitem[{{Carlberg} et~al.(1997){Carlberg}, {Yee} and {Ellingson}}]{1997ApJ...478..462C}
\bibinfo{author}{{Carlberg}, R.G.}, \bibinfo{author}{{Yee}, H.K.C.}, \bibinfo{author}{{Ellingson}, E.}, \bibinfo{year}{1997}.
\newblock \bibinfo{title}{{The Average Mass and Light Profiles of Galaxy Clusters}}.
\newblock \bibinfo{journal}{\apj} \bibinfo{volume}{478}, \bibinfo{pages}{462--475}.
\newblock \DOIprefix\doi{10.1086/303805}, \href{http://arxiv.org/abs/astro-ph/9512087}{{\tt arXiv:astro-ph/9512087}}.
\bibitem[{{Carvalho} et~al.(2020){Carvalho}, {Dors}, {Cardaci}, {H{\"a}gele}, {Krabbe}, {P{\'e}rez-Montero}, {Monteiro}, {Armah} and {Freitas-Lemes}}]{2020MNRAS.492.5675C}
\bibinfo{author}{{Carvalho}, S.P.}, \bibinfo{author}{{Dors}, O.L.}, \bibinfo{author}{{Cardaci}, M.V.}, \bibinfo{author}{{H{\"a}gele}, G.F.}, \bibinfo{author}{{Krabbe}, A.C.}, \bibinfo{author}{{P{\'e}rez-Montero}, E.}, \bibinfo{author}{{Monteiro}, A.F.}, \bibinfo{author}{{Armah}, M.}, \bibinfo{author}{{Freitas-Lemes}, P.}, \bibinfo{year}{2020}.
\newblock \bibinfo{title}{{Chemical abundances of Seyfert 2 AGNs - II. N2 metallicity calibration based on SDSS}}.
\newblock \bibinfo{journal}{\mnras} \bibinfo{volume}{492}, \bibinfo{pages}{5675--5683}.
\newblock \DOIprefix\doi{10.1093/mnras/staa193}, \href{http://arxiv.org/abs/2001.07126}{{\tt arXiv:2001.07126}}.
\bibitem[{{Chatzikos} et~al.(2023){Chatzikos}, {Bianchi}, {Camilloni}, {Chakraborty}, {Gunasekera}, {Guzm{\'a}n}, {Milby}, {Sarkar}, {Shaw}, {van Hoof} and et~al.}]{2023RMxAA..59..327C}
\bibinfo{author}{{Chatzikos}, M.}, \bibinfo{author}{{Bianchi}, S.}, \bibinfo{author}{{Camilloni}, F.}, \bibinfo{author}{{Chakraborty}, P.}, \bibinfo{author}{{Gunasekera}, C.M.}, \bibinfo{author}{{Guzm{\'a}n}, F.}, \bibinfo{author}{{Milby}, J.S.}, \bibinfo{author}{{Sarkar}, A.}, \bibinfo{author}{{Shaw}, G.}, \bibinfo{author}{{van Hoof}, P.A.M.}, \bibinfo{author}{et~al.}, \bibinfo{year}{2023}.
\newblock \bibinfo{title}{{The 2023 Release of Cloudy}}.
\newblock \bibinfo{journal}{\rmxaa} \bibinfo{volume}{59}, \bibinfo{pages}{327--343}.
\newblock \DOIprefix\doi{10.22201/ia.01851101p.2023.59.02.12}, \href{http://arxiv.org/abs/2308.06396}{{\tt arXiv:2308.06396}}.
\bibitem[{{Crenshaw}(1986)}]{1986ApJS...62..821C}
\bibinfo{author}{{Crenshaw}, D.M.}, \bibinfo{year}{1986}.
\newblock \bibinfo{title}{{Profiles and Profile Ratios in Seyfert 1 Galaxies}}.
\newblock \bibinfo{journal}{\apjs} \bibinfo{volume}{62}, \bibinfo{pages}{821}.
\newblock \DOIprefix\doi{10.1086/191156}.
\bibitem[{{Cruise} et~al.(2025){Cruise}, {Guainazzi}, {Aird}, {Carrera}, {Costantini}, {Corrales}, {Dauser}, {Eckert}, {Gastaldello}, {Matsumoto} and et~al.}]{2025NatAs...9...36C}
\bibinfo{author}{{Cruise}, M.}, \bibinfo{author}{{Guainazzi}, M.}, \bibinfo{author}{{Aird}, J.}, \bibinfo{author}{{Carrera}, F.J.}, \bibinfo{author}{{Costantini}, E.}, \bibinfo{author}{{Corrales}, L.}, \bibinfo{author}{{Dauser}, T.}, \bibinfo{author}{{Eckert}, D.}, \bibinfo{author}{{Gastaldello}, F.}, \bibinfo{author}{{Matsumoto}, H.}, \bibinfo{author}{et~al.}, \bibinfo{year}{2025}.
\newblock \bibinfo{title}{{The NewAthena mission concept in the context of the next decade of X-ray astronomy}}.
\newblock \bibinfo{journal}{Nature Astronomy} \bibinfo{volume}{9}, \bibinfo{pages}{36--44}.
\newblock \DOIprefix\doi{10.1038/s41550-024-02416-3}, \href{http://arxiv.org/abs/2501.03100}{{\tt arXiv:2501.03100}}.
\bibitem[{{Davies} et~al.(2020){Davies}, {Baron}, {Shimizu}, {Netzer}, {Burtscher} et~al.}]{2020MNRAS.498.4150D}
\bibinfo{author}{{Davies}, R.}, \bibinfo{author}{{Baron}, D.}, \bibinfo{author}{{Shimizu}, T.}, \bibinfo{author}{{Netzer}, H.}, \bibinfo{author}{{Burtscher}, L.}, et~al., \bibinfo{year}{2020}.
\newblock \bibinfo{title}{{Ionized outflows in local luminous AGN: what are the real densities and outflow rates?}}
\newblock \bibinfo{journal}{\mnras} \bibinfo{volume}{498}, \bibinfo{pages}{4150--4177}.
\newblock \DOIprefix\doi{10.1093/mnras/staa2413}, \href{http://arxiv.org/abs/2003.06153}{{\tt arXiv:2003.06153}}.
\bibitem[{{DESI Collaboration} et~al.(2022){DESI Collaboration}, {Abareshi}, {Aguilar}, {Ahlen}, {Alam}, {Alexander}, {Alfarsy}, {Allen}, {Allende Prieto}, {Alves} and et~al.}]{2022AJ....164..207D}
\bibinfo{author}{{DESI Collaboration}}, \bibinfo{author}{{Abareshi}, B.}, \bibinfo{author}{{Aguilar}, J.}, \bibinfo{author}{{Ahlen}, S.}, \bibinfo{author}{{Alam}, S.}, \bibinfo{author}{{Alexander}, D.M.}, \bibinfo{author}{{Alfarsy}, R.}, \bibinfo{author}{{Allen}, L.}, \bibinfo{author}{{Allende Prieto}, C.}, \bibinfo{author}{{Alves}, O.}, \bibinfo{author}{et~al.}, \bibinfo{year}{2022}.
\newblock \bibinfo{title}{{Overview of the Instrumentation for the Dark Energy Spectroscopic Instrument}}.
\newblock \bibinfo{journal}{\aj} \bibinfo{volume}{164}, \bibinfo{pages}{207}.
\newblock \DOIprefix\doi{10.3847/1538-3881/ac882b}, \href{http://arxiv.org/abs/2205.10939}{{\tt arXiv:2205.10939}}.
\bibitem[{{DESI Collaboration} et~al.(2026){DESI Collaboration}, {Abdul Karim}, {Adame}, {Aguado}, {Aguilar}, {Ahlen} et~al.}]{2026AJ....171..285D}
\bibinfo{author}{{DESI Collaboration}}, \bibinfo{author}{{Abdul Karim}, M.}, \bibinfo{author}{{Adame}, A.G.}, \bibinfo{author}{{Aguado}, D.}, \bibinfo{author}{{Aguilar}, J.}, \bibinfo{author}{{Ahlen}, S.}, et~al., \bibinfo{year}{2026}.
\newblock \bibinfo{title}{{Data Release 1 of the Dark Energy Spectroscopic Instrument}}.
\newblock \bibinfo{journal}{\aj} \bibinfo{volume}{171}, \bibinfo{pages}{285}.
\newblock \DOIprefix\doi{10.3847/1538-3881/ae4c43}, \href{http://arxiv.org/abs/2503.14745}{{\tt arXiv:2503.14745}}.
\bibitem[{{Di Matteo} et~al.(2005){Di Matteo}, {Springel} and {Hernquist}}]{2005Natur.433..604D}
\bibinfo{author}{{Di Matteo}, T.}, \bibinfo{author}{{Springel}, V.}, \bibinfo{author}{{Hernquist}, L.}, \bibinfo{year}{2005}.
\newblock \bibinfo{title}{{Energy input from quasars regulates the growth and activity of black holes and their host galaxies}}.
\newblock \bibinfo{journal}{\nat} \bibinfo{volume}{433}, \bibinfo{pages}{604--607}.
\newblock \DOIprefix\doi{10.1038/nature03335}, \href{http://arxiv.org/abs/astro-ph/0502199}{{\tt arXiv:astro-ph/0502199}}.
\bibitem[{{Doj{\v{c}}inovi{\'c}} et~al.(2023){Doj{\v{c}}inovi{\'c}}, {Kova{\v{c}}evi{\'c}-Doj{\v{c}}inovi{\'c}} and {Popovi{\'c}}}]{2023AdSpR..71.1219D}
\bibinfo{author}{{Doj{\v{c}}inovi{\'c}}, I.}, \bibinfo{author}{{Kova{\v{c}}evi{\'c}-Doj{\v{c}}inovi{\'c}}, J.}, \bibinfo{author}{{Popovi{\'c}}, L.{\v{C}}.}, \bibinfo{year}{2023}.
\newblock \bibinfo{title}{{The flux ratio of the [N II] {\ensuremath{\lambda}}{\ensuremath{\lambda}} 6548, 6583 {\r{A}} lines in sample of Active Galactic Nuclei Type 2}}.
\newblock \bibinfo{journal}{Advances in Space Research} \bibinfo{volume}{71}, \bibinfo{pages}{1219--1226}.
\newblock \DOIprefix\doi{10.1016/j.asr.2022.04.041}, \href{http://arxiv.org/abs/2204.10036}{{\tt arXiv:2204.10036}}.
\bibitem[{{Dong} et~al.(2008){Dong}, {Wang}, {Wang}, {Yuan}, {Zhou}, {Dai} and {Zhang}}]{2008MNRAS.383..581D}
\bibinfo{author}{{Dong}, X.}, \bibinfo{author}{{Wang}, T.}, \bibinfo{author}{{Wang}, J.}, \bibinfo{author}{{Yuan}, W.}, \bibinfo{author}{{Zhou}, H.}, \bibinfo{author}{{Dai}, H.}, \bibinfo{author}{{Zhang}, K.}, \bibinfo{year}{2008}.
\newblock \bibinfo{title}{{Broad-line Balmer decrements in blue active galactic nuclei}}.
\newblock \bibinfo{journal}{\mnras} \bibinfo{volume}{383}, \bibinfo{pages}{581--592}.
\newblock \DOIprefix\doi{10.1111/j.1365-2966.2007.12560.x}, \href{http://arxiv.org/abs/0710.1458}{{\tt arXiv:0710.1458}}.
\bibitem[{{Donnan} et~al.(2021){Donnan}, {Horne} and {Hern{\'a}ndez Santisteban}}]{2021MNRAS.508.5449D}
\bibinfo{author}{{Donnan}, F.R.}, \bibinfo{author}{{Horne}, K.}, \bibinfo{author}{{Hern{\'a}ndez Santisteban}, J.V.}, \bibinfo{year}{2021}.
\newblock \bibinfo{title}{{Bayesian analysis of quasar light curves with a running optimal average: new time delay measurements of COSMOGRAIL gravitationally lensed quasars}}.
\newblock \bibinfo{journal}{\mnras} \bibinfo{volume}{508}, \bibinfo{pages}{5449--5467}.
\newblock \DOIprefix\doi{10.1093/mnras/stab2832}, \href{http://arxiv.org/abs/2107.12318}{{\tt arXiv:2107.12318}}.
\bibitem[{{Dressler} et~al.(1985){Dressler}, {Thompson} and {Shectman}}]{1985ApJ...288..481D}
\bibinfo{author}{{Dressler}, A.}, \bibinfo{author}{{Thompson}, I.B.}, \bibinfo{author}{{Shectman}, S.A.}, \bibinfo{year}{1985}.
\newblock \bibinfo{title}{{Statistics of emission-line galaxies in rich clusters.}}
\newblock \bibinfo{journal}{\apj} \bibinfo{volume}{288}, \bibinfo{pages}{481--486}.
\newblock \DOIprefix\doi{10.1086/162813}.
\bibitem[{{Duras} et~al.(2020){Duras}, {Bongiorno}, {Ricci}, {Piconcelli}, {Shankar}, {Lusso}, {Bianchi}, {Fiore}, {Maiolino}, {Marconi} and et~al.}]{2020A&A...636A..73D}
\bibinfo{author}{{Duras}, F.}, \bibinfo{author}{{Bongiorno}, A.}, \bibinfo{author}{{Ricci}, F.}, \bibinfo{author}{{Piconcelli}, E.}, \bibinfo{author}{{Shankar}, F.}, \bibinfo{author}{{Lusso}, E.}, \bibinfo{author}{{Bianchi}, S.}, \bibinfo{author}{{Fiore}, F.}, \bibinfo{author}{{Maiolino}, R.}, \bibinfo{author}{{Marconi}, A.}, \bibinfo{author}{et~al.}, \bibinfo{year}{2020}.
\newblock \bibinfo{title}{{Universal bolometric corrections for active galactic nuclei over seven luminosity decades}}.
\newblock \bibinfo{journal}{\aap} \bibinfo{volume}{636}, \bibinfo{pages}{A73}.
\newblock \DOIprefix\doi{10.1051/0004-6361/201936817}, \href{http://arxiv.org/abs/2001.09984}{{\tt arXiv:2001.09984}}.
\bibitem[{{Ebeling} et~al.(1998){Ebeling}, {Edge}, {Bohringer}, {Allen}, {Crawford}, {Fabian}, {Voges} and {Huchra}}]{1998MNRAS.301..881E}
\bibinfo{author}{{Ebeling}, H.}, \bibinfo{author}{{Edge}, A.C.}, \bibinfo{author}{{Bohringer}, H.}, \bibinfo{author}{{Allen}, S.W.}, \bibinfo{author}{{Crawford}, C.S.}, \bibinfo{author}{{Fabian}, A.C.}, \bibinfo{author}{{Voges}, W.}, \bibinfo{author}{{Huchra}, J.P.}, \bibinfo{year}{1998}.
\newblock \bibinfo{title}{{The ROSAT Brightest Cluster Sample - I. The compilation of the sample and the cluster log N-log S distribution}}.
\newblock \bibinfo{journal}{\mnras} \bibinfo{volume}{301}, \bibinfo{pages}{881--914}.
\newblock \DOIprefix\doi{10.1046/j.1365-8711.1998.01949.x}, \href{http://arxiv.org/abs/astro-ph/9812394}{{\tt arXiv:astro-ph/9812394}}.
\bibitem[{{Ellison} et~al.(2011){Ellison}, {Patton}, {Mendel} and {Scudder}}]{2011MNRAS.418.2043E}
\bibinfo{author}{{Ellison}, S.L.}, \bibinfo{author}{{Patton}, D.R.}, \bibinfo{author}{{Mendel}, J.T.}, \bibinfo{author}{{Scudder}, J.M.}, \bibinfo{year}{2011}.
\newblock \bibinfo{title}{{Galaxy pairs in the Sloan Digital Sky Survey - IV. Interactions trigger active galactic nuclei}}.
\newblock \bibinfo{journal}{\mnras} \bibinfo{volume}{418}, \bibinfo{pages}{2043--2053}.
\newblock \DOIprefix\doi{10.1111/j.1365-2966.2011.19624.x}, \href{http://arxiv.org/abs/1108.2711}{{\tt arXiv:1108.2711}}.
\bibitem[{{Fausnaugh}(2017)}]{2017PASP..129b4007F}
\bibinfo{author}{{Fausnaugh}, M.M.}, \bibinfo{year}{2017}.
\newblock \bibinfo{title}{{A New Approach to the Internal Calibration of Reverberation-Mapping Spectra}}.
\newblock \bibinfo{journal}{\pasp} \bibinfo{volume}{129}, \bibinfo{pages}{024007}.
\newblock \DOIprefix\doi{10.1088/1538-3873/129/972/024007}, \href{http://arxiv.org/abs/1609.04014}{{\tt arXiv:1609.04014}}.
\bibitem[{{Filippenko}(1982)}]{1982PASP...94..715F}
\bibinfo{author}{{Filippenko}, A.V.}, \bibinfo{year}{1982}.
\newblock \bibinfo{title}{{The importance of atmospheric differential refraction in spectrophotometry.}}
\newblock \bibinfo{journal}{\pasp} \bibinfo{volume}{94}, \bibinfo{pages}{715--721}.
\newblock \DOIprefix\doi{10.1086/131052}.
\bibitem[{{Fiore} et~al.(2017){Fiore}, {Feruglio}, {Shankar}, {Bischetti}, {Bongiorno}, {Brusa}, {Carniani}, {Cicone}, {Duras}, {Lamastra} and et~al.}]{2017A&A...601A.143F}
\bibinfo{author}{{Fiore}, F.}, \bibinfo{author}{{Feruglio}, C.}, \bibinfo{author}{{Shankar}, F.}, \bibinfo{author}{{Bischetti}, M.}, \bibinfo{author}{{Bongiorno}, A.}, \bibinfo{author}{{Brusa}, M.}, \bibinfo{author}{{Carniani}, S.}, \bibinfo{author}{{Cicone}, C.}, \bibinfo{author}{{Duras}, F.}, \bibinfo{author}{{Lamastra}, A.}, \bibinfo{author}{et~al.}, \bibinfo{year}{2017}.
\newblock \bibinfo{title}{{AGN wind scaling relations and the co-evolution of black holes and galaxies}}.
\newblock \bibinfo{journal}{\aap} \bibinfo{volume}{601}, \bibinfo{pages}{A143}.
\newblock \DOIprefix\doi{10.1051/0004-6361/201629478}, \href{http://arxiv.org/abs/1702.04507}{{\tt arXiv:1702.04507}}.
\bibitem[{{Fischer} et~al.(2013){Fischer}, {Crenshaw}, {Kraemer} and {Schmitt}}]{2013ApJS..209....1F}
\bibinfo{author}{{Fischer}, T.C.}, \bibinfo{author}{{Crenshaw}, D.M.}, \bibinfo{author}{{Kraemer}, S.B.}, \bibinfo{author}{{Schmitt}, H.R.}, \bibinfo{year}{2013}.
\newblock \bibinfo{title}{{Determining Inclinations of Active Galactic Nuclei via their Narrow-line Region Kinematics. I. Observational Results}}.
\newblock \bibinfo{journal}{\apjs} \bibinfo{volume}{209}, \bibinfo{pages}{1}.
\newblock \DOIprefix\doi{10.1088/0067-0049/209/1/1}, \href{http://arxiv.org/abs/1308.4129}{{\tt arXiv:1308.4129}}.
\bibitem[{{Fitzpatrick} et~al.(2014){Fitzpatrick}, {Olsen}, {Economou}, {Stobie}, {Beers}, {Dickinson}, {Norris}, {Saha}, {Seaman}, {Silva} and et~al.}]{2014SPIE.9149E..1TF}
\bibinfo{author}{{Fitzpatrick}, M.J.}, \bibinfo{author}{{Olsen}, K.}, \bibinfo{author}{{Economou}, F.}, \bibinfo{author}{{Stobie}, E.B.}, \bibinfo{author}{{Beers}, T.C.}, \bibinfo{author}{{Dickinson}, M.}, \bibinfo{author}{{Norris}, P.}, \bibinfo{author}{{Saha}, A.}, \bibinfo{author}{{Seaman}, R.}, \bibinfo{author}{{Silva}, D.R.}, \bibinfo{author}{et~al.}, \bibinfo{year}{2014}.
\newblock \bibinfo{title}{{The NOAO Data Laboratory: a conceptual overview}}, in: \bibinfo{editor}{{Peck}, A.B.}, \bibinfo{editor}{{Benn}, C.R.}, \bibinfo{editor}{{Seaman}, R.L.} (Eds.), \bibinfo{booktitle}{Observatory Operations: Strategies, Processes, and Systems V}, p. \bibinfo{pages}{91491T}.
\newblock \DOIprefix\doi{10.1117/12.2057445}.
\bibitem[{{Foreman-Mackey} et~al.(2013){Foreman-Mackey}, {Hogg}, {Lang} and {Goodman}}]{2013PASP..125..306F}
\bibinfo{author}{{Foreman-Mackey}, D.}, \bibinfo{author}{{Hogg}, D.W.}, \bibinfo{author}{{Lang}, D.}, \bibinfo{author}{{Goodman}, J.}, \bibinfo{year}{2013}.
\newblock \bibinfo{title}{{emcee: The MCMC Hammer}}.
\newblock \bibinfo{journal}{\pasp} \bibinfo{volume}{125}, \bibinfo{pages}{306}.
\newblock \DOIprefix\doi{10.1086/670067}, \href{http://arxiv.org/abs/1202.3665}{{\tt arXiv:1202.3665}}.
\bibitem[{{Gaskell} and {Ferland}(1984)}]{1984PASP...96..393G}
\bibinfo{author}{{Gaskell}, C.M.}, \bibinfo{author}{{Ferland}, G.J.}, \bibinfo{year}{1984}.
\newblock \bibinfo{title}{{Theoretical hydrogen-line ratios for the narrow-line regions of active galactic nuclei}}.
\newblock \bibinfo{journal}{\pasp} \bibinfo{volume}{96}, \bibinfo{pages}{393--397}.
\newblock \DOIprefix\doi{10.1086/131352}.
\bibitem[{{Gaskell} and {Peterson}(1987)}]{1987ApJS...65....1G}
\bibinfo{author}{{Gaskell}, C.M.}, \bibinfo{author}{{Peterson}, B.M.}, \bibinfo{year}{1987}.
\newblock \bibinfo{title}{{The Accuracy of Cross-Correlation Estimates of Quasar Emission-Line Region Sizes}}.
\newblock \bibinfo{journal}{\apjs} \bibinfo{volume}{65}, \bibinfo{pages}{1}.
\newblock \DOIprefix\doi{10.1086/191216}.
\bibitem[{{Greene} and {Ho}(2005)}]{2005ApJ...630..122G}
\bibinfo{author}{{Greene}, J.E.}, \bibinfo{author}{{Ho}, L.C.}, \bibinfo{year}{2005}.
\newblock \bibinfo{title}{{Estimating Black Hole Masses in Active Galaxies Using the H{\ensuremath{\alpha}} Emission Line}}.
\newblock \bibinfo{journal}{\apj} \bibinfo{volume}{630}, \bibinfo{pages}{122--129}.
\newblock \DOIprefix\doi{10.1086/431897}, \href{http://arxiv.org/abs/astro-ph/0508335}{{\tt arXiv:astro-ph/0508335}}.
\bibitem[{{Greene} and {Ho}(2007)}]{2007ApJ...667..131G}
\bibinfo{author}{{Greene}, J.E.}, \bibinfo{author}{{Ho}, L.C.}, \bibinfo{year}{2007}.
\newblock \bibinfo{title}{{The Mass Function of Active Black Holes in the Local Universe}}.
\newblock \bibinfo{journal}{\apj} \bibinfo{volume}{667}, \bibinfo{pages}{131--148}.
\newblock \DOIprefix\doi{10.1086/520497}, \href{http://arxiv.org/abs/0705.0020}{{\tt arXiv:0705.0020}}.
\bibitem[{{Grier} et~al.(2013){Grier}, {Martini}, {Watson}, {Peterson}, {Bentz}, {Dasyra}, {Dietrich}, {Ferrarese}, {Pogge} and {Zu}}]{2013ApJ...773...90G}
\bibinfo{author}{{Grier}, C.J.}, \bibinfo{author}{{Martini}, P.}, \bibinfo{author}{{Watson}, L.C.}, \bibinfo{author}{{Peterson}, B.M.}, \bibinfo{author}{{Bentz}, M.C.}, \bibinfo{author}{{Dasyra}, K.M.}, \bibinfo{author}{{Dietrich}, M.}, \bibinfo{author}{{Ferrarese}, L.}, \bibinfo{author}{{Pogge}, R.W.}, \bibinfo{author}{{Zu}, Y.}, \bibinfo{year}{2013}.
\newblock \bibinfo{title}{{Stellar Velocity Dispersion Measurements in High-luminosity Quasar Hosts and Implications for the AGN Black Hole Mass Scale}}.
\newblock \bibinfo{journal}{\apj} \bibinfo{volume}{773}, \bibinfo{pages}{90}.
\newblock \DOIprefix\doi{10.1088/0004-637X/773/2/90}, \href{http://arxiv.org/abs/1305.2447}{{\tt arXiv:1305.2447}}.
\bibitem[{{Gunn} and {Gott}(1972)}]{1972ApJ...176....1G}
\bibinfo{author}{{Gunn}, J.E.}, \bibinfo{author}{{Gott}, III, J.R.}, \bibinfo{year}{1972}.
\newblock \bibinfo{title}{{On the Infall of Matter Into Clusters of Galaxies and Some Effects on Their Evolution}}.
\newblock \bibinfo{journal}{\apj} \bibinfo{volume}{176}, \bibinfo{pages}{1}.
\newblock \DOIprefix\doi{10.1086/151605}.
\bibitem[{{Guy} et~al.(2023){Guy}, {Bailey}, {Kremin}, {Alam}, {Alexander}, {Allende Prieto}, {BenZvi}, {Bolton}, {Brooks}, {Chaussidon} and et~al.}]{2023AJ....165..144G}
\bibinfo{author}{{Guy}, J.}, \bibinfo{author}{{Bailey}, S.}, \bibinfo{author}{{Kremin}, A.}, \bibinfo{author}{{Alam}, S.}, \bibinfo{author}{{Alexander}, D.M.}, \bibinfo{author}{{Allende Prieto}, C.}, \bibinfo{author}{{BenZvi}, S.}, \bibinfo{author}{{Bolton}, A.S.}, \bibinfo{author}{{Brooks}, D.}, \bibinfo{author}{{Chaussidon}, E.}, \bibinfo{author}{et~al.}, \bibinfo{year}{2023}.
\newblock \bibinfo{title}{{The Spectroscopic Data Processing Pipeline for the Dark Energy Spectroscopic Instrument}}.
\newblock \bibinfo{journal}{\aj} \bibinfo{volume}{165}, \bibinfo{pages}{144}.
\newblock \DOIprefix\doi{10.3847/1538-3881/acb212}, \href{http://arxiv.org/abs/2209.14482}{{\tt arXiv:2209.14482}}.
\bibitem[{{Halpern} and {Steiner}(1983)}]{1983ApJ...269L..37H}
\bibinfo{author}{{Halpern}, J.P.}, \bibinfo{author}{{Steiner}, J.E.}, \bibinfo{year}{1983}.
\newblock \bibinfo{title}{{Low ionization active galactic nuclei : X-ray or shock heated ?}}
\newblock \bibinfo{journal}{\apjl} \bibinfo{volume}{269}, \bibinfo{pages}{L37--L41}.
\newblock \DOIprefix\doi{10.1086/184051}.
\bibitem[{{Harris} et~al.(2020){Harris}, {Millman}, {van der Walt}, {Gommers}, {Virtanen}, {Cournapeau}, {Wieser}, {Taylor}, {Berg}, {Smith} and et~al.}]{2020Natur.585..357H}
\bibinfo{author}{{Harris}, C.R.}, \bibinfo{author}{{Millman}, K.J.}, \bibinfo{author}{{van der Walt}, S.J.}, \bibinfo{author}{{Gommers}, R.}, \bibinfo{author}{{Virtanen}, P.}, \bibinfo{author}{{Cournapeau}, D.}, \bibinfo{author}{{Wieser}, E.}, \bibinfo{author}{{Taylor}, J.}, \bibinfo{author}{{Berg}, S.}, \bibinfo{author}{{Smith}, N.J.}, \bibinfo{author}{et~al.}, \bibinfo{year}{2020}.
\newblock \bibinfo{title}{{Array programming with NumPy}}.
\newblock \bibinfo{journal}{\nat} \bibinfo{volume}{585}, \bibinfo{pages}{357--362}.
\newblock \DOIprefix\doi{10.1038/s41586-020-2649-2}, \href{http://arxiv.org/abs/2006.10256}{{\tt arXiv:2006.10256}}.
\bibitem[{{Hopkins} and {Elvis}(2010)}]{2010MNRAS.401....7H}
\bibinfo{author}{{Hopkins}, P.F.}, \bibinfo{author}{{Elvis}, M.}, \bibinfo{year}{2010}.
\newblock \bibinfo{title}{{Quasar feedback: more bang for your buck}}.
\newblock \bibinfo{journal}{\mnras} \bibinfo{volume}{401}, \bibinfo{pages}{7--14}.
\newblock \DOIprefix\doi{10.1111/j.1365-2966.2009.15643.x}, \href{http://arxiv.org/abs/0904.0649}{{\tt arXiv:0904.0649}}.
\bibitem[{{Horne} et~al.(2004){Horne}, {Peterson}, {Collier} and {Netzer}}]{2004PASP..116..465H}
\bibinfo{author}{{Horne}, K.}, \bibinfo{author}{{Peterson}, B.M.}, \bibinfo{author}{{Collier}, S.J.}, \bibinfo{author}{{Netzer}, H.}, \bibinfo{year}{2004}.
\newblock \bibinfo{title}{{Observational Requirements for High-Fidelity Reverberation Mapping}}.
\newblock \bibinfo{journal}{\pasp} \bibinfo{volume}{116}, \bibinfo{pages}{465--476}.
\newblock \DOIprefix\doi{10.1086/420755}.
\bibitem[{{Hunter}(2007)}]{2007CSE.....9...90H}
\bibinfo{author}{{Hunter}, J.D.}, \bibinfo{year}{2007}.
\newblock \bibinfo{title}{{Matplotlib: A 2D Graphics Environment}}.
\newblock \bibinfo{journal}{Computing in Science and Engineering} \bibinfo{volume}{9}, \bibinfo{pages}{90--95}.
\newblock \DOIprefix\doi{10.1109/MCSE.2007.55}.
\bibitem[{{Jaff{\'e}} et~al.(2015){Jaff{\'e}}, {Smith}, {Candlish}, {Poggianti}, {Sheen} and {Verheijen}}]{2015MNRAS.448.1715J}
\bibinfo{author}{{Jaff{\'e}}, Y.L.}, \bibinfo{author}{{Smith}, R.}, \bibinfo{author}{{Candlish}, G.N.}, \bibinfo{author}{{Poggianti}, B.M.}, \bibinfo{author}{{Sheen}, Y.K.}, \bibinfo{author}{{Verheijen}, M.A.W.}, \bibinfo{year}{2015}.
\newblock \bibinfo{title}{{BUDHIES II: a phase-space view of H I gas stripping and star formation quenching in cluster galaxies}}.
\newblock \bibinfo{journal}{\mnras} \bibinfo{volume}{448}, \bibinfo{pages}{1715--1728}.
\newblock \DOIprefix\doi{10.1093/mnras/stv100}, \href{http://arxiv.org/abs/1501.03819}{{\tt arXiv:1501.03819}}.
\bibitem[{{Jones} et~al.(2013){Jones}, {Noll}, {Kausch}, {Szyszka} and {Kimeswenger}}]{2013A&A...560A..91J}
\bibinfo{author}{{Jones}, A.}, \bibinfo{author}{{Noll}, S.}, \bibinfo{author}{{Kausch}, W.}, \bibinfo{author}{{Szyszka}, C.}, \bibinfo{author}{{Kimeswenger}, S.}, \bibinfo{year}{2013}.
\newblock \bibinfo{title}{{An advanced scattered moonlight model for Cerro Paranal}}.
\newblock \bibinfo{journal}{\aap} \bibinfo{volume}{560}, \bibinfo{pages}{A91}.
\newblock \DOIprefix\doi{10.1051/0004-6361/201322433}, \href{http://arxiv.org/abs/1310.7030}{{\tt arXiv:1310.7030}}.
\bibitem[{{Juneau} et~al.(2025){Juneau}, {Jacques}, {Pothier}, {Bolton}, {Weaver}, {Pucha}, {McManus}, {Nikutta} and {Olsen}}]{2025ASPC..541...77J}
\bibinfo{author}{{Juneau}, S.}, \bibinfo{author}{{Jacques}, A.}, \bibinfo{author}{{Pothier}, S.}, \bibinfo{author}{{Bolton}, A.S.}, \bibinfo{author}{{Weaver}, B.A.}, \bibinfo{author}{{Pucha}, R.}, \bibinfo{author}{{McManus}, S.}, \bibinfo{author}{{Nikutta}, R.}, \bibinfo{author}{{Olsen}, K.}, \bibinfo{year}{2025}.
\newblock \bibinfo{title}{{SPARCL: SPectra Analysis and Retrievable Catalog Lab}}, in: \bibinfo{editor}{{Jacques}, A.}, \bibinfo{editor}{{Seaman}, R.}, \bibinfo{editor}{{Gandilo}, N.}, \bibinfo{editor}{{Linder}, T.} (Eds.), \bibinfo{booktitle}{Astronomical Data Analysis Software and Systems XXXIII}, \bibinfo{publisher}{ASP}. p.~\bibinfo{pages}{77}.
\newblock \DOIprefix\doi{10.26624/FMJS9195}, \href{http://arxiv.org/abs/2401.05576}{{\tt arXiv:2401.05576}}.
\bibitem[{Kass and Raftery(1995)}]{Kass01061995}
\bibinfo{author}{Kass, R.E.}, \bibinfo{author}{Raftery, A.E.}, \bibinfo{year}{1995}.
\newblock \bibinfo{title}{Bayes factors}.
\newblock \bibinfo{journal}{Journal of the American Statistical Association} \bibinfo{volume}{90}, \bibinfo{pages}{773--795}.
\newblock \DOIprefix\doi{10.1080/01621459.1995.10476572}.
\bibitem[{{Kauffmann} et~al.(2003){Kauffmann}, {Heckman}, {Tremonti}, {Brinchmann}, {Charlot}, {White}, {Ridgway}, {Brinkmann}, {Fukugita}, {Hall} and et~al.}]{2003MNRAS.346.1055K}
\bibinfo{author}{{Kauffmann}, G.}, \bibinfo{author}{{Heckman}, T.M.}, \bibinfo{author}{{Tremonti}, C.}, \bibinfo{author}{{Brinchmann}, J.}, \bibinfo{author}{{Charlot}, S.}, \bibinfo{author}{{White}, S.D.M.}, \bibinfo{author}{{Ridgway}, S.E.}, \bibinfo{author}{{Brinkmann}, J.}, \bibinfo{author}{{Fukugita}, M.}, \bibinfo{author}{{Hall}, P.B.}, \bibinfo{author}{et~al.}, \bibinfo{year}{2003}.
\newblock \bibinfo{title}{{The host galaxies of active galactic nuclei}}.
\newblock \bibinfo{journal}{\mnras} \bibinfo{volume}{346}, \bibinfo{pages}{1055--1077}.
\newblock \DOIprefix\doi{10.1111/j.1365-2966.2003.07154.x}, \href{http://arxiv.org/abs/astro-ph/0304239}{{\tt arXiv:astro-ph/0304239}}.
\bibitem[{{Kelly} et~al.(2009){Kelly}, {Bechtold} and {Siemiginowska}}]{2009ApJ...698..895K}
\bibinfo{author}{{Kelly}, B.C.}, \bibinfo{author}{{Bechtold}, J.}, \bibinfo{author}{{Siemiginowska}, A.}, \bibinfo{year}{2009}.
\newblock \bibinfo{title}{{Are the Variations in Quasar Optical Flux Driven by Thermal Fluctuations?}}
\newblock \bibinfo{journal}{\apj} \bibinfo{volume}{698}, \bibinfo{pages}{895--910}.
\newblock \DOIprefix\doi{10.1088/0004-637X/698/1/895}, \href{http://arxiv.org/abs/0903.5315}{{\tt arXiv:0903.5315}}.
\bibitem[{{Kewley} et~al.(2001){Kewley}, {Dopita}, {Sutherland}, {Heisler} and {Trevena}}]{2001ApJ...556..121K}
\bibinfo{author}{{Kewley}, L.J.}, \bibinfo{author}{{Dopita}, M.A.}, \bibinfo{author}{{Sutherland}, R.S.}, \bibinfo{author}{{Heisler}, C.A.}, \bibinfo{author}{{Trevena}, J.}, \bibinfo{year}{2001}.
\newblock \bibinfo{title}{{Theoretical Modeling of Starburst Galaxies}}.
\newblock \bibinfo{journal}{\apj} \bibinfo{volume}{556}, \bibinfo{pages}{121--140}.
\newblock \DOIprefix\doi{10.1086/321545}, \href{http://arxiv.org/abs/astro-ph/0106324}{{\tt arXiv:astro-ph/0106324}}.
\bibitem[{{Kewley} et~al.(2006){Kewley}, {Groves}, {Kauffmann} and {Heckman}}]{2006MNRAS.372..961K}
\bibinfo{author}{{Kewley}, L.J.}, \bibinfo{author}{{Groves}, B.}, \bibinfo{author}{{Kauffmann}, G.}, \bibinfo{author}{{Heckman}, T.}, \bibinfo{year}{2006}.
\newblock \bibinfo{title}{{The host galaxies and classification of active galactic nuclei}}.
\newblock \bibinfo{journal}{\mnras} \bibinfo{volume}{372}, \bibinfo{pages}{961--976}.
\newblock \DOIprefix\doi{10.1111/j.1365-2966.2006.10859.x}, \href{http://arxiv.org/abs/astro-ph/0605681}{{\tt arXiv:astro-ph/0605681}}.
\bibitem[{{Kormendy} and {Ho}(2013)}]{2013ARA&A..51..511K}
\bibinfo{author}{{Kormendy}, J.}, \bibinfo{author}{{Ho}, L.C.}, \bibinfo{year}{2013}.
\newblock \bibinfo{title}{{Coevolution (Or Not) of Supermassive Black Holes and Host Galaxies}}.
\newblock \bibinfo{journal}{\araa} \bibinfo{volume}{51}, \bibinfo{pages}{511--653}.
\newblock \DOIprefix\doi{10.1146/annurev-astro-082708-101811}, \href{http://arxiv.org/abs/1304.7762}{{\tt arXiv:1304.7762}}.
\bibitem[{{Lam} et~al.(2023){Lam}, {Smith}, {Arcavi}, {Steele}, {Veitch-Michaelis} and {Wyrzykowski}}]{2023AJ....166...13L}
\bibinfo{author}{{Lam}, M.C.}, \bibinfo{author}{{Smith}, R.J.}, \bibinfo{author}{{Arcavi}, I.}, \bibinfo{author}{{Steele}, I.A.}, \bibinfo{author}{{Veitch-Michaelis}, J.}, \bibinfo{author}{{Wyrzykowski}, L.}, \bibinfo{year}{2023}.
\newblock \bibinfo{title}{{Automated SpectroPhotometric Image REDuction (ASPIRED)}}.
\newblock \bibinfo{journal}{\aj} \bibinfo{volume}{166}, \bibinfo{pages}{13}.
\newblock \DOIprefix\doi{10.3847/1538-3881/acd75c}, \href{http://arxiv.org/abs/2111.02127}{{\tt arXiv:2111.02127}}.
\bibitem[{{Lee} et~al.(2017){Lee}, {Hwang}, {Sohn} and {Lee}}]{2017ApJ...835..280L}
\bibinfo{author}{{Lee}, G.H.}, \bibinfo{author}{{Hwang}, H.S.}, \bibinfo{author}{{Sohn}, J.}, \bibinfo{author}{{Lee}, M.G.}, \bibinfo{year}{2017}.
\newblock \bibinfo{title}{{The Fastest Galaxy Evolution in an Unbiased Compact Group Sample with WISE}}.
\newblock \bibinfo{journal}{\apj} \bibinfo{volume}{835}, \bibinfo{pages}{280}.
\newblock \DOIprefix\doi{10.3847/1538-4357/835/2/280}, \href{http://arxiv.org/abs/1701.01102}{{\tt arXiv:1701.01102}}.
\bibitem[{{Leschinski}(2021)}]{2021ascl.soft09007L}
\bibinfo{author}{{Leschinski}, K.}, \bibinfo{year}{2021}.
\newblock \bibinfo{title}{{SkyCalc\_ipy: SkyCalc wrapper for interactive Python}}.
\newblock \bibinfo{howpublished}{Astrophysics Source Code Library, record ascl:2109.007}.
\newblock \href{http://arxiv.org/abs/2109.007}{{\tt arXiv:2109.007}}.
\bibitem[{{Li} et~al.(2024){Li}, {Feng}, {Liu}, {Bai}, {Ji}, {Pang}, {Cheng}, {Lu}, {Wang} and {Li}}]{2024ApJ...972..105L}
\bibinfo{author}{{Li}, S.S.}, \bibinfo{author}{{Feng}, H.C.}, \bibinfo{author}{{Liu}, H.T.}, \bibinfo{author}{{Bai}, J.M.}, \bibinfo{author}{{Ji}, X.}, \bibinfo{author}{{Pang}, Y.X.}, \bibinfo{author}{{Cheng}, C.}, \bibinfo{author}{{Lu}, K.X.}, \bibinfo{author}{{Wang}, J.G.}, \bibinfo{author}{{Li}, R.}, \bibinfo{year}{2024}.
\newblock \bibinfo{title}{{Velocity-resolved Ionization Mapping of Broad Line Region. I. Insights into Diverse Geometry and Kinematics}}.
\newblock \bibinfo{journal}{\apj} \bibinfo{volume}{972}, \bibinfo{pages}{105}.
\newblock \DOIprefix\doi{10.3847/1538-4357/ad60c1}, \href{http://arxiv.org/abs/2407.05414}{{\tt arXiv:2407.05414}}.
\bibitem[{{Loewenstein}(2013)}]{2013ApJ...773...52L}
\bibinfo{author}{{Loewenstein}, M.}, \bibinfo{year}{2013}.
\newblock \bibinfo{title}{{Perspectives on Intracluster Enrichment and the Stellar Initial Mass Function in Elliptical Galaxies}}.
\newblock \bibinfo{journal}{\apj} \bibinfo{volume}{773}, \bibinfo{pages}{52}.
\newblock \DOIprefix\doi{10.1088/0004-637X/773/1/52}, \href{http://arxiv.org/abs/1301.3200}{{\tt arXiv:1301.3200}}.
\bibitem[{{MacLeod} et~al.(2010){MacLeod}, {Ivezi{\'c}}, {Kochanek}, {Koz{\l}owski}, {Kelly}, {Bullock}, {Kimball}, {Sesar}, {Westman}, {Brooks} and et~al.}]{2010ApJ...721.1014M}
\bibinfo{author}{{MacLeod}, C.L.}, \bibinfo{author}{{Ivezi{\'c}}, {\v{Z}}.}, \bibinfo{author}{{Kochanek}, C.S.}, \bibinfo{author}{{Koz{\l}owski}, S.}, \bibinfo{author}{{Kelly}, B.}, \bibinfo{author}{{Bullock}, E.}, \bibinfo{author}{{Kimball}, A.}, \bibinfo{author}{{Sesar}, B.}, \bibinfo{author}{{Westman}, D.}, \bibinfo{author}{{Brooks}, K.}, \bibinfo{author}{et~al.}, \bibinfo{year}{2010}.
\newblock \bibinfo{title}{{Modeling the Time Variability of SDSS Stripe 82 Quasars as a Damped Random Walk}}.
\newblock \bibinfo{journal}{\apj} \bibinfo{volume}{721}, \bibinfo{pages}{1014--1033}.
\newblock \DOIprefix\doi{10.1088/0004-637X/721/2/1014}, \href{http://arxiv.org/abs/1004.0276}{{\tt arXiv:1004.0276}}.
\bibitem[{{Maiolino} et~al.(2012){Maiolino}, {Gallerani}, {Neri}, {Cicone}, {Ferrara}, {Genzel}, {Lutz}, {Sturm}, {Tacconi}, {Walter} and et~al.}]{2012MNRAS.425L..66M}
\bibinfo{author}{{Maiolino}, R.}, \bibinfo{author}{{Gallerani}, S.}, \bibinfo{author}{{Neri}, R.}, \bibinfo{author}{{Cicone}, C.}, \bibinfo{author}{{Ferrara}, A.}, \bibinfo{author}{{Genzel}, R.}, \bibinfo{author}{{Lutz}, D.}, \bibinfo{author}{{Sturm}, E.}, \bibinfo{author}{{Tacconi}, L.J.}, \bibinfo{author}{{Walter}, F.}, \bibinfo{author}{et~al.}, \bibinfo{year}{2012}.
\newblock \bibinfo{title}{{Evidence of strong quasar feedback in the early Universe}}.
\newblock \bibinfo{journal}{\mnras} \bibinfo{volume}{425}, \bibinfo{pages}{L66--L70}.
\newblock \DOIprefix\doi{10.1111/j.1745-3933.2012.01303.x}, \href{http://arxiv.org/abs/1204.2904}{{\tt arXiv:1204.2904}}.
\bibitem[{{Maksym} et~al.(2013){Maksym}, {Ulmer}, {Eracleous}, {Guennou} and {Ho}}]{2013MNRAS.435.1904M}
\bibinfo{author}{{Maksym}, W.P.}, \bibinfo{author}{{Ulmer}, M.P.}, \bibinfo{author}{{Eracleous}, M.C.}, \bibinfo{author}{{Guennou}, L.}, \bibinfo{author}{{Ho}, L.C.}, \bibinfo{year}{2013}.
\newblock \bibinfo{title}{{A tidal flare candidate in Abell 1795}}.
\newblock \bibinfo{journal}{\mnras} \bibinfo{volume}{435}, \bibinfo{pages}{1904--1927}.
\newblock \DOIprefix\doi{10.1093/mnras/stt1379}, \href{http://arxiv.org/abs/1307.6556}{{\tt arXiv:1307.6556}}.
\bibitem[{{Mantz} et~al.(2017){Mantz}, {Allen}, {Morris}, {Simionescu}, {Urban}, {Werner} and {Zhuravleva}}]{2017MNRAS.472.2877M}
\bibinfo{author}{{Mantz}, A.B.}, \bibinfo{author}{{Allen}, S.W.}, \bibinfo{author}{{Morris}, R.G.}, \bibinfo{author}{{Simionescu}, A.}, \bibinfo{author}{{Urban}, O.}, \bibinfo{author}{{Werner}, N.}, \bibinfo{author}{{Zhuravleva}, I.}, \bibinfo{year}{2017}.
\newblock \bibinfo{title}{{The metallicity of the intracluster medium over cosmic time: further evidence for early enrichment}}.
\newblock \bibinfo{journal}{\mnras} \bibinfo{volume}{472}, \bibinfo{pages}{2877--2888}.
\newblock \DOIprefix\doi{10.1093/mnras/stx2200}, \href{http://arxiv.org/abs/1706.01476}{{\tt arXiv:1706.01476}}.
\bibitem[{{Marconi} et~al.(2004){Marconi}, {Risaliti}, {Gilli}, {Hunt}, {Maiolino} and {Salvati}}]{2004MNRAS.351..169M}
\bibinfo{author}{{Marconi}, A.}, \bibinfo{author}{{Risaliti}, G.}, \bibinfo{author}{{Gilli}, R.}, \bibinfo{author}{{Hunt}, L.K.}, \bibinfo{author}{{Maiolino}, R.}, \bibinfo{author}{{Salvati}, M.}, \bibinfo{year}{2004}.
\newblock \bibinfo{title}{{Local supermassive black holes, relics of active galactic nuclei and the X-ray background}}.
\newblock \bibinfo{journal}{\mnras} \bibinfo{volume}{351}, \bibinfo{pages}{169--185}.
\newblock \DOIprefix\doi{10.1111/j.1365-2966.2004.07765.x}, \href{http://arxiv.org/abs/astro-ph/0311619}{{\tt arXiv:astro-ph/0311619}}.
\bibitem[{{Martini}(2004)}]{2004cbhg.symp..169M}
\bibinfo{author}{{Martini}, P.}, \bibinfo{year}{2004}.
\newblock \bibinfo{title}{{QSO Lifetimes}}, in: \bibinfo{editor}{{Ho}, L.C.} (Ed.), \bibinfo{booktitle}{Coevolution of Black Holes and Galaxies}, p. \bibinfo{pages}{169}.
\newblock \DOIprefix\doi{10.48550/arXiv.astro-ph/0304009}, \href{http://arxiv.org/abs/astro-ph/0304009}{{\tt arXiv:astro-ph/0304009}}.
\bibitem[{{McKinney}(2010)}]{2010scpy.soft.....M}
\bibinfo{author}{{McKinney}, W.}, \bibinfo{year}{2010}.
\newblock \bibinfo{title}{{Data Structures for Statistical Computing in Python}}.
\newblock \bibinfo{howpublished}{Proceedings of the 9th Python in Science Conference}.
\newblock \DOIprefix\doi{10.25080/Majora-92bf1922-00a}.
\bibitem[{{McLure} and {Dunlop}(2004)}]{2004MNRAS.352.1390M}
\bibinfo{author}{{McLure}, R.J.}, \bibinfo{author}{{Dunlop}, J.S.}, \bibinfo{year}{2004}.
\newblock \bibinfo{title}{{The cosmological evolution of quasar black hole masses}}.
\newblock \bibinfo{journal}{\mnras} \bibinfo{volume}{352}, \bibinfo{pages}{1390--1404}.
\newblock \DOIprefix\doi{10.1111/j.1365-2966.2004.08034.x}, \href{http://arxiv.org/abs/astro-ph/0310267}{{\tt arXiv:astro-ph/0310267}}.
\bibitem[{{Morton}(1991)}]{1991ApJS...77..119M}
\bibinfo{author}{{Morton}, D.C.}, \bibinfo{year}{1991}.
\newblock \bibinfo{title}{{Atomic Data for Resonance Absorption Lines. I. Wavelengths Longward of the Lyman Limit}}.
\newblock \bibinfo{journal}{\apjs} \bibinfo{volume}{77}, \bibinfo{pages}{119}.
\newblock \DOIprefix\doi{10.1086/191601}.
\bibitem[{{Nelson} et~al.(2000){Nelson}, {Weistrop}, {Hutchings}, {Crenshaw}, {Gull}, {Kaiser}, {Kraemer} and {Lindler}}]{2000ApJ...531..257N}
\bibinfo{author}{{Nelson}, C.H.}, \bibinfo{author}{{Weistrop}, D.}, \bibinfo{author}{{Hutchings}, J.B.}, \bibinfo{author}{{Crenshaw}, D.M.}, \bibinfo{author}{{Gull}, T.R.}, \bibinfo{author}{{Kaiser}, M.E.}, \bibinfo{author}{{Kraemer}, S.B.}, \bibinfo{author}{{Lindler}, D.}, \bibinfo{year}{2000}.
\newblock \bibinfo{title}{{Space Telescope Imaging Spectrograph Long-Slit Spectroscopy of the Narrow-Line Region of NGC 4151. I. Kinematics and Emission-Line Ratios}}.
\newblock \bibinfo{journal}{\apj} \bibinfo{volume}{531}, \bibinfo{pages}{257--277}.
\newblock \DOIprefix\doi{10.1086/308456}, \href{http://arxiv.org/abs/astro-ph/9910019}{{\tt arXiv:astro-ph/9910019}}.
\bibitem[{Netzer(2002)}]{netzer2002agn}
\bibinfo{author}{Netzer, H.}, \bibinfo{year}{2002}.
\newblock \bibinfo{title}{{AGN Emission Lines}}.
\newblock \bibinfo{howpublished}{NASA/IPAC Extragalactic Database (NED) Level 5 Knowledgebase}.
\newblock \URLprefix \url{https://ned.ipac.caltech.edu/level5/March02/Netzer/Netzer1.html}. \bibinfo{note}{accessed: 2026-07-31}.
\bibitem[{{Nikutta} et~al.(2020){Nikutta}, {Fitzpatrick}, {Scott} and {Weaver}}]{2020A&C....3300411N}
\bibinfo{author}{{Nikutta}, R.}, \bibinfo{author}{{Fitzpatrick}, M.}, \bibinfo{author}{{Scott}, A.}, \bibinfo{author}{{Weaver}, B.A.}, \bibinfo{year}{2020}.
\newblock \bibinfo{title}{{Data Lab-A community science platform}}.
\newblock \bibinfo{journal}{Astronomy and Computing} \bibinfo{volume}{33}, \bibinfo{pages}{100411}.
\newblock \DOIprefix\doi{10.1016/j.ascom.2020.100411}.
\bibitem[{{Noll} et~al.(2012){Noll}, {Kausch}, {Barden}, {Jones}, {Szyszka}, {Kimeswenger} and {Vinther}}]{2012A&A...543A..92N}
\bibinfo{author}{{Noll}, S.}, \bibinfo{author}{{Kausch}, W.}, \bibinfo{author}{{Barden}, M.}, \bibinfo{author}{{Jones}, A.M.}, \bibinfo{author}{{Szyszka}, C.}, \bibinfo{author}{{Kimeswenger}, S.}, \bibinfo{author}{{Vinther}, J.}, \bibinfo{year}{2012}.
\newblock \bibinfo{title}{{An atmospheric radiation model for Cerro Paranal. I. The optical spectral range}}.
\newblock \bibinfo{journal}{\aap} \bibinfo{volume}{543}, \bibinfo{pages}{A92}.
\newblock \DOIprefix\doi{10.1051/0004-6361/201219040}, \href{http://arxiv.org/abs/1205.2003}{{\tt arXiv:1205.2003}}.
\bibitem[{{O'Donnell}(1994)}]{1994ApJ...422..158O}
\bibinfo{author}{{O'Donnell}, J.E.}, \bibinfo{year}{1994}.
\newblock \bibinfo{title}{{R v-dependent Optical and Near-Ultraviolet Extinction}}.
\newblock \bibinfo{journal}{\apj} \bibinfo{volume}{422}, \bibinfo{pages}{158}.
\newblock \DOIprefix\doi{10.1086/173713}.
\bibitem[{{Osterbrock} and {Ferland}(2006)}]{2006agna.book.....O}
\bibinfo{author}{{Osterbrock}, D.E.}, \bibinfo{author}{{Ferland}, G.J.}, \bibinfo{year}{2006}.
\newblock \bibinfo{title}{{Astrophysics of gaseous nebulae and active galactic nuclei}}.
\bibitem[{{Osterbrock} and {Koski}(1976)}]{1976MNRAS.176P..61O}
\bibinfo{author}{{Osterbrock}, D.E.}, \bibinfo{author}{{Koski}, A.T.}, \bibinfo{year}{1976}.
\newblock \bibinfo{title}{{NGC 4151 and Markarian 6 - two intermediate-type Seyfert galaxies}}.
\newblock \bibinfo{journal}{\mnras} \bibinfo{volume}{176}, \bibinfo{pages}{61P--66P}.
\newblock \DOIprefix\doi{10.1093/mnras/176.1.61P}.
\bibitem[{{Pelat} et~al.(1987){Pelat}, {Alloin} and {Bica}}]{1987A&A...182....9P}
\bibinfo{author}{{Pelat}, D.}, \bibinfo{author}{{Alloin}, D.}, \bibinfo{author}{{Bica}, E.}, \bibinfo{year}{1987}.
\newblock \bibinfo{title}{{Lines of high excitation in NGC 4151 : new measurements of Fe X and Fe XIV.}}
\newblock \bibinfo{journal}{\aap} \bibinfo{volume}{182}, \bibinfo{pages}{9--14}.
\bibitem[{{Peluso} et~al.(2022){Peluso}, {Vulcani}, {Poggianti}, {Moretti}, {Radovich}, {Smith}, {Jaff{\'e}}, {Crossett}, {Gullieuszik}, {Fritz} and et~al.}]{2022ApJ...927..130P}
\bibinfo{author}{{Peluso}, G.}, \bibinfo{author}{{Vulcani}, B.}, \bibinfo{author}{{Poggianti}, B.M.}, \bibinfo{author}{{Moretti}, A.}, \bibinfo{author}{{Radovich}, M.}, \bibinfo{author}{{Smith}, R.}, \bibinfo{author}{{Jaff{\'e}}, Y.L.}, \bibinfo{author}{{Crossett}, J.}, \bibinfo{author}{{Gullieuszik}, M.}, \bibinfo{author}{{Fritz}, J.}, \bibinfo{author}{et~al.}, \bibinfo{year}{2022}.
\newblock \bibinfo{title}{{Exploring the AGN-Ram Pressure Stripping Connection in Local Clusters}}.
\newblock \bibinfo{journal}{\apj} \bibinfo{volume}{927}, \bibinfo{pages}{130}.
\newblock \DOIprefix\doi{10.3847/1538-4357/ac4225}, \href{http://arxiv.org/abs/2111.02538}{{\tt arXiv:2111.02538}}.
\bibitem[{{Peterson} et~al.(1995){Peterson}, {Pogge}, {Wanders}, {Smith} and {Romanishin}}]{1995PASP..107..579P}
\bibinfo{author}{{Peterson}, B.M.}, \bibinfo{author}{{Pogge}, R.W.}, \bibinfo{author}{{Wanders}, I.}, \bibinfo{author}{{Smith}, S.M.}, \bibinfo{author}{{Romanishin}, W.}, \bibinfo{year}{1995}.
\newblock \bibinfo{title}{{Aperture Effects and Limitations on the Accuracy of Ground-Based Spectrophotometry of Active Galactic Nuclei}}.
\newblock \bibinfo{journal}{\pasp} \bibinfo{volume}{107}, \bibinfo{pages}{579}.
\newblock \DOIprefix\doi{10.1086/133595}.
\bibitem[{{Peterson} et~al.(1998){Peterson}, {Wanders}, {Horne}, {Collier}, {Alexander}, {Kaspi} and {Maoz}}]{1998PASP..110..660P}
\bibinfo{author}{{Peterson}, B.M.}, \bibinfo{author}{{Wanders}, I.}, \bibinfo{author}{{Horne}, K.}, \bibinfo{author}{{Collier}, S.}, \bibinfo{author}{{Alexander}, T.}, \bibinfo{author}{{Kaspi}, S.}, \bibinfo{author}{{Maoz}, D.}, \bibinfo{year}{1998}.
\newblock \bibinfo{title}{{On Uncertainties in Cross-Correlation Lags and the Reality of Wavelength-dependent Continuum Lags in Active Galactic Nuclei}}.
\newblock \bibinfo{journal}{\pasp} \bibinfo{volume}{110}, \bibinfo{pages}{660--670}.
\newblock \DOIprefix\doi{10.1086/316177}, \href{http://arxiv.org/abs/astro-ph/9802103}{{\tt arXiv:astro-ph/9802103}}.
\bibitem[{{Poggianti} et~al.(2017){Poggianti}, {Jaff{\'e}}, {Moretti}, {Gullieuszik}, {Radovich}, {Tonnesen}, {Fritz}, {Bettoni}, {Vulcani}, {Fasano} and et~al.}]{2017Natur.548..304P}
\bibinfo{author}{{Poggianti}, B.M.}, \bibinfo{author}{{Jaff{\'e}}, Y.L.}, \bibinfo{author}{{Moretti}, A.}, \bibinfo{author}{{Gullieuszik}, M.}, \bibinfo{author}{{Radovich}, M.}, \bibinfo{author}{{Tonnesen}, S.}, \bibinfo{author}{{Fritz}, J.}, \bibinfo{author}{{Bettoni}, D.}, \bibinfo{author}{{Vulcani}, B.}, \bibinfo{author}{{Fasano}, G.}, \bibinfo{author}{et~al.}, \bibinfo{year}{2017}.
\newblock \bibinfo{title}{{Ram-pressure feeding of supermassive black holes}}.
\newblock \bibinfo{journal}{\nat} \bibinfo{volume}{548}, \bibinfo{pages}{304--309}.
\newblock \DOIprefix\doi{10.1038/nature23462}, \href{http://arxiv.org/abs/1708.09036}{{\tt arXiv:1708.09036}}.
\bibitem[{{Reines} and {Volonteri}(2015)}]{2015ApJ...813...82R}
\bibinfo{author}{{Reines}, A.E.}, \bibinfo{author}{{Volonteri}, M.}, \bibinfo{year}{2015}.
\newblock \bibinfo{title}{{Relations between Central Black Hole Mass and Total Galaxy Stellar Mass in the Local Universe}}.
\newblock \bibinfo{journal}{\apj} \bibinfo{volume}{813}, \bibinfo{pages}{82}.
\newblock \DOIprefix\doi{10.1088/0004-637X/813/2/82}, \href{http://arxiv.org/abs/1508.06274}{{\tt arXiv:1508.06274}}.
\bibitem[{{Revalski} et~al.(2018){Revalski}, {Crenshaw}, {Kraemer}, {Fischer}, {Schmitt} and {Machuca}}]{2018ApJ...856...46R}
\bibinfo{author}{{Revalski}, M.}, \bibinfo{author}{{Crenshaw}, D.M.}, \bibinfo{author}{{Kraemer}, S.B.}, \bibinfo{author}{{Fischer}, T.C.}, \bibinfo{author}{{Schmitt}, H.R.}, \bibinfo{author}{{Machuca}, C.}, \bibinfo{year}{2018}.
\newblock \bibinfo{title}{{Quantifying Feedback from Narrow Line Region Outflows in Nearby Active Galaxies. I. Spatially Resolved Mass Outflow Rates for the Seyfert 2 Galaxy Markarian 573}}.
\newblock \bibinfo{journal}{The Astrophysical Journal} \bibinfo{volume}{856}, \bibinfo{pages}{46}.
\newblock \DOIprefix\doi{10.3847/1538-4357/aab107}, \href{http://arxiv.org/abs/1802.07734}{{\tt arXiv:1802.07734}}.
\bibitem[{{Rhee} et~al.(2017){Rhee}, {Smith}, {Choi}, {Yi}, {Jaff{\'e}}, {Candlish} and {S{\'a}nchez-J{\'a}nssen}}]{2017ApJ...843..128R}
\bibinfo{author}{{Rhee}, J.}, \bibinfo{author}{{Smith}, R.}, \bibinfo{author}{{Choi}, H.}, \bibinfo{author}{{Yi}, S.K.}, \bibinfo{author}{{Jaff{\'e}}, Y.}, \bibinfo{author}{{Candlish}, G.}, \bibinfo{author}{{S{\'a}nchez-J{\'a}nssen}, R.}, \bibinfo{year}{2017}.
\newblock \bibinfo{title}{{Phase-space Analysis in the Group and Cluster Environment: Time Since Infall and Tidal Mass Loss}}.
\newblock \bibinfo{journal}{\apj} \bibinfo{volume}{843}, \bibinfo{pages}{128}.
\newblock \DOIprefix\doi{10.3847/1538-4357/aa6d6c}, \href{http://arxiv.org/abs/1704.04243}{{\tt arXiv:1704.04243}}.
\bibitem[{{Rosenberg} et~al.(2026){Rosenberg}, {Lokken}, {Hlo{\v{z}}ek}, {Cui}, {Santoni} and {Dav{\'e}}}]{2026arXiv260713132R}
\bibinfo{author}{{Rosenberg}, I.}, \bibinfo{author}{{Lokken}, M.}, \bibinfo{author}{{Hlo{\v{z}}ek}, R.}, \bibinfo{author}{{Cui}, W.}, \bibinfo{author}{{Santoni}, S.}, \bibinfo{author}{{Dav{\'e}}, R.}, \bibinfo{year}{2026}.
\newblock \bibinfo{title}{{Here, There and Everywhere: How AGN jets affect galaxy cluster environments}}.
\newblock \bibinfo{journal}{arXiv e-prints} , \bibinfo{pages}{arXiv:2607.13132}\DOIprefix\doi{10.48550/arXiv.2607.13132}, \href{http://arxiv.org/abs/2607.13132}{{\tt arXiv:2607.13132}}.
\bibitem[{{Rupke} et~al.(2002){Rupke}, {Veilleux} and {Sanders}}]{2002ApJ...570..588R}
\bibinfo{author}{{Rupke}, D.S.}, \bibinfo{author}{{Veilleux}, S.}, \bibinfo{author}{{Sanders}, D.B.}, \bibinfo{year}{2002}.
\newblock \bibinfo{title}{{Keck Absorption-Line Spectroscopy of Galactic Winds in Ultraluminous Infrared Galaxies}}.
\newblock \bibinfo{journal}{\apj} \bibinfo{volume}{570}, \bibinfo{pages}{588--609}.
\newblock \DOIprefix\doi{10.1086/339789}, \href{http://arxiv.org/abs/astro-ph/0201371}{{\tt arXiv:astro-ph/0201371}}.
\bibitem[{{Sanders} et~al.(2016){Sanders}, {Shapley}, {Kriek}, {Reddy}, {Freeman}, {Coil}, {Siana}, {Mobasher}, {Shivaei}, {Price} and et~al.}]{2016ApJ...816...23S}
\bibinfo{author}{{Sanders}, R.L.}, \bibinfo{author}{{Shapley}, A.E.}, \bibinfo{author}{{Kriek}, M.}, \bibinfo{author}{{Reddy}, N.A.}, \bibinfo{author}{{Freeman}, W.R.}, \bibinfo{author}{{Coil}, A.L.}, \bibinfo{author}{{Siana}, B.}, \bibinfo{author}{{Mobasher}, B.}, \bibinfo{author}{{Shivaei}, I.}, \bibinfo{author}{{Price}, S.H.}, \bibinfo{author}{et~al.}, \bibinfo{year}{2016}.
\newblock \bibinfo{title}{{The MOSDEF Survey: Electron Density and Ionization Parameter at z \raisebox{-0.5ex}\textasciitilde 2.3}}.
\newblock \bibinfo{journal}{\apj} \bibinfo{volume}{816}, \bibinfo{pages}{23}.
\newblock \DOIprefix\doi{10.3847/0004-637X/816/1/23}, \href{http://arxiv.org/abs/1509.03636}{{\tt arXiv:1509.03636}}.
\bibitem[{{Sarazin}(1988)}]{1988xrec.book.....S}
\bibinfo{author}{{Sarazin}, C.L.}, \bibinfo{year}{1988}.
\newblock \bibinfo{title}{{X-ray emission from clusters of galaxies}}.
\bibitem[{{Schawinski} et~al.(2007){Schawinski}, {Thomas}, {Sarzi}, {Maraston}, {Kaviraj}, {Joo}, {Yi} and {Silk}}]{2007MNRAS.382.1415S}
\bibinfo{author}{{Schawinski}, K.}, \bibinfo{author}{{Thomas}, D.}, \bibinfo{author}{{Sarzi}, M.}, \bibinfo{author}{{Maraston}, C.}, \bibinfo{author}{{Kaviraj}, S.}, \bibinfo{author}{{Joo}, S.J.}, \bibinfo{author}{{Yi}, S.K.}, \bibinfo{author}{{Silk}, J.}, \bibinfo{year}{2007}.
\newblock \bibinfo{title}{{Observational evidence for AGN feedback in early-type galaxies}}.
\newblock \bibinfo{journal}{\mnras} \bibinfo{volume}{382}, \bibinfo{pages}{1415--1431}.
\newblock \DOIprefix\doi{10.1111/j.1365-2966.2007.12487.x}, \href{http://arxiv.org/abs/0709.3015}{{\tt arXiv:0709.3015}}.
\bibitem[{{Schlafly} and {Finkbeiner}(2011)}]{2011ApJ...737..103S}
\bibinfo{author}{{Schlafly}, E.F.}, \bibinfo{author}{{Finkbeiner}, D.P.}, \bibinfo{year}{2011}.
\newblock \bibinfo{title}{{Measuring Reddening with Sloan Digital Sky Survey Stellar Spectra and Recalibrating SFD}}.
\newblock \bibinfo{journal}{\apj} \bibinfo{volume}{737}, \bibinfo{pages}{103}.
\newblock \DOIprefix\doi{10.1088/0004-637X/737/2/103}, \href{http://arxiv.org/abs/1012.4804}{{\tt arXiv:1012.4804}}.
\bibitem[{{Schmitt} et~al.(2024){Schmitt}, {Adami}, {Dennefeld}, {Agneray}, {Basa} et~al.}]{2024A&A...687A.198S}
\bibinfo{author}{{Schmitt}, J.}, \bibinfo{author}{{Adami}, C.}, \bibinfo{author}{{Dennefeld}, M.}, \bibinfo{author}{{Agneray}, F.}, \bibinfo{author}{{Basa}, S.}, et~al., \bibinfo{year}{2024}.
\newblock \bibinfo{title}{{Multi-purpose InSTRument for Astronomy at Low-resolution: MISTRAL at the Observatoire de Haute-Provence}}.
\newblock \bibinfo{journal}{\aap} \bibinfo{volume}{687}, \bibinfo{pages}{A198}.
\newblock \DOIprefix\doi{10.1051/0004-6361/202449254}, \href{http://arxiv.org/abs/2404.03705}{{\tt arXiv:2404.03705}}.
\bibitem[{{Sergeev}(1990)}]{1990PAZh...16..884S}
\bibinfo{author}{{Sergeev}, S.G.}, \bibinfo{year}{1990}.
\newblock \bibinfo{title}{{The profile of FeX line and its variability in Seyfert galaxy NGC 4151 nucleus.}}
\newblock \bibinfo{journal}{Pisma v Astronomicheskii Zhurnal} \bibinfo{volume}{16}, \bibinfo{pages}{884}.
\bibitem[{{Sergeev}(1992)}]{1992Ap&SS.197...77S}
\bibinfo{author}{{Sergeev}, S.O.}, \bibinfo{year}{1992}.
\newblock \bibinfo{title}{{Variations of the broad H{\ensuremath{\alpha}} line profile in NGC 4151 as evidence for the complex kinematics of gas in the nucleus}}.
\newblock \bibinfo{journal}{\apss} \bibinfo{volume}{197}, \bibinfo{pages}{77--86}.
\newblock \DOIprefix\doi{10.1007/BF00645074}.
\bibitem[{{Sexton} et~al.(2021){Sexton}, {Matzko}, {Darden}, {Canalizo} and {Gorjian}}]{2021MNRAS.500.2871S}
\bibinfo{author}{{Sexton}, R.O.}, \bibinfo{author}{{Matzko}, W.}, \bibinfo{author}{{Darden}, N.}, \bibinfo{author}{{Canalizo}, G.}, \bibinfo{author}{{Gorjian}, V.}, \bibinfo{year}{2021}.
\newblock \bibinfo{title}{{Bayesian AGN Decomposition Analysis for SDSS spectra: a correlation analysis of [O III] {\ensuremath{\lambda}}5007 outflow kinematics with AGN and host galaxy properties}}.
\newblock \bibinfo{journal}{\mnras} \bibinfo{volume}{500}, \bibinfo{pages}{2871--2895}.
\newblock \DOIprefix\doi{10.1093/mnras/staa3278}, \href{http://arxiv.org/abs/2010.09748}{{\tt arXiv:2010.09748}}.
\bibitem[{{Shen}(2013)}]{2013BASI...41...61S}
\bibinfo{author}{{Shen}, Y.}, \bibinfo{year}{2013}.
\newblock \bibinfo{title}{{The mass of quasars}}.
\newblock \bibinfo{journal}{Bulletin of the Astronomical Society of India} \bibinfo{volume}{41}, \bibinfo{pages}{61--115}.
\newblock \DOIprefix\doi{10.48550/arXiv.1302.2643}, \href{http://arxiv.org/abs/1302.2643}{{\tt arXiv:1302.2643}}.
\bibitem[{{Shen} et~al.(2016){Shen}, {Brandt}, {Richards}, {Denney}, {Greene}, {Grier}, {Ho}, {Peterson}, {Petitjean}, {Schneider} and et~al.}]{2016ApJ...831....7S}
\bibinfo{author}{{Shen}, Y.}, \bibinfo{author}{{Brandt}, W.N.}, \bibinfo{author}{{Richards}, G.T.}, \bibinfo{author}{{Denney}, K.D.}, \bibinfo{author}{{Greene}, J.E.}, \bibinfo{author}{{Grier}, C.J.}, \bibinfo{author}{{Ho}, L.C.}, \bibinfo{author}{{Peterson}, B.M.}, \bibinfo{author}{{Petitjean}, P.}, \bibinfo{author}{{Schneider}, D.P.}, \bibinfo{author}{et~al.}, \bibinfo{year}{2016}.
\newblock \bibinfo{title}{{The Sloan Digital Sky Survey Reverberation Mapping Project: Velocity Shifts of Quasar Emission Lines}}.
\newblock \bibinfo{journal}{\apj} \bibinfo{volume}{831}, \bibinfo{pages}{7}.
\newblock \DOIprefix\doi{10.3847/0004-637X/831/1/7}, \href{http://arxiv.org/abs/1602.03894}{{\tt arXiv:1602.03894}}.
\bibitem[{{Shen} et~al.(2024){Shen}, {Grier}, {Horne}, {Stone}, {Li}, {Yang}, {Homayouni}, {Trump}, {Anderson}, {Brandt} and et~al.}]{2024ApJS..272...26S}
\bibinfo{author}{{Shen}, Y.}, \bibinfo{author}{{Grier}, C.J.}, \bibinfo{author}{{Horne}, K.}, \bibinfo{author}{{Stone}, Z.}, \bibinfo{author}{{Li}, J.I.}, \bibinfo{author}{{Yang}, Q.}, \bibinfo{author}{{Homayouni}, Y.}, \bibinfo{author}{{Trump}, J.R.}, \bibinfo{author}{{Anderson}, S.F.}, \bibinfo{author}{{Brandt}, W.N.}, \bibinfo{author}{et~al.}, \bibinfo{year}{2024}.
\newblock \bibinfo{title}{{The Sloan Digital Sky Survey Reverberation Mapping Project: Key Results}}.
\newblock \bibinfo{journal}{\apjs} \bibinfo{volume}{272}, \bibinfo{pages}{26}.
\newblock \DOIprefix\doi{10.3847/1538-4365/ad3936}, \href{http://arxiv.org/abs/2305.01014}{{\tt arXiv:2305.01014}}.
\bibitem[{{Short} et~al.(2013){Short}, {Thomas} and {Young}}]{2013MNRAS.428.1225S}
\bibinfo{author}{{Short}, C.J.}, \bibinfo{author}{{Thomas}, P.A.}, \bibinfo{author}{{Young}, O.E.}, \bibinfo{year}{2013}.
\newblock \bibinfo{title}{{Heating and enriching the intracluster medium}}.
\newblock \bibinfo{journal}{\mnras} \bibinfo{volume}{428}, \bibinfo{pages}{1225--1247}.
\newblock \DOIprefix\doi{10.1093/mnras/sts107}, \href{http://arxiv.org/abs/1201.1104}{{\tt arXiv:1201.1104}}.
\bibitem[{{Shuder}(1982)}]{1982ApJ...259...48S}
\bibinfo{author}{{Shuder}, J.M.}, \bibinfo{year}{1982}.
\newblock \bibinfo{title}{{On the physical conditions and the velocity fields in Seyfert 1 galaxies and QSOs.}}
\newblock \bibinfo{journal}{\apj} \bibinfo{volume}{259}, \bibinfo{pages}{48--54}.
\newblock \DOIprefix\doi{10.1086/160145}.
\bibitem[{{Silber} et~al.(2023){Silber}, {Fagrelius}, {Fanning}, {Schubnell}, {Aguilar}, {Ahlen}, {Ameel}, {Ballester}, {Baltay}, {Bebek} and et~al.}]{2023AJ....165....9S}
\bibinfo{author}{{Silber}, J.H.}, \bibinfo{author}{{Fagrelius}, P.}, \bibinfo{author}{{Fanning}, K.}, \bibinfo{author}{{Schubnell}, M.}, \bibinfo{author}{{Aguilar}, J.N.}, \bibinfo{author}{{Ahlen}, S.}, \bibinfo{author}{{Ameel}, J.}, \bibinfo{author}{{Ballester}, O.}, \bibinfo{author}{{Baltay}, C.}, \bibinfo{author}{{Bebek}, C.}, \bibinfo{author}{et~al.}, \bibinfo{year}{2023}.
\newblock \bibinfo{title}{{The Robotic Multiobject Focal Plane System of the Dark Energy Spectroscopic Instrument (DESI)}}.
\newblock \bibinfo{journal}{\aj} \bibinfo{volume}{165}, \bibinfo{pages}{9}.
\newblock \DOIprefix\doi{10.3847/1538-3881/ac9ab1}, \href{http://arxiv.org/abs/2205.09014}{{\tt arXiv:2205.09014}}.
\bibitem[{{Snedden} and {Gaskell}(2007)}]{2007ApJ...669..126S}
\bibinfo{author}{{Snedden}, S.A.}, \bibinfo{author}{{Gaskell}, C.M.}, \bibinfo{year}{2007}.
\newblock \bibinfo{title}{{The Case for Optically Thick High-Velocity Broad-Line Region Gas in Active Galactic Nuclei}}.
\newblock \bibinfo{journal}{\apj} \bibinfo{volume}{669}, \bibinfo{pages}{126--134}.
\newblock \DOIprefix\doi{10.1086/521290}, \href{http://arxiv.org/abs/astro-ph/0402508}{{\tt arXiv:astro-ph/0402508}}.
\bibitem[{{Storey} and {Hummer}(1995)}]{1995MNRAS.272...41S}
\bibinfo{author}{{Storey}, P.J.}, \bibinfo{author}{{Hummer}, D.G.}, \bibinfo{year}{1995}.
\newblock \bibinfo{title}{{Recombination line intensities for hydrogenic ions-IV. Total recombination coefficients and machine-readable tables for Z=1 to 8}}.
\newblock \bibinfo{journal}{\mnras} \bibinfo{volume}{272}, \bibinfo{pages}{41--48}.
\newblock \DOIprefix\doi{10.1093/mnras/272.1.41}.
\bibitem[{{Storey} and {Zeippen}(2000)}]{2000MNRAS.312..813S}
\bibinfo{author}{{Storey}, P.J.}, \bibinfo{author}{{Zeippen}, C.J.}, \bibinfo{year}{2000}.
\newblock \bibinfo{title}{{Theoretical values for the [OIII] 5007/4959 line-intensity ratio and homologous cases}}.
\newblock \bibinfo{journal}{\mnras} \bibinfo{volume}{312}, \bibinfo{pages}{813--816}.
\newblock \DOIprefix\doi{10.1046/j.1365-8711.2000.03184.x}.
\bibitem[{{Valdes} et~al.(2004){Valdes}, {Gupta}, {Rose}, {Singh} and {Bell}}]{2004ApJS..152..251V}
\bibinfo{author}{{Valdes}, F.}, \bibinfo{author}{{Gupta}, R.}, \bibinfo{author}{{Rose}, J.A.}, \bibinfo{author}{{Singh}, H.P.}, \bibinfo{author}{{Bell}, D.J.}, \bibinfo{year}{2004}.
\newblock \bibinfo{title}{{The Indo-US Library of Coud{\'e} Feed Stellar Spectra}}.
\newblock \bibinfo{journal}{\apjs} \bibinfo{volume}{152}, \bibinfo{pages}{251--259}.
\newblock \DOIprefix\doi{10.1086/386343}, \href{http://arxiv.org/abs/astro-ph/0402435}{{\tt arXiv:astro-ph/0402435}}.
\bibitem[{{van Groningen} and {Wanders}(1992)}]{1992PASP..104..700V}
\bibinfo{author}{{van Groningen}, E.}, \bibinfo{author}{{Wanders}, I.}, \bibinfo{year}{1992}.
\newblock \bibinfo{title}{{An Algorithm for the Relative Scaling of Spectra}}.
\newblock \bibinfo{journal}{\pasp} \bibinfo{volume}{104}, \bibinfo{pages}{700}.
\newblock \DOIprefix\doi{10.1086/133039}.
\bibitem[{{Vaona} et~al.(2012){Vaona}, {Ciroi}, {Di Mille}, {Cracco}, {La Mura} and {Rafanelli}}]{2012MNRAS.427.1266V}
\bibinfo{author}{{Vaona}, L.}, \bibinfo{author}{{Ciroi}, S.}, \bibinfo{author}{{Di Mille}, F.}, \bibinfo{author}{{Cracco}, V.}, \bibinfo{author}{{La Mura}, G.}, \bibinfo{author}{{Rafanelli}, P.}, \bibinfo{year}{2012}.
\newblock \bibinfo{title}{{Spectral properties of the narrow-line region in Seyfert galaxies selected from the SDSS-DR7}}.
\newblock \bibinfo{journal}{\mnras} \bibinfo{volume}{427}, \bibinfo{pages}{1266--1283}.
\newblock \DOIprefix\doi{10.1111/j.1365-2966.2012.22060.x}, \href{http://arxiv.org/abs/1210.5201}{{\tt arXiv:1210.5201}}.
\bibitem[{{Vaughan} et~al.(2003){Vaughan}, {Edelson}, {Warwick} and {Uttley}}]{2003MNRAS.345.1271V}
\bibinfo{author}{{Vaughan}, S.}, \bibinfo{author}{{Edelson}, R.}, \bibinfo{author}{{Warwick}, R.S.}, \bibinfo{author}{{Uttley}, P.}, \bibinfo{year}{2003}.
\newblock \bibinfo{title}{{On characterizing the variability properties of X-ray light curves from active galaxies}}.
\newblock \bibinfo{journal}{\mnras} \bibinfo{volume}{345}, \bibinfo{pages}{1271--1284}.
\newblock \DOIprefix\doi{10.1046/j.1365-2966.2003.07042.x}, \href{http://arxiv.org/abs/astro-ph/0307420}{{\tt arXiv:astro-ph/0307420}}.
\bibitem[{{Vazdekis} et~al.(2016){Vazdekis}, {Koleva}, {Ricciardelli}, {R{\"o}ck} and {Falc{\'o}n-Barroso}}]{2016MNRAS.463.3409V}
\bibinfo{author}{{Vazdekis}, A.}, \bibinfo{author}{{Koleva}, M.}, \bibinfo{author}{{Ricciardelli}, E.}, \bibinfo{author}{{R{\"o}ck}, B.}, \bibinfo{author}{{Falc{\'o}n-Barroso}, J.}, \bibinfo{year}{2016}.
\newblock \bibinfo{title}{{UV-extended E-MILES stellar population models: young components in massive early-type galaxies}}.
\newblock \bibinfo{journal}{\mnras} \bibinfo{volume}{463}, \bibinfo{pages}{3409--3436}.
\newblock \DOIprefix\doi{10.1093/mnras/stw2231}, \href{http://arxiv.org/abs/1612.01187}{{\tt arXiv:1612.01187}}.
\bibitem[{{Veilleux} and {Osterbrock}(1987)}]{1987ApJS...63..295V}
\bibinfo{author}{{Veilleux}, S.}, \bibinfo{author}{{Osterbrock}, D.E.}, \bibinfo{year}{1987}.
\newblock \bibinfo{title}{{Spectral Classification of Emission-Line Galaxies}}.
\newblock \bibinfo{journal}{\apjs} \bibinfo{volume}{63}, \bibinfo{pages}{295}.
\newblock \DOIprefix\doi{10.1086/191166}.
\bibitem[{{V{\'e}ron-Cetty} et~al.(2004){V{\'e}ron-Cetty}, {Joly} and {V{\'e}ron}}]{2004A&A...417..515V}
\bibinfo{author}{{V{\'e}ron-Cetty}, M.P.}, \bibinfo{author}{{Joly}, M.}, \bibinfo{author}{{V{\'e}ron}, P.}, \bibinfo{year}{2004}.
\newblock \bibinfo{title}{{The unusual emission line spectrum of I Zw 1}}.
\newblock \bibinfo{journal}{\aap} \bibinfo{volume}{417}, \bibinfo{pages}{515--525}.
\newblock \DOIprefix\doi{10.1051/0004-6361:20035714}, \href{http://arxiv.org/abs/astro-ph/0312654}{{\tt arXiv:astro-ph/0312654}}.
\bibitem[{{Virtanen} et~al.(2020){Virtanen}, {Gommers}, {Oliphant}, {Haberland}, {Reddy}, {Cournapeau}, {Burovski}, {Peterson}, {Weckesser}, {Bright} and et~al.}]{2020NaMet..17..261V}
\bibinfo{author}{{Virtanen}, P.}, \bibinfo{author}{{Gommers}, R.}, \bibinfo{author}{{Oliphant}, T.E.}, \bibinfo{author}{{Haberland}, M.}, \bibinfo{author}{{Reddy}, T.}, \bibinfo{author}{{Cournapeau}, D.}, \bibinfo{author}{{Burovski}, E.}, \bibinfo{author}{{Peterson}, P.}, \bibinfo{author}{{Weckesser}, W.}, \bibinfo{author}{{Bright}, J.}, \bibinfo{author}{et~al.}, \bibinfo{year}{2020}.
\newblock \bibinfo{title}{{SciPy 1.0: fundamental algorithms for scientific computing in Python}}.
\newblock \bibinfo{journal}{Nature Methods} \bibinfo{volume}{17}, \bibinfo{pages}{261--272}.
\newblock \DOIprefix\doi{10.1038/s41592-019-0686-2}, \href{http://arxiv.org/abs/1907.10121}{{\tt arXiv:1907.10121}}.
\bibitem[{{Willis} et~al.(2020){Willis}, {Canning}, {Noordeh}, {Allen}, {King}, {Mantz}, {Morris}, {Stanford} and {Brammer}}]{2020Natur.577...39Willis}
\bibinfo{author}{{Willis}, J.P.}, \bibinfo{author}{{Canning}, R.E.A.}, \bibinfo{author}{{Noordeh}, E.S.}, \bibinfo{author}{{Allen}, S.W.}, \bibinfo{author}{{King}, A.L.}, \bibinfo{author}{{Mantz}, A.}, \bibinfo{author}{{Morris}, R.G.}, \bibinfo{author}{{Stanford}, S.A.}, \bibinfo{author}{{Brammer}, G.}, \bibinfo{year}{2020}.
\newblock \bibinfo{title}{{Spectroscopic confirmation of a mature galaxy cluster at a redshift of 2}}.
\newblock \bibinfo{journal}{\nat} \bibinfo{volume}{577}, \bibinfo{pages}{39--41}.
\newblock \DOIprefix\doi{10.1038/s41586-019-1829-4}, \href{http://arxiv.org/abs/2001.00549}{{\tt arXiv:2001.00549}}.
\bibitem[{{Winkler}(1992)}]{1992MNRAS.257..677W}
\bibinfo{author}{{Winkler}, H.}, \bibinfo{year}{1992}.
\newblock \bibinfo{title}{{Variability studies of Seyfert galaxies - II. Spectroscopy.}}
\newblock \bibinfo{journal}{\mnras} \bibinfo{volume}{257}, \bibinfo{pages}{677--688}.
\newblock \DOIprefix\doi{10.1093/mnras/257.4.677}.
\bibitem[{{Wright}(2006)}]{2006PASP..118.1711W}
\bibinfo{author}{{Wright}, E.L.}, \bibinfo{year}{2006}.
\newblock \bibinfo{title}{{A Cosmology Calculator for the World Wide Web}}.
\newblock \bibinfo{journal}{\pasp} \bibinfo{volume}{118}, \bibinfo{pages}{1711--1715}.
\newblock \DOIprefix\doi{10.1086/510102}, \href{http://arxiv.org/abs/astro-ph/0609593}{{\tt arXiv:astro-ph/0609593}}.
\bibitem[{{Wu} et~al.(2026){Wu}, {Feng}, {Li}, {Wu} and {Cao}}]{2026ApJ..1012...84W}
\bibinfo{author}{{Wu}, J.}, \bibinfo{author}{{Feng}, H.C.}, \bibinfo{author}{{Li}, S.S.}, \bibinfo{author}{{Wu}, Q.}, \bibinfo{author}{{Cao}, X.}, \bibinfo{year}{2026}.
\newblock \bibinfo{title}{{Velocity-resolved Ionization Mapping of the Broad-line Region. II. Signatures of Eccentric Broad-line Regions from a Quantitative Photoionization-based Model}}.
\newblock \bibinfo{journal}{\apj} \bibinfo{volume}{1012}, \bibinfo{pages}{84}.
\newblock \DOIprefix\doi{10.3847/1538-4357/aeb5e0}, \href{http://arxiv.org/abs/2610.25718}{{\tt arXiv:2610.25718}}.
\bibitem[{{XRISM Science Team}(2020)}]{2020arXiv200304962X}
\bibinfo{author}{{XRISM Science Team}}, \bibinfo{year}{2020}.
\newblock \bibinfo{title}{{Science with the X-ray Imaging and Spectroscopy Mission (XRISM)}}.
\newblock \bibinfo{journal}{arXiv e-prints} , \bibinfo{pages}{arXiv:2003.04962}\DOIprefix\doi{10.48550/arXiv.2003.04962}, \href{http://arxiv.org/abs/2003.04962}{{\tt arXiv:2003.04962}}.
\bibitem[{{Yu} and {Tremaine}(2002)}]{2002MNRAS.335..965Y}
\bibinfo{author}{{Yu}, Q.}, \bibinfo{author}{{Tremaine}, S.}, \bibinfo{year}{2002}.
\newblock \bibinfo{title}{{Observational constraints on growth of massive black holes}}.
\newblock \bibinfo{journal}{\mnras} \bibinfo{volume}{335}, \bibinfo{pages}{965--976}.
\newblock \DOIprefix\doi{10.1046/j.1365-8711.2002.05532.x}, \href{http://arxiv.org/abs/astro-ph/0203082}{{\tt arXiv:astro-ph/0203082}}.
\bibitem[{{Zu} et~al.(2011){Zu}, {Kochanek} and {Peterson}}]{2011ApJ...735...80Z}
\bibinfo{author}{{Zu}, Y.}, \bibinfo{author}{{Kochanek}, C.S.}, \bibinfo{author}{{Peterson}, B.M.}, \bibinfo{year}{2011}.
\newblock \bibinfo{title}{{An Alternative Approach to Measuring Reverberation Lags in Active Galactic Nuclei}}.
\newblock \bibinfo{journal}{\apj} \bibinfo{volume}{735}, \bibinfo{pages}{80}.
\newblock \DOIprefix\doi{10.1088/0004-637X/735/2/80}, \href{http://arxiv.org/abs/1008.0641}{{\tt arXiv:1008.0641}}.

\end{thebibliography}






\end{document}